\RequirePackage{fix-cm}
\PassOptionsToPackage{table,dvipsnames}{xcolor}
\PassOptionsToPackage{sort&compress}{natbib}
\documentclass[]{selfevolagent}

\usepackage{comicneue}

\setcitestyle{numbers,square,comma}

\usepackage{amsmath,amssymb,amsthm}
\usepackage{tikz}
\usepackage{pgfplots}
\pgfplotsset{compat=1.18}
\usetikzlibrary{
  arrows.meta,
  backgrounds,
  calc,
  decorations.pathreplacing,
  fit,
  matrix,
  positioning,
  shapes.geometric,
  shapes.misc,
  shapes.symbols
}
\usepackage[edges]{forest}
\usepackage{array}
\usepackage{tabularx}
\usepackage{longtable}
\usepackage{multicol}
\usepackage{makecell}
\usepackage{adjustbox}
\usepackage{float}
\usepackage{stfloats}
\usepackage{wrapfig}


\usepackage{algpseudocode}
\usepackage[linesnumbered,lined,boxed,commentsnumbered,ruled,longend]{algorithm2e}
\usepackage{enumitem}
\usepackage{pifont}
\usepackage{xspace}

\newcommand{\cmark}{\ding{51}}
\newcommand{\xmark}{\ding{55}}

\newcommand{\Yes}{\cmark}
\newcommand{\Part}{\pmark}
\newcommand{\No}{\xmark}
\newcommand{\Unk}{\qmark}

\newcolumntype{C}[1]{>{\centering\arraybackslash}p{#1}}
\newcolumntype{L}{>{\raggedright\arraybackslash}l}
\newcolumntype{P}[1]{>{\raggedright\arraybackslash}p{#1}}

\newcommand{\vcrit}[1]{%
  \rotatebox{90}{\mbox{\strut #1}}%
}

\ExplSyntaxOn
\NewDocumentCommand{\frameworkrow}{m m}
 {
  #1
  \clist_map_inline:nn { #2 } { & ##1 }
  \\
 }
\ExplSyntaxOff

\theoremstyle{plain}

\theoremstyle{definition}

\theoremstyle{remark}

\newtcbtheorem[number within=section]
  {agentworkflowdefinition}{Definition}{
    surveyboxbase,
    breakable,
    before skip=0.9em,
    after skip=0.9em,
    fonttitle=\sffamily\bfseries,
    coltitle=surveyblueink
  }{def}

\usepackage[capitalize,noabbrev]{cleveref}

\tcbset{
  notationbox/.style={
    surveyboxbase,
    before skip=0.8em,
    after skip=0.8em
  }
}

\usepackage{ragged2e}
\newcolumntype{Y}{>{\RaggedRight\arraybackslash}X}
\usepackage{xltabular}

\newcommand{\eg}{{e.g.}}

\title{Agent Workflows}
\subtitle{Architecture, Frameworks, and Optimization}
\hypersetup{pdftitle={Agent Workflows: Architecture, Frameworks, and Optimization}}
\author[1,*]{Yuyang Cheng}
\author[2,*]{Yijin Wang}
\author[2,*]{Changwei Peng}
\author[1]{Jindong Li}
\author[3]{Chenwei Xu}
\author[4]{Shang Sun}
\author[5]{Jiacheng Xian}
\author[6]{Regina Zhang}
\author[7]{Bo Xiong}
\author[8]{Jiahong Liu}
\author[2]{Yong Zhao}
\author[1,\dagger]{Menglin Yang}
\author[8]{Irwin King}
\contact{\href{mailto:menglinyang@hkust-gz.edu.cn}{menglinyang@hkust-gz.edu.cn}}

\affiliation{$^1$\,The Hong Kong University of Science and Technology (Guangzhou), $^2$\,Sichuan University,\\
$^3$\,Southeast University, $^4$\,Southwest Jiaotong University, $^5$\,Independent Researcher,\\
$^6$\,Yale University, $^7$\,Stanford University, $^8$\,The Chinese University of Hong Kong
}

\projectrepository{github.com/digailab/agent-workflows-survey}

\abstract{
As large language model agents tackle increasingly complex tasks, reliable execution depends on workflow design. This survey examines predefined and adaptive workflows involving one or more agents. A layered analytical model distinguishes agent execution, workflow orchestration, and runtime coordination. The survey compares the documented capabilities of 32 frameworks and platforms against 30 criteria. The analysis links application requirements to workflow design, framework selection, and evaluation. Optimization methods are examined in terms of their objectives, targets, applicability, and costs. The synthesis identifies open challenges and future research directions in long-horizon reliability, scalable multi-agent collaboration, and execution across~system~boundaries.
}

\begin{document}
\maketitle
\begingroup
  \renewcommand{\thefootnote}{\fnsymbol{footnote}}
  \footnotetext[1]{\normalfont\thinspace These authors contributed equally to this work.}
  \footnotetext[2]{\normalfont\thinspace Corresponding author.}
\endgroup

\section{Introduction}
\label{sec:introduction}

Large language model (LLM) agents increasingly undertake tasks that involve multiple decisions, tool interactions, and feedback from external environments~\citep{wang2024survey,wang2025openhands,xi2025rise,yang2024swe}. Such tasks may be completed by one agent or distributed among agents with complementary roles~\citep{guo2024large,li2024llmmas}. As tasks involve more steps and interactions, their completion depends on how activities are organized and how intermediate results and feedback inform subsequent actions.

In this survey, an agent workflow is a task process that organizes the activities of one or more LLM agents toward an intended outcome. The scope includes predefined procedures and arrangements adapted during execution~\citep{hong2024metagpt,wu2024autogen}. For example, a research workflow may gather evidence, draft a report, and revise its claims after review. Its organization shapes when evidence is collected, how intermediate results are passed forward, and whether review triggers further investigation. These choices affect agents’ access to information and feedback~\citep{hong2024metagpt,wu2024autogen}, as well as the risk of task failure~\citep{NEURIPS2025_b1041e52} and the time and resources required for completion~\citep{kim2024llm}.

Existing surveys provide foundations for understanding agent architectures~\citep{xi2025rise}, multi-agent collaboration~\citep{li2024llmmas}, agent optimization~\citep{du2026survey}, workflow optimization~\citep{yue-etal-2026-static}, and the operation of agent systems~\citep{wang2025survey}. Yu et al.~\citep{yu2025survey} compare agent workflow systems by their capabilities and architectural characteristics and discuss optimization, security, and open challenges. Table~\ref{tab:survey-positioning} compares the scope and analytical emphases of related surveys. Further synthesis is needed to explain how application requirements translate into workflow design choices and the framework capabilities needed to implement them. It should also clarify which workflow components optimization methods change, under what conditions their reported gains hold, and what costs are incurred.

\begin{table*}[!tp]
\centering
\caption{Comparison of related surveys.}
\label{tab:survey-positioning}
\begingroup
\hypersetup{allcolors=black}%
\colorlet{surveyblueink}{black}%
\fontsize{7.5}{10}\selectfont\rmfamily
\newcommand{\surveybold}[1]{{\rmfamily\bfseries #1}}
\setlength{\tabcolsep}{1.5pt}
\renewcommand{\arraystretch}{1.20}
\newcommand{\surveymark}[1]{\tikz[baseline=0.14em,x=1em,y=1em]{
  \path[use as bounding box] (0,0) rectangle (0.8,0.8);
  \node[anchor=center,draw=none,text=black,inner sep=0pt,outer sep=0pt]
    at (0.4,0.4) {\scalebox{0.85}{#1}};}}
\newcommand{\surveyyes}{\surveymark{\textcolor{green!35!black}{\cmark}}}
\newcommand{\surveypartial}{\surveymark{\textcolor{blue!45!gray}{\ensuremath{\circ}}}}
\newcommand{\surveyno}{\surveymark{\textcolor{red!45}{\xmark}}}
\newcommand{\surveyhead}[1]{{\fontsize{7.5}{9.5}\selectfont\rmfamily\bfseries\textcolor{surveyblueink}{\strut #1}}}
\newcommand{\surveysubhead}[1]{{\fontsize{7.5}{9.5}\selectfont\rmfamily\strut #1}}
\begin{NiceTabular}{@{}>{\centering\arraybackslash}p{22pt}!{\hspace{1.5pt}}>{\raggedright\arraybackslash}p{84pt}
  >{\centering\arraybackslash}p{23pt}
  >{\centering\arraybackslash}p{37pt}
  >{\centering\arraybackslash}p{48pt}
  >{\centering\arraybackslash}p{56pt}
  >{\centering\arraybackslash}p{54pt}
  >{\centering\arraybackslash}p{64.25pt}
  >{\centering\arraybackslash}p{\dimexpr\textwidth-413.75pt\relax}@{}}
\CodeBefore
  \rowcolor{surveybluebg}{3,5,7,9,11,13,15,17,19,21}
  \rowcolor{surveybluemid!70!surveybluebg}{22}
  \columncolor{white}{1}
\Body
\toprule[0.6pt]
\Block{2-1}{\surveyhead{Year}}\rule[-2pt]{0pt}{14pt}
& \Block[l]{2-1}{\surveyhead{Survey}}
& \Block{1-2}{\surveyhead{Research scope}} &
& \Block{1-3}{\surveyhead{Agent Workflow Architecture}} & &
& \Block{2-1}{\textcolor{surveyblueink}{\surveysubhead{Agent Workflow}}\\\surveyhead{Frameworks}}
& \Block{2-1}{\textcolor{surveyblueink}{\surveysubhead{Agent Workflow}}\\\surveyhead{Optimization}} \\
\arrayrulecolor{surveyblueborder}
\cmidrule(l{1.5pt}r{1.5pt}){3-4}\cmidrule(l{1.5pt}r{1.5pt}){5-7}
\arrayrulecolor{black}
\rule[-8.5pt]{0pt}{21pt} &
& \Block{1-1}{\surveysubhead{Agent}}
& \Block{1-1}{\surveysubhead{Workflow}}
& \Block{1-1}{\surveysubhead{Agent}\\\surveysubhead{Architecture}}
& \Block{1-1}{\surveysubhead{Workflow}\\\surveysubhead{Orchestration}}
& \Block{1-1}{\surveysubhead{Workflow}\\\surveysubhead{Coordination}} & & \\
\midrule[0.4pt]
\Block{4-1}{\textcolor{surveyblueink}{\surveybold{2024}}} & Chen et al.~\citep{chen2024llmmas} & \surveypartial & \surveypartial & \surveypartial & \surveypartial & \surveypartial & \surveypartial & \surveypartial \\
 & Guo et al.~\citep{guo2024large} & \surveyyes & \surveypartial & \surveypartial & \surveyyes & \surveyyes & \surveypartial & \surveypartial \\
 & Li et al.~\citep{li2024llmmas} & \surveyyes & \surveypartial & \surveyyes & \surveyyes & \surveyyes & \surveypartial & \surveyyes \\
 & Wang et al.~\citep{wang2024survey} & \surveyyes & \surveypartial & \surveyyes & \surveyyes & \surveypartial & \surveypartial & \surveyyes \\
\arrayrulecolor{surveyblueborder}
\midrule[0.3pt]
\arrayrulecolor{black}
\Block{7-1}{\textcolor{surveyblueink}{\surveybold{2025}}} & Derouiche et al.~\citep{derouiche2025frameworks} & \surveypartial & \surveypartial & \surveypartial & \surveypartial & \surveypartial & \surveyyes & \surveyno \\
 & Ehtesham et al.~\citep{ehtesham2025survey} & \surveypartial & \surveypartial & \surveypartial & \surveypartial & \surveyyes & \surveypartial & \surveyno \\
 & Li~\citep{li2024paradigms} & \surveyyes & \surveyyes & \surveyyes & \surveyyes & \surveypartial & \surveyno & \surveyyes \\
 & Tran et al.~\citep{tran2025collaboration} & \surveypartial & \surveyyes & \surveypartial & \surveyyes & \surveyyes & \surveypartial & \surveypartial \\
 & Wang et al.~\citep{wang2025survey} & \surveypartial & \surveypartial & \surveypartial & \surveypartial & \surveyyes & \surveyno & \surveyyes \\
 & Xi et al.~\citep{xi2025rise} & \surveyyes & \surveypartial & \surveyyes & \surveypartial & \surveypartial & \surveypartial & \surveypartial \\
 & Yu et al.~\citep{yu2025survey} & \surveypartial & \surveyyes & \surveypartial & \surveyyes & \surveypartial & \surveyyes & \surveypartial \\
\arrayrulecolor{surveyblueborder}
\midrule[0.3pt]
\arrayrulecolor{black}
\Block{8-1}{\textcolor{surveyblueink}{\surveybold{2026}}} & Arunkumar et al.~\citep{varunkumar2026agentic} & \surveyyes & \surveypartial & \surveyyes & \surveyyes & \surveyyes & \surveyyes & \surveypartial \\
 & Du et al.~\citep{du2026survey} & \surveyyes & \surveypartial & \surveypartial & \surveypartial & \surveypartial & \surveypartial & \surveyyes \\
 & Guo et al.~\citep{guo2026taskcompletion} & \surveyyes & \surveypartial & \surveyyes & \surveyyes & \surveyyes & \surveypartial & \surveyyes \\
 & Meng et al.~\citep{meng2026harness} & \surveypartial & \surveypartial & \surveyyes & \surveypartial & \surveyyes & \surveyyes & \surveypartial \\
 & Ning et al.~\citep{ning2026code} & \surveyyes & \surveypartial & \surveyyes & \surveyyes & \surveyyes & \surveypartial & \surveyyes \\
 & Ren et al.~\citep{ren2026selfimprovements} & \surveyyes & \surveypartial & \surveypartial & \surveypartial & \surveypartial & \surveyno & \surveyyes \\
 & Yue et al.~\citep{yue-etal-2026-static} & \surveypartial & \surveyyes & \surveypartial & \surveyyes & \surveypartial & \surveypartial & \surveyyes \\
 & Zong et al.~\citep{zong2026coevolution} & \surveyyes & \surveypartial & \surveypartial & \surveypartial & \surveypartial & \surveyno & \surveyyes \\
\midrule
\textcolor{surveyblueink}{\surveybold{2026}} & \surveybold{This survey} & \surveyyes & \surveyyes & \surveyyes & \surveyyes & \surveyyes & \surveyyes & \surveyyes \\
\bottomrule[0.6pt]
\end{NiceTabular}
\par\vspace{2.5pt}
\begin{minipage}{\textwidth}
\fontsize{7}{8.5}\selectfont
\surveyyes\ systematic analysis; \surveypartial\ partial treatment; \surveyno\ not addressed.
\end{minipage}
\endgroup
\end{table*}

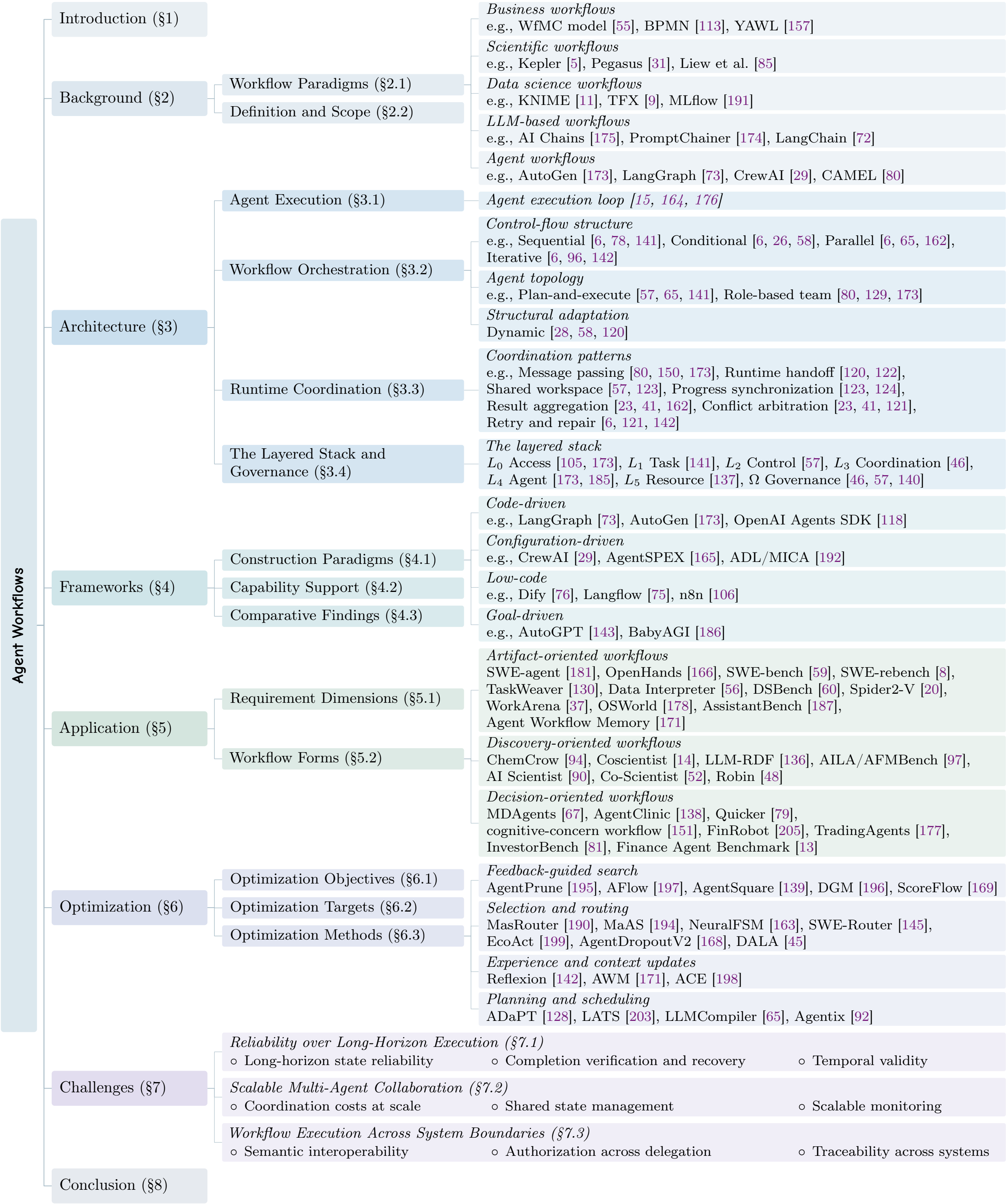
\begin{figure*}[!tp]
	\centering
	\resizebox{\linewidth}{!}{%
\begingroup
\hypersetup{allcolors=black,citecolor=ACMPurple}%
\color{black}%
\colorlet{roadmapRoot}{surveybluemid}\definecolor{roadmapEdge}{HTML}{A9BDC8}%
\definecolor{roadmapChapter1}{HTML}{E9EFF3}\definecolor{roadmapChapter2}{HTML}{DDE7EF}\definecolor{roadmapChapter3}{HTML}{CADFEE}%
\definecolor{roadmapChapter4}{HTML}{CFE5E9}\definecolor{roadmapChapter5}{HTML}{D4E5DE}\definecolor{roadmapChapter6}{HTML}{DBE0EF}%
\definecolor{roadmapChapter7}{HTML}{E2DDEF}\definecolor{roadmapChapter8}{HTML}{E6EAEF}%
\footnotesize%
\edef\roadmapRootWidth{\the\dimexpr60em\relax}%
\edef\roadmapChapterWidth{\the\dimexpr10.4em\relax}%
\edef\roadmapSectionWidth{\the\dimexpr16.8em\relax}%
\edef\roadmapDetailWidth{\the\dimexpr38em\relax}%
\edef\roadmapChallengeWidth{\the\dimexpr\roadmapSectionWidth+\roadmapDetailWidth+19.28pt\relax}%
\newcommand{\roadmapChapterFont}{\fontsize{10.062}{11.949}\selectfont}%
\newcommand{\roadmapSectionFont}{\fontsize{9.470}{11.246}\selectfont}%
\newcommand{\roadmapDetailFont}{\fontsize{8.878}{10.543}\selectfont}%
\newcommand{\roadmapChallengeRow}[3]{%
  \makebox[\hsize][l]{%
    \makebox[0.34\hsize][l]{\(\circ\)\hspace{0.45em}#1}%
    \makebox[0.40\hsize][l]{\(\circ\)\hspace{0.45em}#2}%
    \makebox[0.26\hsize][l]{\(\circ\)\hspace{0.45em}#3}%
  }%
}%
\scriptsize
\begin{forest}
  for tree={
    forked edges, grow=east, reversed=true,
    anchor=base west, parent anchor=east, child anchor=west,
    base=middle, font=\scriptsize, rectangle, line width=0.28pt,
    draw=none, rounded corners=1.8pt, /tikz/align=flush left,
    text width=2em, s sep=4pt, l sep=9pt,
    inner xsep=2pt, inner ysep=2pt, outer sep=0.14pt,
    edge={draw=roadmapEdge, line width=0.36pt, line cap=round, line join=round},
    edge path={
      \noexpand\path [draw, \forestoption{edge}]
      (!u.parent anchor) -- ++(1.5mm,0) |- (.child anchor) \forestoption{edge label};},
    ver/.style={rotate=90, child anchor=north, parent anchor=south, anchor=center},
    font=\linespread{1}\selectfont,
  },
  where level=1{font=\roadmapChapterFont}{},
  where level=2{
    font=\roadmapSectionFont, s sep=2pt,
    if n children=1{
      calign=child edge,
      for children={edge path'={(!u.parent anchor) -- (.child anchor)}},
    }{},
  }{},
  where level=3{font=\roadmapDetailFont}{},
  [{\textbf{Agent Workflows}}, ver, draw=none, line width=0.50pt, rounded corners=1.8pt, fill=roadmapRoot,
    text=black, font=\roadmapChapterFont, text centered, inner ysep=7pt, text width=\roadmapRootWidth
  [{Introduction (\mbox{\S\ref{sec:introduction}})}, before drawing tree={y/.pgfmath={y("roadmapBusiness")+max_y("roadmapBusiness")-max_y()}}, fill=roadmapChapter1, draw=none, line width=0.44pt, rounded corners=1.8pt, edge={draw=roadmapEdge, line width=0.50pt, line cap=round, line join=round}, text=black, inner xsep=5pt, inner ysep=6pt, text width=\roadmapChapterWidth]
  [{Background (\mbox{\S\ref{sec:background}})}, fill=roadmapChapter2, draw=none, line width=0.44pt, rounded corners=1.8pt, edge={draw=roadmapEdge, line width=0.50pt, line cap=round, line join=round}, text=black, inner xsep=5pt, inner ysep=6pt, text width=\roadmapChapterWidth
    [{Workflow Paradigms (\mbox{\S\ref{sec:background-workflow-paradigms}})}, fill=roadmapChapter2!80!white, draw=none, line width=0.26pt, rounded corners=1.4pt, edge={draw=roadmapEdge, line width=0.36pt, line cap=round, line join=round}, text=black, inner xsep=5pt, inner ysep=2pt, text width=\roadmapSectionWidth
      [{{\roadmapSectionFont\textit{Business workflows}}\\\eg, \mbox{WfMC model}~\citep{hollingsworth1995workflow}, BPMN~\citep{omg2013bpmn}, YAWL~\citep{van2005yawl}}, name=roadmapBusiness, fill=roadmapChapter2!50!white, draw=none, line width=0.20pt, rounded corners=1.2pt, edge={draw=roadmapEdge, line width=0.28pt, line cap=round, line join=round}, text=black, inner xsep=5pt, inner ysep=1pt, text width=\roadmapDetailWidth]
      [{{\roadmapSectionFont\textit{Scientific workflows}}\\\eg, Kepler~\citep{altintas2004kepler}, Pegasus~\citep{deelman2015pegasus}, \mbox{Liew et al.}~\citep{liew2016scientific}}, fill=roadmapChapter2!50!white, draw=none, line width=0.20pt, rounded corners=1.2pt, edge={draw=roadmapEdge, line width=0.28pt, line cap=round, line join=round}, text=black, inner xsep=5pt, inner ysep=1pt, text width=\roadmapDetailWidth]
      [{{\roadmapSectionFont\textit{Data science workflows}}\\\eg, KNIME~\citep{berthold2008knime}, TFX~\citep{baylor2017tfx}, MLflow~\citep{zaharia2018accelerating}}, fill=roadmapChapter2!50!white, draw=none, line width=0.20pt, rounded corners=1.2pt, edge={draw=roadmapEdge, line width=0.28pt, line cap=round, line join=round}, text=black, inner xsep=5pt, inner ysep=1pt, text width=\roadmapDetailWidth]
      [{{\roadmapSectionFont\textit{LLM-based workflows}}\\\eg, \mbox{AI Chains}~\citep{wu2022aichains}, PromptChainer~\citep{wu2022promptchainer}, LangChain~\citep{langchain_github2026}}, fill=roadmapChapter2!50!white, draw=none, line width=0.20pt, rounded corners=1.2pt, edge={draw=roadmapEdge, line width=0.28pt, line cap=round, line join=round}, text=black, inner xsep=5pt, inner ysep=1pt, text width=\roadmapDetailWidth]
      [{{\roadmapSectionFont\textit{Agent workflows}}\\\eg, AutoGen~\citep{wu2024autogen}, LangGraph~\citep{langgraph_github2026}, CrewAI~\citep{crewai_github2026}, CAMEL~\citep{li2023camel}}, fill=roadmapChapter2!50!white, draw=none, line width=0.20pt, rounded corners=1.2pt, edge={draw=roadmapEdge, line width=0.28pt, line cap=round, line join=round}, text=black, inner xsep=5pt, inner ysep=1pt, text width=\roadmapDetailWidth]
    ]
    [{Definition and Scope (\mbox{\S\ref{sec:background-definition-scope}})}, fill=roadmapChapter2!80!white, draw=none, line width=0.26pt, rounded corners=1.4pt, edge={draw=roadmapEdge, line width=0.36pt, line cap=round, line join=round}, text=black, inner xsep=5pt, inner ysep=2pt, text width=\roadmapSectionWidth]
  ]
  [{Architecture (\mbox{\S\ref{sec:architecture}})}, fill=roadmapChapter3, draw=none, line width=0.44pt, rounded corners=1.8pt, edge={draw=roadmapEdge, line width=0.50pt, line cap=round, line join=round}, text=black, inner xsep=5pt, inner ysep=6pt, text width=\roadmapChapterWidth
    [{Agent Execution (\mbox{\S\ref{sec:architecture-agent-execution}})}, fill=roadmapChapter3!80!white, draw=none, line width=0.26pt, rounded corners=1.4pt, edge={draw=roadmapEdge, line width=0.36pt, line cap=round, line join=round}, text=black, inner xsep=5pt, inner ysep=2pt, text width=\roadmapSectionWidth
      [{{\roadmapSectionFont\textit{Agent execution loop~\citep{wang2024survey,xi2025rise,bolin2026unrolling}}}}, fill=roadmapChapter3!50!white, draw=none, line width=0.20pt, rounded corners=1.2pt, edge={draw=roadmapEdge, line width=0.28pt, line cap=round, line join=round}, text=black, inner xsep=5pt, inner ysep=1pt, text width=\roadmapDetailWidth]
    ]
    [{Workflow Orchestration (\mbox{\S\ref{sec:architecture-orchestration}})}, fill=roadmapChapter3!80!white, draw=none, line width=0.26pt, rounded corners=1.4pt, edge={draw=roadmapEdge, line width=0.36pt, line cap=round, line join=round}, text=black, inner xsep=5pt, inner ysep=2pt, text width=\roadmapSectionWidth
      [{{\roadmapSectionFont\textit{Control-flow structure}}{{\\\eg,~Sequential~\citep{anthropic2024building,lewis2020retrieval,shen2023hugginggpt}, Conditional~\citep{anthropic2024building,chen2024tmlr-frugalgpt,jeong2024adaptive}, Parallel~\citep{kim2024llm,wang2025mixture,anthropic2024building}, Iterative~\citep{anthropic2024building,madaan2023self,shinn2023reflexion}}}}, fill=roadmapChapter3!50!white, draw=none, line width=0.20pt, rounded corners=1.2pt, edge={draw=roadmapEdge, line width=0.28pt, line cap=round, line join=round}, text=black, inner xsep=5pt, inner ysep=1pt, text width=\roadmapDetailWidth]
      [{{\roadmapSectionFont\textit{Agent topology}}{{\\\eg, \mbox{Plan-and-execute}~\citep{shen2023hugginggpt,kim2024llm,hong2024metagpt}, \mbox{Role-based team}~\citep{wu2024autogen,li2023camel,qian2024chatdev}}}}, fill=roadmapChapter3!50!white, draw=none, line width=0.20pt, rounded corners=1.2pt, edge={draw=roadmapEdge, line width=0.28pt, line cap=round, line join=round}, text=black, inner xsep=5pt, inner ysep=1pt, text width=\roadmapDetailWidth]
      [{{\roadmapSectionFont\textit{Structural adaptation}}{{\\Dynamic~\citep{jeong2024adaptive,chen2024agentverse,openai_agents_orchestration}}}}, fill=roadmapChapter3!50!white, draw=none, line width=0.20pt, rounded corners=1.2pt, edge={draw=roadmapEdge, line width=0.28pt, line cap=round, line join=round}, text=black, inner xsep=5pt, inner ysep=1pt, text width=\roadmapDetailWidth]
    ]
    [{Runtime Coordination (\mbox{\S\ref{sec:architecture-runtime-coordination}})}, fill=roadmapChapter3!80!white, draw=none, line width=0.26pt, rounded corners=1.4pt, edge={draw=roadmapEdge, line width=0.36pt, line cap=round, line join=round}, text=black, inner xsep=5pt, inner ysep=2pt, text width=\roadmapSectionWidth
      [{{\roadmapSectionFont\textit{Coordination patterns}}{{\\\eg, \mbox{Message passing}~\citep{wu2024autogen,li2023camel,linuxfoundation2026a2a}, \mbox{Runtime handoff}~\citep{openai_agents_handoffs,openai_agents_orchestration}, \mbox{Shared workspace}~\citep{hong2024metagpt,openai_agents_sessions}, \mbox{Progress synchronization}~\citep{openai_agents_sessions,openai_agents_tracing}, \mbox{Result aggregation}~\citep{chan2024chateval,wang2025mixture,du2024improving}, \mbox{Conflict arbitration}~\citep{du2024improving,openai_agents_guardrails,chan2024chateval}, \mbox{Retry and repair}~\citep{shinn2023reflexion,anthropic2024building,openai_agents_guardrails}}}}, fill=roadmapChapter3!50!white, draw=none, line width=0.20pt, rounded corners=1.2pt, edge={draw=roadmapEdge, line width=0.28pt, line cap=round, line join=round}, text=black, inner xsep=5pt, inner ysep=1pt, text width=\roadmapDetailWidth]
    ]
    [{The Layered Stack and Governance (\mbox{\S\ref{sec:architecture-stack-governance}})}, fill=roadmapChapter3!80!white, draw=none, line width=0.26pt, rounded corners=1.4pt, edge={draw=roadmapEdge, line width=0.36pt, line cap=round, line join=round}, text=black, inner xsep=5pt, inner ysep=2pt, text width=\roadmapSectionWidth
      [{{\roadmapSectionFont\textit{The layered stack}}{{\\$L_0$~Access~\citep{mozannar2025magentic,wu2024autogen}, $L_1$~Task~\citep{shen2023hugginggpt}, $L_2$~Control~\citep{hong2024metagpt}, $L_3$~Coordination~\citep{gao2024agentscope}, $L_4$~Agent~\citep{wu2024autogen,yao2023react}, $L_5$~Resource~\citep{schick2023toolformer}, $\Omega$~Governance~\citep{hong2024metagpt,gao2024agentscope,sharma2026agent}}}}, fill=roadmapChapter3!50!white, draw=none, line width=0.20pt, rounded corners=1.2pt, edge={draw=roadmapEdge, line width=0.28pt, line cap=round, line join=round}, text=black, inner xsep=5pt, inner ysep=1pt, text width=\roadmapDetailWidth]
    ]
  ]
  [{Frameworks (\mbox{\S\ref{sec:frameworks}})}, fill=roadmapChapter4, draw=none, line width=0.44pt, rounded corners=1.8pt, edge={draw=roadmapEdge, line width=0.50pt, line cap=round, line join=round}, text=black, inner xsep=5pt, inner ysep=6pt, text width=\roadmapChapterWidth
    [{Construction Paradigms (\mbox{\S\ref{sec:frameworks-construction-paradigms}})}, fill=roadmapChapter4!80!white, draw=none, line width=0.26pt, rounded corners=1.4pt, edge={draw=roadmapEdge, line width=0.36pt, line cap=round, line join=round}, text=black, inner xsep=5pt, inner ysep=2pt, text width=\roadmapSectionWidth
      [{{\roadmapSectionFont\textit{Code-driven}}\\\eg, LangGraph~\citep{langgraph_github2026}, AutoGen~\citep{wu2024autogen}, \mbox{OpenAI Agents SDK}~\citep{openai2026agentssdk}}, fill=roadmapChapter4!50!white, draw=none, line width=0.20pt, rounded corners=1.2pt, edge={draw=roadmapEdge, line width=0.28pt, line cap=round, line join=round}, text=black, inner xsep=5pt, inner ysep=1pt, text width=\roadmapDetailWidth]
      [{{\roadmapSectionFont\textit{Configuration-driven}}\\\eg, CrewAI~\citep{crewai_github2026}, AgentSPEX~\citep{wang2026agentspex}, ADL/MICA~\citep{zeng2025adl}}, fill=roadmapChapter4!50!white, draw=none, line width=0.20pt, rounded corners=1.2pt, edge={draw=roadmapEdge, line width=0.28pt, line cap=round, line join=round}, text=black, inner xsep=5pt, inner ysep=1pt, text width=\roadmapDetailWidth]
      [{{\roadmapSectionFont\textit{Low-code}}\\\eg, Dify~\citep{dify_github2026}, Langflow~\citep{langflow_github2026}, n8n~\citep{n8n_github2026}}, fill=roadmapChapter4!50!white, draw=none, line width=0.20pt, rounded corners=1.2pt, edge={draw=roadmapEdge, line width=0.28pt, line cap=round, line join=round}, text=black, inner xsep=5pt, inner ysep=1pt, text width=\roadmapDetailWidth]
      [{{\roadmapSectionFont\textit{Goal-driven}}\\\eg, AutoGPT~\citep{autogpt_github2026}, BabyAGI~\citep{babyagi_github2026}}, fill=roadmapChapter4!50!white, draw=none, line width=0.20pt, rounded corners=1.2pt, edge={draw=roadmapEdge, line width=0.28pt, line cap=round, line join=round}, text=black, inner xsep=5pt, inner ysep=1pt, text width=\roadmapDetailWidth]
    ]
    [{Capability Support (\mbox{\S\ref{sec:frameworks-capability-support}})}, fill=roadmapChapter4!80!white, draw=none, line width=0.26pt, rounded corners=1.4pt, edge={draw=roadmapEdge, line width=0.36pt, line cap=round, line join=round}, text=black, inner xsep=5pt, inner ysep=2pt, text width=\roadmapSectionWidth]
    [{Comparative Findings (\mbox{\S\ref{sec:frameworks-comparative-findings}})}, fill=roadmapChapter4!80!white, draw=none, line width=0.26pt, rounded corners=1.4pt, edge={draw=roadmapEdge, line width=0.36pt, line cap=round, line join=round}, text=black, inner xsep=5pt, inner ysep=2pt, text width=\roadmapSectionWidth]
  ]
  [{Application (\mbox{\S\ref{sec:application}})}, before drawing tree={y-=10pt},fill=roadmapChapter5, draw=none, line width=0.44pt, rounded corners=1.8pt, edge={draw=roadmapEdge, line width=0.50pt, line cap=round, line join=round}, text=black, inner xsep=5pt, inner ysep=6pt, text width=\roadmapChapterWidth
    [{Requirement Dimensions (\mbox{\S\ref{sec:application-requirement-dimensions}})}, fill=roadmapChapter5!80!white, draw=none, line width=0.26pt, rounded corners=1.4pt, edge={draw=roadmapEdge, line width=0.36pt, line cap=round, line join=round}, text=black, inner xsep=5pt, inner ysep=2pt, text width=\roadmapSectionWidth]
    [{Workflow Forms (\mbox{\S\ref{sec:application-workflow-forms}})}, before drawing tree={y-=20pt},fill=roadmapChapter5!80!white, draw=none, line width=0.26pt, rounded corners=1.4pt, edge={draw=roadmapEdge, line width=0.36pt, line cap=round, line join=round}, text=black, inner xsep=5pt, inner ysep=2pt, text width=\roadmapSectionWidth
      [{{\roadmapSectionFont\textit{Artifact-oriented workflows}}\\\mbox{SWE-agent}~\citep{yang2024swe}, OpenHands~\citep{wang2025openhands}, \mbox{SWE-bench}~\citep{jimenez2024swebenchlanguagemodelsresolve}, \mbox{SWE-rebench}~\citep{badertdinov2025swerebench}, TaskWeaver~\citep{qiao2024taskweavercodefirstagentframework}, \mbox{Data Interpreter}~\citep{hong2025datainterpreterllmagent}, DSBench~\citep{jing2025dsbench}, \mbox{Spider2-V}~\citep{cao2024spider2v}, WorkArena~\citep{drouin2024workarena}, OSWorld~\citep{xie2024osworld}, AssistantBench~\citep{yoran2024assistantbench}, \mbox{Agent Workflow Memory}~\citep{wang2025workflowmemory}}, fill=roadmapChapter5!50!white, draw=none, line width=0.20pt, rounded corners=1.2pt, edge={draw=roadmapEdge, line width=0.28pt, line cap=round, line join=round}, text=black, inner xsep=5pt, inner ysep=1pt, text width=\roadmapDetailWidth]
      [{{\roadmapSectionFont\textit{Discovery-oriented workflows}}\\ChemCrow~\citep{bran2024chemcrow}, Coscientist~\citep{Boiko2023}, \mbox{LLM-RDF}~\citep{ruan2024llmrdf}, AILA/AFMBench~\citep{mandal2025afmagent}, \mbox{AI Scientist}~\citep{Lu2026}, \mbox{Co-Scientist}~\citep{Gottweis2026}, Robin~\citep{ghareeb2026robin}}, fill=roadmapChapter5!50!white, draw=none, line width=0.20pt, rounded corners=1.2pt, edge={draw=roadmapEdge, line width=0.28pt, line cap=round, line join=round}, text=black, inner xsep=5pt, inner ysep=1pt, text width=\roadmapDetailWidth]
      [{{\roadmapSectionFont\textit{Decision-oriented workflows}}\\MDAgents~\citep{kim2024mdagents}, AgentClinic~\citep{schmidgall2026agentclinic}, Quicker~\citep{li2025quicker}, \mbox{cognitive-concern workflow}~\citep{tian2026cognitiveworkflow}, FinRobot~\citep{yang2024finrobot}, TradingAgents~\citep{xiao2024tradingagents}, InvestorBench~\citep{li2025investorbench}, \mbox{Finance Agent Benchmark}~\citep{bigeard2025financeagentbenchmark}}, fill=roadmapChapter5!50!white, draw=none, line width=0.20pt, rounded corners=1.2pt, edge={draw=roadmapEdge, line width=0.28pt, line cap=round, line join=round}, text=black, inner xsep=5pt, inner ysep=1pt, text width=\roadmapDetailWidth]
    ]
  ]
  [{Optimization (\mbox{\S\ref{sec:optimization}})}, fill=roadmapChapter6, draw=none, line width=0.44pt, rounded corners=1.8pt, edge={draw=roadmapEdge, line width=0.50pt, line cap=round, line join=round}, text=black, inner xsep=5pt, inner ysep=6pt, text width=\roadmapChapterWidth
    [{Optimization Objectives (\mbox{\S\ref{sec:optimization-objectives}})}, fill=roadmapChapter6!80!white, draw=none, line width=0.26pt, rounded corners=1.4pt, edge={draw=roadmapEdge, line width=0.36pt, line cap=round, line join=round}, text=black, inner xsep=5pt, inner ysep=2pt, text width=\roadmapSectionWidth]
    [{Optimization Targets (\mbox{\S\ref{sec:optimization-targets}})}, fill=roadmapChapter6!80!white, draw=none, line width=0.26pt, rounded corners=1.4pt, edge={draw=roadmapEdge, line width=0.36pt, line cap=round, line join=round}, text=black, inner xsep=5pt, inner ysep=2pt, text width=\roadmapSectionWidth]
    [{Optimization Methods (\mbox{\S\ref{sec:optimization-methods}})}, fill=roadmapChapter6!80!white, draw=none, line width=0.26pt, rounded corners=1.4pt, edge={draw=roadmapEdge, line width=0.36pt, line cap=round, line join=round}, text=black, inner xsep=5pt, inner ysep=2pt, text width=\roadmapSectionWidth
      [{{\roadmapSectionFont\textit{Feedback-guided search}}\\AgentPrune~\citep{zhang2025agentprune}, AFlow~\citep{zhang2025aflow}, AgentSquare~\citep{agentsquare2025}, DGM~\citep{dgm2026}, ScoreFlow~\citep{wang2025scoreflow}}, fill=roadmapChapter6!50!white, draw=none, line width=0.20pt, rounded corners=1.2pt, edge={draw=roadmapEdge, line width=0.28pt, line cap=round, line join=round}, text=black, inner xsep=5pt, inner ysep=1pt, text width=\roadmapDetailWidth]
      [{{\roadmapSectionFont\textit{Selection and routing}}\\MasRouter~\citep{yue2025masrouter}, MaAS~\citep{zhang2025maas}, NeuralFSM~\citep{wang2026neuralfsm}, \mbox{SWE-Router}~\citep{swerouter2026}, EcoAct~\citep{ecoact2024}, AgentDropoutV2~\citep{agentdropoutv22026}, DALA~\citep{fan2026dala}}, fill=roadmapChapter6!50!white, draw=none, line width=0.20pt, rounded corners=1.2pt, edge={draw=roadmapEdge, line width=0.28pt, line cap=round, line join=round}, text=black, inner xsep=5pt, inner ysep=1pt, text width=\roadmapDetailWidth]
      [{{\roadmapSectionFont\textit{Experience and context updates}}\\Reflexion~\citep{shinn2023reflexion}, AWM~\citep{wang2025workflowmemory}, ACE~\citep{zhang2026ace}}, fill=roadmapChapter6!50!white, draw=none, line width=0.20pt, rounded corners=1.2pt, edge={draw=roadmapEdge, line width=0.28pt, line cap=round, line join=round}, text=black, inner xsep=5pt, inner ysep=1pt, text width=\roadmapDetailWidth]
      [{{\roadmapSectionFont\textit{Planning and scheduling}}\\ADaPT~\citep{prasad2024adapt}, LATS~\citep{zhou2024lats}, LLMCompiler~\citep{kim2024llm}, Agentix~\citep{luo2026agentix}}, fill=roadmapChapter6!50!white, draw=none, line width=0.20pt, rounded corners=1.2pt, edge={draw=roadmapEdge, line width=0.28pt, line cap=round, line join=round}, text=black, inner xsep=5pt, inner ysep=1pt, text width=\roadmapDetailWidth]
    ]
  ]
  [{Challenges (\mbox{\S\ref{sec:challenges}})}, fit=rectangle, fill=roadmapChapter7, draw=none, line width=0.44pt, rounded corners=1.8pt, edge={draw=roadmapEdge, line width=0.50pt, line cap=round, line join=round}, text=black, inner xsep=5pt, inner ysep=6pt, text width=\roadmapChapterWidth
    [{{\roadmapSectionFont\textit{Reliability over Long-Horizon Execution (\mbox{\S\ref{sec:challenges-long-horizon}})}}\\[0.25ex]\roadmapChallengeRow{Long-horizon state reliability}{Completion verification and recovery}{Temporal validity}}, font=\roadmapDetailFont, fill=roadmapChapter7!50!white, draw=none, line width=0.20pt, rounded corners=1.2pt, edge={draw=roadmapEdge, line width=0.28pt, line cap=round, line join=round}, text=black, inner xsep=5pt, inner ysep=2pt, text width=\roadmapChallengeWidth]
    [{{\roadmapSectionFont\textit{Scalable Multi-Agent Collaboration (\mbox{\S\ref{sec:challenges-multi-agent}})}}\\[0.25ex]\roadmapChallengeRow{Coordination costs at scale}{Shared state management}{Scalable monitoring}}, font=\roadmapDetailFont, fill=roadmapChapter7!50!white, draw=none, line width=0.20pt, rounded corners=1.2pt, edge={draw=roadmapEdge, line width=0.28pt, line cap=round, line join=round}, text=black, inner xsep=5pt, inner ysep=2pt, text width=\roadmapChallengeWidth]
    [{{\roadmapSectionFont\textit{Workflow Execution Across System Boundaries (\mbox{\S\ref{sec:challenges-cross-system}})}}\\[0.25ex]\roadmapChallengeRow{Semantic interoperability}{Authorization across delegation}{Traceability across systems}}, font=\roadmapDetailFont, fill=roadmapChapter7!50!white, draw=none, line width=0.20pt, rounded corners=1.2pt, edge={draw=roadmapEdge, line width=0.28pt, line cap=round, line join=round}, text=black, inner xsep=5pt, inner ysep=2pt, text width=\roadmapChallengeWidth]
  ]
  [{Conclusion (\mbox{\S\ref{sec:conclusion}})}, fill=roadmapChapter8, draw=none, line width=0.44pt, rounded corners=1.8pt, edge={draw=roadmapEdge, line width=0.50pt, line cap=round, line join=round}, text=black, inner xsep=5pt, inner ysep=6pt, text width=\roadmapChapterWidth]
  ]
\end{forest}%
\endgroup
    }
	\caption{Organization of this survey and representative topics.}
	\label{fig:survey-structure}
\end{figure*}

This survey addresses these needs through a unified analysis of workflow design, software support, and optimization, and identifies open questions and future research directions. Figure~\ref{fig:survey-structure} presents the organization of the survey. The main contributions are as follows:

\begin{itemize}
\item We distinguish agent execution, workflow orchestration, and runtime coordination and integrate them into a layered model with governance across layers. This perspective provides a common basis for analyzing workflow organization and execution independently of particular development frameworks.

\item We define 30 capability criteria across 10 dimensions and apply them to 32 frameworks and platforms spanning four construction paradigms. The comparison characterizes documented capability support and limitations relevant to workflow implementation and framework selection.

\item We identify five application requirement dimensions and three workflow forms to guide workflow design, framework selection, and evaluation.

\item We relate optimization methods to their objectives and the workflow components they modify. The analysis examines their applicability and reported gains alongside optimization investment and execution costs.

\item We synthesize open challenges in long-horizon reliability, scalable multi-agent collaboration, and execution across system boundaries. Building on the preceding analyses, we identify research questions and outline directions for future investigation.
\end{itemize}

\begin{samepage}
\section{Background}
\label{sec:background}
Agent workflows build on earlier approaches to organizing task activities. This section reviews five representative workflow paradigms and establishes the definition and scope of agent workflows in this survey. It also clarifies their relationships with LLM-based workflows and multi-agent systems.

\end{samepage}

\subsection{Workflow Paradigms}
\label{sec:background-workflow-paradigms}
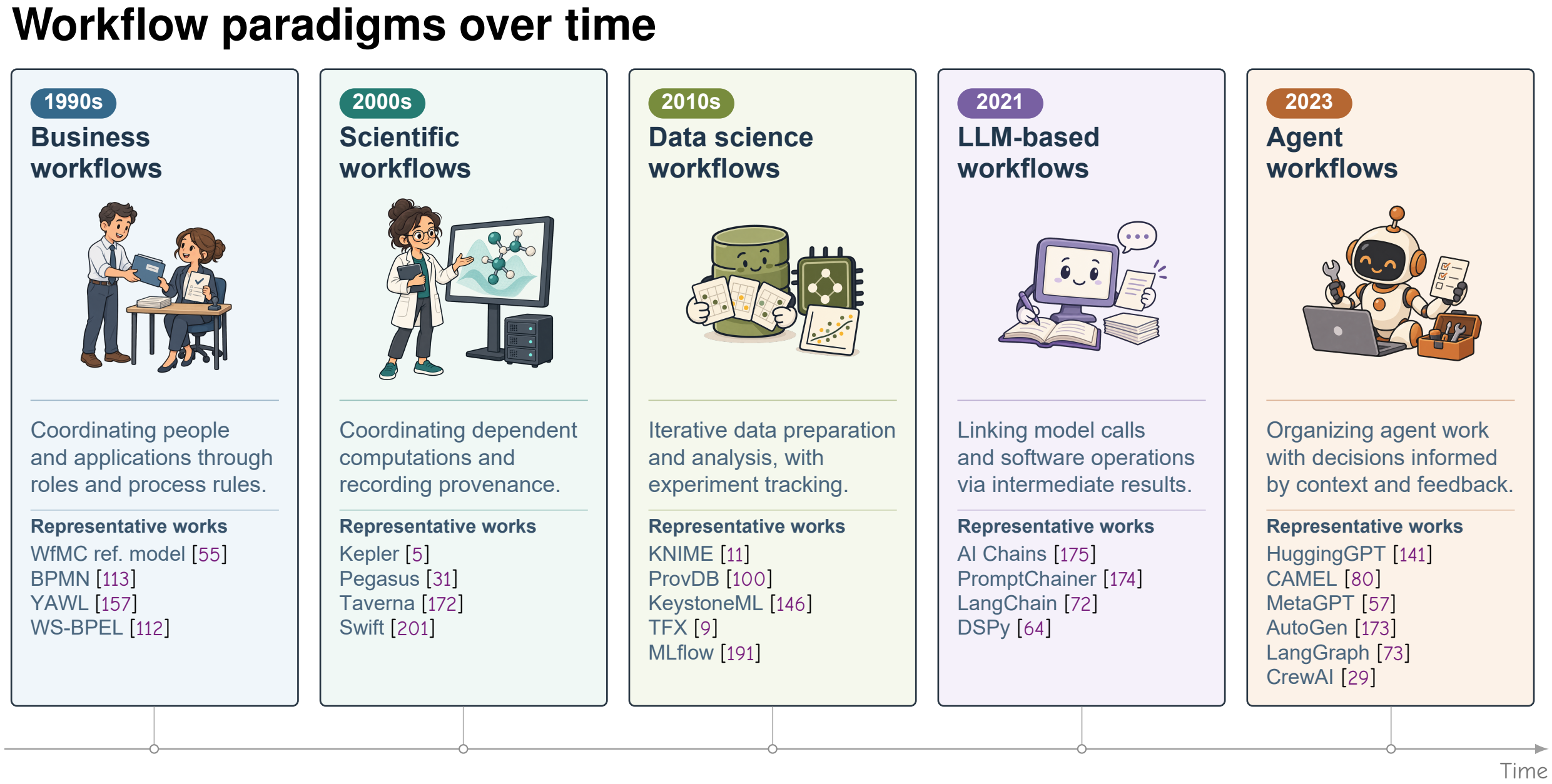
\begin{figure}[!tp]
\centering
\begin{tikzpicture}
  \node[anchor=south west,inner sep=0pt] (workflowcards) at (0,0)
    {\includegraphics[width=\linewidth]{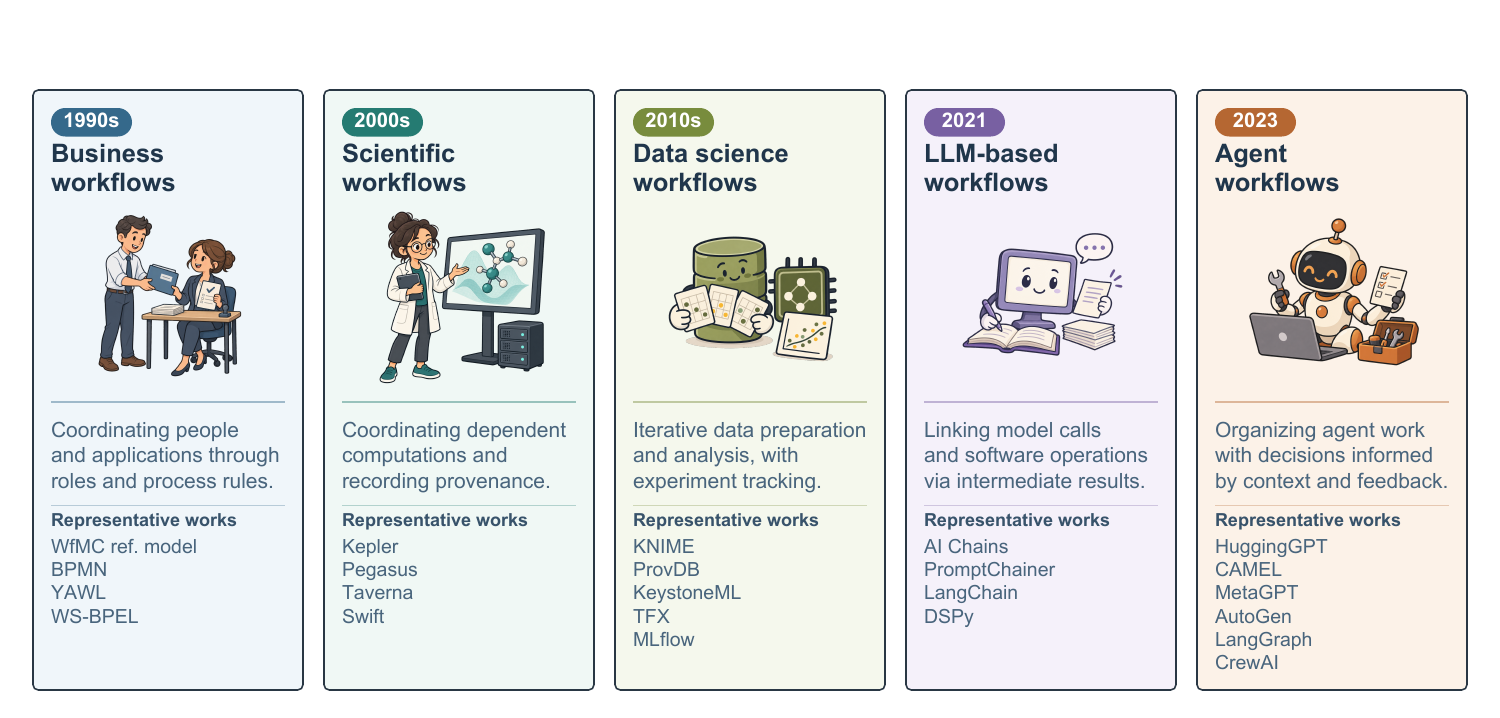}};
  \pgfmathsetlengthmacro{\workflowcitefontsize}{0.013*\linewidth}
  \pgfmathsetlengthmacro{\workflowciteleading}{0.0156*\linewidth}
  \tikzset{workflowcite/.style={anchor=base west,inner sep=0pt,outer sep=0pt,
    font={\sffamily\fontsize{\workflowcitefontsize}{\workflowciteleading}\selectfont}}}
  \begin{scope}[x={(workflowcards.south east)},y={(workflowcards.north west)}]
    \definecolor{workflowheading}{HTML}{000000}
    \pgfmathsetlengthmacro{\workflowheadingfontsize}{0.028*\linewidth}
    \pgfmathsetlengthmacro{\workflowheadingleading}{0.034*\linewidth}
    \node[anchor=north west,inner sep=0pt,text=workflowheading,
      font={\fontfamily{phv}\bfseries\fontsize{\workflowheadingfontsize}{\workflowheadingleading}\selectfont}]
      at (0.022,0.956) {Workflow paradigms over time};
    \node[workflowcite] at (0.1355127,0.2283175) {\citep{hollingsworth1995workflow}};
    \node[workflowcite] at (0.0755591,0.1958907) {\citep{omg2013bpmn}};
    \node[workflowcite] at (0.0748418,0.1634639) {\citep{van2005yawl}};
    \node[workflowcite] at (0.0965127,0.1310371) {\citep{oasis2007wsbpel}};
    \node[workflowcite] at (0.2695781,0.2283175) {\citep{altintas2004kepler}};
    \node[workflowcite] at (0.2825908,0.1958907) {\citep{deelman2015pegasus}};
    \node[workflowcite] at (0.2796899,0.1634639) {\citep{wolstencroft2013taverna}};
    \node[workflowcite] at (0.2601709,0.1310371) {\citep{zhao2007swift}};
    \node[workflowcite] at (0.4671709,0.2283175) {\citep{berthold2008knime}};
    \node[workflowcite] at (0.4707891,0.1958907) {\citep{miao2017provdb}};
    \node[workflowcite] at (0.4982617,0.1634639) {\citep{sparks2017keystoneml}};
    \node[workflowcite] at (0.4505527,0.1310371) {\citep{baylor2017tfx}};
    \node[workflowcite] at (0.4671772,0.0986103) {\citep{zaharia2018accelerating}};
    \node[workflowcite] at (0.6763608,0.2283175) {\citep{wu2022aichains}};
    \node[workflowcite] at (0.7074263,0.1958907) {\citep{wu2022promptchainer}};
    \node[workflowcite] at (0.6828862,0.1634639) {\citep{langchain_github2026}};
    \node[workflowcite] at (0.6532300,0.1310371) {\citep{khattab2024dspy}};
    \node[workflowcite] at (0.8891499,0.2283175) {\citep{shen2023hugginggpt}};
    \node[workflowcite] at (0.8587891,0.1958907) {\citep{li2023camel}};
    \node[workflowcite] at (0.8696245,0.1634639) {\citep{hong2024metagpt}};
    \node[workflowcite] at (0.8653145,0.1310371) {\citep{wu2024autogen}};
    \node[workflowcite] at (0.8790508,0.0986103) {\citep{langgraph_github2026}};
    \node[workflowcite] at (0.8566182,0.0661836) {\citep{crewai_github2026}};
    \draw[draw=black!38,line width=0.45pt,->,>=latex]
      (0.018,-0.018) -- (0.987,-0.018);
    \foreach \workflowx in {0.112,0.306,0.500,0.694,0.888} {
      \draw[draw=black!30,line width=0.35pt]
        (\workflowx,0.0376569) -- (\workflowx,-0.018);
      \draw[draw=black!45,fill=white,line width=0.4pt]
        (\workflowx,-0.018) circle[radius=1.25pt];
    }
    \node[anchor=north east,inner sep=0pt,text=black!55,
      font={\sffamily\fontsize{7}{8}\selectfont}]
      at (0.987,-0.035) {Time};
  \end{scope}
\end{tikzpicture}
\caption{Five representative workflow paradigms, their main emphases, and selected works. Dates identify selected developments. Temporal spacing is schematic, and the paradigms coexist and overlap.}
\label{fig:workflow-paradigms}
\end{figure}

A workflow organizes related activities toward an intended outcome. It describes how activities connect~\citep{van2003workflow}, what information they exchange, and which people or components perform them~\citep{hollingsworth1995workflow}. We review the development of workflows, focusing on five representative workflow paradigms. Figure~\ref{fig:workflow-paradigms} summarizes selected milestones across these paradigms.

Business workflows organize procedures such as approvals and order processing across people and software applications~\citep{hollingsworth1995workflow}. They specify who performs each activity, what information it requires, and the conditions under which a case proceeds~\citep{van2013business}. These procedures coordinate automated operations with human participation and can include branches, repeated activities, and exceptions that require a different path or human judgment~\citep{omg2013bpmn}.

Scientific workflows organize analyses, simulations, and data services into computational investigations~\citep{altintas2004kepler}. They specify which intermediate results each computation requires before it can proceed and coordinate dependent steps across computing resources~\citep{deelman2015pegasus}. Researchers can reuse workflow descriptions across analyses~\citep{liew2016scientific} and share or adapt pipelines that combine distributed services with local tools~\citep{wolstencroft2013taverna}. Provenance records link source data, processing steps, and reported results to help researchers inspect and reproduce an analysis~\citep{atkinson2017scientific}.

Data science workflows organize data preparation, integration, analysis, and visualization. They share applications and systems with scientific workflows, particularly in data-intensive research~\citep{wang2014bigdataworkflows}. As analysts inspect results, revise datasets, or compare alternative analyses, records of data transformations link datasets to the steps that produced them~\citep{miao2017provdb}. When an analysis uses machine learning, preprocessing and feature extraction feed model training~\citep{sparks2017keystoneml}, evaluation, and prediction~\citep{baylor2017tfx}. Experiment records link code, model choices, and results across iterations~\citep{zaharia2018accelerating}. For deployed models, workflows can track model versions and deployment status, monitor performance, and support retraining when needed~\citep{kreuzberger2023machine}.

In 2020, GPT-3~\citep{brown2020language} showed that LLMs could perform different language tasks using prompts and examples. LLM-based workflows organize model calls as steps in a larger task. AI Chains~\citep{wu2022aichains}, first circulated in 2021, provides an early example by decomposing tasks into smaller operations and passing outputs from one step to the next. Prompts specify the work of each step, while intermediate results connect successive operations and allow users to inspect and revise the process. Model calls can also be combined with retrieval~\citep{lewis2020retrieval}, data transformations, and other software operations~\citep{wu2022promptchainer}.

\begingroup
\clubpenalty=10000
Agents participated in workflows before LLMs~\citep{chang1996agentworkflow}. LLM agents choose actions in response to observations~\citep{yao2023react}. WebGPT, first reported in 2021, used browsing and evidence collection to answer questions~\citep{nakano2022webgptbrowserassistedquestionansweringhuman}. By 2023, frameworks supported both prescribed procedures~\citep{hong2024metagpt} and exchanges of intermediate results through agent conversations~\citep{wu2024autogen}, allowing local decisions within an overall procedure.
\par
\endgroup

Workflows also support continuous integration and delivery (CI/CD) in software development~\citep{githubActionsDocs}, data integration through extract, transform, and load (ETL) operations~\citep{wang2014bigdataworkflows}, and robotic process automation (RPA)~\citep{uipathRpa}.

\subsection{Definition and Scope}
\label{sec:background-definition-scope}
In this survey, \emph{agent} refers to an LLM-based agent~\citep{xi2025rise}. An agent can use an LLM to plan and select actions~\citep{wang2024survey} and adjust its subsequent actions in response to feedback from the environment~\citep{yao2023react}. We define an agent workflow as follows.

\begin{tcolorbox}[
  enhanced,
  frame hidden,
  colback=white,
  coltext=black,
  boxrule=0pt,
  sharp corners,
  borderline west={0.9pt}{0pt}{surveyblueborder},
  boxsep=0pt,
  left=8pt,
  right=0pt,
  top=3pt,
  bottom=3pt,
  before skip=1.1em,
  after skip=1.1em
]
An {\bfseries agent workflow} is a task process that organizes the activities of one or more LLM-based agents toward an intended outcome.
\end{tcolorbox}

A request is a single input instance of a task. We use \emph{output} for the information or artifact produced by execution, \emph{outcome} for the task-level effect achieved, and \emph{result} as a general term covering both.

A single-agent workflow involves one agent, which may perform several activities within the task~\citep{yang2024swe}. A multi-agent workflow involves two or more agents~\citep{li2023camel}. Humans and other components may also perform activities within the workflow~\citep{wu2024autogen}. Task instructions, intermediate results, and feedback passed between activities provide context for subsequent work~\citep{hong2024metagpt}.

An \emph{LLM-based workflow} uses LLMs within a task process~\citep{wu2022aichains} and may involve agents as participants~\citep{hong2024metagpt}. Under our definition, agent workflows therefore fall within this broader category. \citet{anthropic2024building} distinguishes workflows organized through predefined code paths from agents that dynamically direct their own processes and tool use. The article's workflow patterns~\citep{anthropic2024building} include model-based routing, iterative feedback, and dynamic task decomposition. Our term \emph{agent workflow} describes task organization across different control arrangements, including predefined procedures in which agents can make decisions within their assigned activities~\citep{hong2024metagpt}, as well as arrangements adjusted during execution~\citep{wu2024autogen}.

For workflows involving multiple agents, a related concept is the multi-agent system (MAS), which consists of interacting agents~\citep{guo2024large}. Research on multi-agent systems predates LLMs, with early work on cooperation~\citep{durfee1987coherent}, coordination~\citep{durfee1991partial}, and negotiation~\citep{smith1980contract}. A multi-agent workflow describes how agents' activities are organized toward a task outcome, whereas the system perspective concerns the participating agents and their interactions. Both descriptions can apply to the same application, and MAS research also examines workflow organization~\citep{li2024llmmas}.

\section{Architecture}
\label{sec:architecture}
Agent workflow architecture concerns how individual agents act and how their activities are organized and coordinated. Following the definition in Section~\ref{sec:background-definition-scope}, this section examines three architectural concerns independently of particular development frameworks and integrates them into a layered model with governance across layers.

Agent execution captures the stateful loop through which an LLM-based agent advances a task~\citep{wang2024survey,xi2025rise}. Workflow orchestration defines how execution units are arranged and related~\citep{anthropic2024building,openai2025newtoolsagents}. The arrangement may also be revised at runtime~\citep{yue-etal-2026-static}. Runtime coordination maintains execution within the current arrangement and propagates orchestration revisions across affected units~\citep{adimulam2026orchestration}.

We represent this architecture as the following analytical abstraction, independent of any specific implementation:
\[
\mathcal{W} := \left\langle g, \mathcal{A}, \mathcal{O}, \mathcal{C}, \mathcal{R}, \Omega \right\rangle.
\]
Here, \(g\) denotes the workflow-level task specification, including its intended outcome and expected outputs. \(\mathcal{A}\) is the set of participating LLM-based agents. \(\mathcal{O}\) specifies how execution units are arranged and connected. It also records their responsibilities and control paths. \(\mathcal{C}\) comprises the runtime mechanisms that maintain coherent execution within that arrangement. \(\mathcal{R}\) denotes the external resources available to the workflow, including tools and data sources as well as service or environment access. \(\Omega\) is the cross-layer governance context. It constrains permissions and budgets through guardrails and policies, while retaining traces and exception records for audit.

\subsection{Agent Execution}
\label{sec:architecture-agent-execution}
At the agent level, an LLM-based agent acts on information from the user or environment and on messages produced elsewhere in the workflow. It selects actions and incorporates the resulting feedback into later decisions. These inputs form its current execution context. Memory and reasoning shape how the agent uses that context, while tool access and local constraints bound the actions it can take~\citep{wang2024survey,xi2025rise,bolin2026unrolling}.

Let \(A_i \in \mathcal{A}\) denote an agent participating in the workflow. At logical step \(t\), its internal execution state depends on the workflow-level task specification \(g\), current execution context \(c_{i,t}\), memory state \(M_{i,t}\), local constraints \(\Gamma_i\), and governance context \(\Omega\). The agent then selects an action through its decision policy:
\[
\begin{aligned}
s_{i,t}
&=
f_i\bigl(
g,
c_{i,t},
M_{i,t};
\Gamma_i,
\Omega
\bigr),\\
u_{i,t}
&\sim
\pi_i\bigl(
\cdot \mid
s_{i,t},
\mathcal{T}_i;
\Gamma_i,
\Omega
\bigr).
\end{aligned}
\]
Here, \(f_i\) is the state-construction function, and \(s_{i,t}\) is the resulting internal execution state. The workflow-level specification \(g\) provides the overall objective, while \(c_{i,t}\) contains the task and runtime information currently available to \(A_i\). The decision policy \(\pi_i\) governs selection of the next action \(u_{i,t}\), and the interface \(\mathcal{T}_i\) determines how the agent accesses tools and other resources in \(\mathcal{R}\). An action may produce a natural-language response or a message to another unit. It may instead invoke a tool or update an artifact; in some workflows, it delegates a task or acts on the environment. Executing the action produces feedback that may update \(c_{i,t}\) and \(M_{i,t}\) before the next logical step. Reasoning-and-acting methods such as ReAct couple reasoning with action and subsequent observation~\citep{yao2023react}. Feedback-based methods such as Reflexion use execution results or self-reflection to revise later decisions and update state~\citep{shinn2023reflexion}.

\subsection{Workflow Orchestration}
\label{sec:architecture-orchestration}
Workflow orchestration arranges agent execution loops and other execution units into an executable task process. It defines task decomposition and dependencies, then specifies how execution moves between units and where responsibility lies. It also governs resource routing and the synthesis of intermediate results~\citep{openai2025newtoolsagents,anthropic2024building,adimulam2026orchestration}. We analyze orchestration along three dimensions. \textit{Control-flow structure} describes how execution progresses, and \textit{agent topology} describes how responsibilities are distributed. A third dimension concerns when the orchestration structure is fixed and how much it can change during execution. We refer to this as \textit{structural commitment and adaptation}.

\textbf{Control-flow structure.} The ordering, dependencies, and permissible paths among execution units determine how work progresses. Sequential pipelines and conditional branches provide ordered or selective progression. Parallel fan-out--fan-in allows concurrent work, while iterative loops and hierarchical decomposition support repeated or nested execution. These choices do not determine how decision-making responsibility is distributed. A single agent may traverse a branching workflow or issue parallel tool calls, whereas multiple agents may participate in a sequential handoff.

\textbf{Agent topology.} This dimension specifies how execution responsibility is distributed among agents in the workflow and how their outputs are connected. A \textit{single-agent workflow} contains one stateful LLM-based agent. A \textit{multi-agent workflow} contains two or more stateful LLM-based agents. Manager--worker and lead-agent--subagent structures assign differentiated responsibilities. Peer arrangements may instead use direct collaboration or structured debate, including committee-style interaction. AutoGen and CAMEL illustrate different forms of agent interaction: AutoGen supports flexible conversational patterns~\citep{wu2024autogen}, whereas CAMEL organizes role-based interaction~\citep{li2023camel}. Multi-agent designs can distribute specialized work and run independent tasks in parallel, but they introduce handoff and coordination costs. Empirical studies report that additional agents can introduce specification defects and information loss~\citep{NEURIPS2025_b1041e52}. Performance also does not improve monotonically with agent count~\citep{kim2026capable}. Topology selection should therefore depend on how readily the task can be decomposed and how tightly context is coupled, subject to the operating constraints of the workflow.

\textbf{Structural commitment and adaptation.} This temporal dimension describes when control-flow structure and agent topology are fixed or revised. Workflows may rely on reusable templates defined before deployment. They may also instantiate the roles and dependency structure for each request, with resource routes chosen accordingly. Partially adaptive workflows retain a stable global structure while revising selected paths or agent assignments during execution. AgentVerse illustrates this form of runtime adaptation by adjusting agent-group composition in response to evaluation feedback~\citep{chen2024agentverse}. Fixing structure earlier can improve reproducibility and auditability. Later commitment can provide more task-specific flexibility, but it complicates post-hoc analysis. 

\subsection{Runtime Coordination}
\label{sec:architecture-runtime-coordination}
Runtime coordination operates within the arrangement defined by orchestration. It keeps shared context and execution progress consistent across participating units, while carrying intermediate results or recovery information when needed~\citep{adimulam2026orchestration}. When coordination mechanisms detect a need for structural change, orchestration revises the arrangement. Coordination then carries that revision to the affected units. In the workflow tuple, \(\mathcal{C}\) comprises the mechanisms that synchronize execution and surface changes that require orchestration updates. Once the arrangement changes, these mechanisms propagate the revision across agents and tools, including nested sub-workflows~\citep{openai2025newtoolsagents}. Without such coordination, execution units may operate with incomplete context. They may also produce conflicting results or respond inconsistently to tool and environmental feedback. Table~\ref{tab:orchestration-coordination} summarizes representative orchestration patterns and coordination mechanisms, highlighting the mutual influence and linkage between them.

\definecolor{awHeadText}{HTML}{285A89}   
\definecolor{awDesc}{HTML}{50575E}       
\definecolor{awSub}{HTML}{50575E}        
\definecolor{awBracket}{HTML}{B9C6CC}    
\definecolor{awLinkLine}{HTML}{6C93BB}   
\definecolor{awLinkDot}{HTML}{285A89}    
\def\awLineR{0.83\textwidth}

\begin{table*}[!tp]
\centering
\caption{Representative workflow orchestration patterns and runtime coordination mechanisms, organized by architectural role and linked through their execution requirements.}
\label{tab:orchestration-coordination}
\begingroup
\footnotesize
\def\awXG{0pt}                  
\def\awXB{0.105\textwidth}      
\def\awXL{0.12\textwidth}       
\def\awXDotL{0.415\textwidth}   
\def\awXDotR{0.485\textwidth}   
\def\awXR{0.55\textwidth}       
\def\awBend{0.035\textwidth}    
\newcommand{\awItem}[7]{%
  \coordinate (#1) at (#2,#4);
  \node[anchor=base west, inner sep=0pt] at (#3,#4+0.08cm)
    {\textbf{#5}~\citep{#6}};
  \node[anchor=base west, inner sep=0pt] at (#3,#4-0.27cm)
    {\textcolor{awDesc}{#7}};%
}
\newcommand{\awLink}[2]{%
  \draw[awLinkLine, line width=0.45pt]
    (#1) .. controls +(\awBend,0) and +(-\awBend,0) .. (#2);%
}
\begin{tikzpicture}
\draw[line width=0.8pt] (0,1.20cm)  -- (\awLineR,1.20cm);
\draw[line width=0.4pt] (0,0.45cm)  -- (\awLineR,0.45cm);
\draw[line width=0.8pt] (0,-6.15cm) -- (\awLineR,-6.15cm);

  \node[anchor=base west, inner sep=0pt, font=\small\bfseries, text=awHeadText]
    at (\awXL,0.75cm) {A. Workflow Orchestration};
  \node[anchor=base west, inner sep=0pt, font=\small\bfseries, text=awHeadText]
    at (\awXR,0.75cm) {B. Runtime Coordination};

  \node[anchor=west, inner sep=0pt, align=left, font=\footnotesize\itshape, text=awSub]
    at (\awXG,-1.275cm) {Control-flow\\structure};
  \draw[awBracket, line width=0.5pt] (\awXB,0.38cm) -- (\awXB,-2.93cm);

  \node[anchor=west, inner sep=0pt, align=left, font=\footnotesize\itshape, text=awSub]
    at (\awXG,-4.025cm) {Agent\\topology};
  \draw[awBracket, line width=0.5pt] (\awXB,-3.22cm) -- (\awXB,-4.83cm);

  \node[anchor=west, inner sep=0pt, align=left, font=\footnotesize\itshape, text=awSub]
    at (\awXG,-5.50cm) {Structural\\adaptation};
  \draw[awBracket, line width=0.5pt] (\awXB,-5.12cm) -- (\awXB,-5.88cm);

  \awItem{seq}{\awXDotL}{\awXL}{0cm}%
    {Sequential}{lewis2020retrieval,shen2023hugginggpt}%
    {Passes each step's output forward.}
  \awItem{cond}{\awXDotL}{\awXL}{-0.85cm}%
    {Conditional}{chen2024tmlr-frugalgpt,jeong2024adaptive,anthropic2024building}%
    {Routes input by runtime state.}
  \awItem{par}{\awXDotL}{\awXL}{-1.70cm}%
    {Parallel}{kim2024llm,wang2025mixture}%
    {Runs branches concurrently, joins.}
  \awItem{iter}{\awXDotL}{\awXL}{-2.55cm}%
    {Iterative}{anthropic2024building,madaan2023self,shinn2023reflexion}%
    {Loops generate, evaluate, revise.}
  \awItem{plan}{\awXDotL}{\awXL}{-3.60cm}%
    {Plan-and-execute}{shen2023hugginggpt,kim2024llm,hong2024metagpt}%
    {Plans subtasks, then executes them.}
  \awItem{role}{\awXDotL}{\awXL}{-4.45cm}%
    {Role-based team}{wu2024autogen,hong2024metagpt,li2023camel,qian2024chatdev}%
    {Assigns specialized roles to agents.}
  \awItem{dyn}{\awXDotL}{\awXL}{-5.50cm}%
    {Dynamic}{jeong2024adaptive,chen2024agentverse,openai_agents_orchestration}%
    {Reconfigures structure mid-run.}

  \awItem{msg}{\awXDotR}{\awXR}{0cm}%
    {Message passing}{wu2024autogen,li2023camel,linuxfoundation2026a2a}%
    {Exchanges structured messages.}
  \awItem{sync}{\awXDotR}{\awXR}{-0.917cm}%
    {Progress synchronization}{openai_agents_sessions}%
    {Aligns agents at checkpoints.}
  \awItem{aggr}{\awXDotR}{\awXR}{-1.833cm}%
    {Result aggregation}{chan2024chateval,wang2025mixture,du2024improving}%
    {Merges outputs into one result.}
  \awItem{hand}{\awXDotR}{\awXR}{-2.750cm}%
    {Runtime handoff}{openai_agents_handoffs,linuxfoundation2026a2a,openai_agents_orchestration}%
    {Transfers task control.}
  \awItem{retry}{\awXDotR}{\awXR}{-3.667cm}%
    {Retry and repair}{shinn2023reflexion,openai_agents_guardrails,openai_agents_tracing}%
    {Re-executes or revises failed steps.}
  \awItem{shared}{\awXDotR}{\awXR}{-4.583cm}%
    {Shared workspace}{hong2024metagpt,openai2026agentssdk,openai_agents_sessions}%
    {Provides a shared read--write store.}
  \awItem{arb}{\awXDotR}{\awXR}{-5.500cm}%
    {Conflict arbitration}{du2024improving,openai_agents_guardrails,chan2024chateval}%
    {Resolves contradictory outputs.}

  \awLink{seq}{msg}
  \awLink{cond}{hand}
  \awLink{par}{sync}
  \awLink{par}{aggr}
  \awLink{iter}{retry}
  \awLink{plan}{sync}
  \awLink{plan}{aggr}
  \awLink{role}{msg}
  \awLink{role}{shared}
  \awLink{role}{arb}
  \awLink{dyn}{hand}
  \awLink{dyn}{retry}

  \foreach \p in {seq,cond,par,iter,plan,role,dyn,msg,sync,aggr,hand,retry,shared,arb}
    \fill[awLinkDot] (\p) circle (1.1pt);
\end{tikzpicture}
\par\vspace{3pt}

\endgroup
\end{table*}

\textbf{Runtime state.} At logical step \(t\), \(B_t\) denotes the shared workspace, blackboard, artifact store, or other shared state maintained by the workflow. The coordination state
\(\kappa_t\) records information needed to keep execution coherent, such as unfinished subtasks, blocking dependencies, conflicts, retries, confidence signals, budget usage, arbitration outcomes, and recovery status. \(\mathbf{m}_t\) collects messages, notifications, and handoff signals exchanged among participating execution units. \(\mathbf{r}_t\) collects the results, observations, evaluation signals, and errors produced by these units.

\textbf{Coordination transition.} Runtime coordination jointly updates the shared workspace and the coordination state as execution proceeds:
\[
\bigl(B_{t+1},\kappa_{t+1}\bigr)
=
\Phi_{\mathcal{C}}\bigl(
B_t,
\kappa_t,
\mathbf{r}_t,
\mathbf{m}_t;
\mathcal{O},
\Omega
\bigr).
\]
Here, \(\Phi_{\mathcal{C}}\) is the joint state transition induced by the runtime coordination mechanisms in \(\mathcal{C}\). The unindexed \(\mathcal{O}\) denotes the arrangement in force for the current transition. Orchestration may revise that arrangement before the next transition. The governance context \(\Omega\) constrains permissible updates, which the governance plane records for audit. The abstraction leaves the update order and implementation unspecified.

\textbf{Execution alignment.} Runtime coordination keeps each unit's local state consistent with shared workflow progress and current dependencies~\citep{adimulam2026orchestration,openai2025newtoolsagents}. A failed retrieval operation, for example, may leave one agent with incomplete context. Its effects can then appear elsewhere in the workflow: a dependent task may be delayed, or another branch may produce an incompatible artifact. Coordination reconciles the affected local state with the shared workflow state during continued execution or recovery.

\textbf{Coordination trade-offs.} Coordination costs arise when participating units exchange information or validate and integrate one another's outputs. Collaboration is most useful when the agents contribute information that is complementary rather than redundant~\citep{yang2026understanding}. Communication and verification can improve consistency, and integration can support recovery. These mechanisms also add latency and may create centralization bottlenecks or make responsibility harder to trace.

\subsection{The Layered Stack and Governance}
\label{sec:architecture-stack-governance}
\begin{figure}[!tp]
    \centering
    \includegraphics[width=\linewidth,trim=18bp 8bp 18bp 14bp,clip]{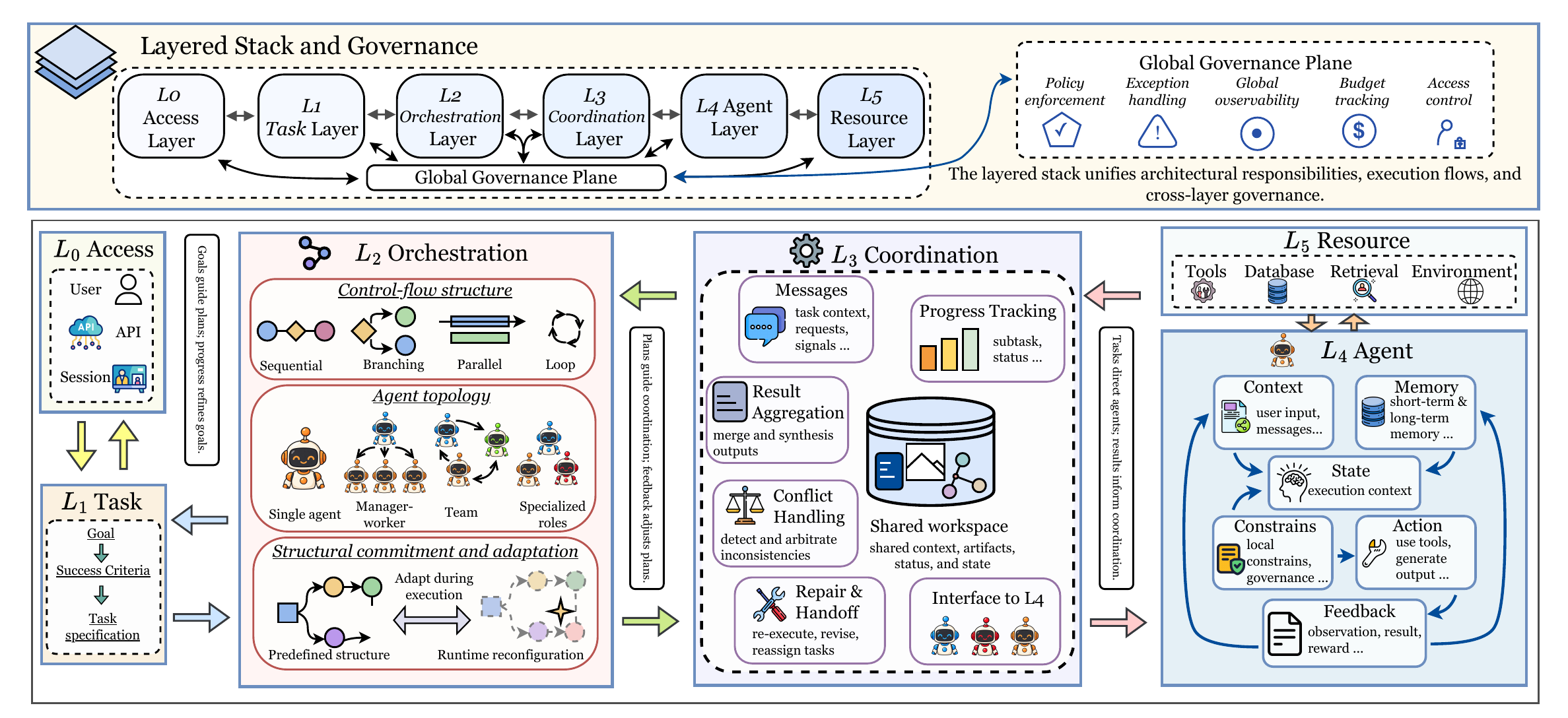}
    \caption{
        Layered architecture of an agent workflow.
    }
    \label{fig:agent-workflow-stack}
\end{figure}

The workflow tuple
\(
\mathcal{W}
=
\langle
g,\mathcal{A},\mathcal{O},\mathcal{C},\mathcal{R},\Omega
\rangle
\)
identifies the principal constituents of an agent workflow, but these constituents do not play identical architectural roles.
Accordingly, we organize them into a layered stack
\[
\mathcal{S}
=
\langle
L_0,L_1,L_2,L_3,L_4,L_5;\Omega
\rangle,
\]
which separates functional responsibilities while treating governance as a cross-layer plane. The purpose of this stack is not to prescribe a software implementation, but to make explicit how task intent is progressively translated into execution and how execution results propagate back through the system. Figure~\ref{fig:agent-workflow-stack} shows the layered stack.

\textbf{Layered responsibilities.}
Each layer answers a distinct architectural question. The access layer \(L_0\) defines how a request enters the workflow and establishes the request and session boundary~\citep{mozannar2025magentic,wu2024autogen}. The task layer \(L_1\) specifies what the workflow is intended to achieve through the task specification \(g\), including relevant constraints and success criteria~\citep{shen2023hugginggpt}. The orchestration layer \(L_2\) determines how execution is structurally organized through the orchestration structure \(\mathcal{O}\)~\citep{hong2024metagpt}. The coordination layer \(L_3\) realizes and regulates this structure at runtime through \(\mathcal{C}\), synchronizing messages, shared state, and so on~\citep{gao2024agentscope}. The agent layer \(L_4\) contains the agent set \(\mathcal{A}\)~\citep{wu2024autogen,yao2023react}. The resource layer \(L_5\) contains the external resources \(\mathcal{R}\)~\citep{schick2023toolformer}. Across all of these layers, the governance plane \(\Omega\) imposes permissions, budgets, safety constraints, and audit requirements.

This layered view also clarifies why the elements of \(\mathcal{W}\) are not analyzed at equal granularity in the preceding sections ~\citep{hong2024metagpt,gao2024agentscope,sharma2026agent}. The coordination and agent components---\ \(\mathcal{C}\) and \(\mathcal{A}\)---form the internal execution architecture of the workflow and therefore require detailed mechanism-level analysis. By contrast, \(\mathcal{O}\), \(g\), \(\mathcal{R}\), and \(\Omega\) define the task, capability, and governance contexts within which execution proceeds. They remain essential constituents of the workflow, but their architectural roles are better understood through their interaction with the execution layers than as parallel execution mechanisms.

\textbf{Cross-layer execution flow.} 
The layered stack connects the functional components of an agent workflow through two complementary flows. In the top-down direction, task objectives guide orchestration, which structures the execution process and establishes the relationships among participating units~\citep{shen2023hugginggpt,hong2024metagpt}. Runtime coordination then manages their interactions as agents make decisions and access external resources~\citep{wu2024autogen,gao2024agentscope}. In the bottom-up direction, resource outputs and agent observations provide feedback for coordination, inform subsequent execution decisions, and contribute to task-level progress~\citep{yao2023react,shinn2023reflexion,wang2024voyager}. For example, a tool result may update an agent's local state, trigger coordination among participating units, or lead to a new execution path. Throughout this process, the governance plane \(\Omega\) applies constraints and records execution across layers. Together, these interactions connect task specification, execution organization, runtime behavior, and feedback within a unified workflow architecture.

\textbf{Architectural dependencies and failure propagation.}
The layered view also makes cross-layer dependencies and failure paths explicit. Failures introduced at a higher layer may propagate downward~\citep{hong2024metagpt,NEURIPS2025_b1041e52}. For example, an underspecified or incorrect task at \(L_1\) may induce an inappropriate orchestration structure at \(L_2\). That structure may lead to unsuitable assignments or synchronization behavior at \(L_3\), then to incorrect agent actions at \(L_4\), and ultimately to ineffective or unsafe resource operations at \(L_5\)~\citep{liu2024agentbench,debenedetti2024agentdojo}. Conversely, failures originating at lower layers propagate upward as feedback. A failed tool call at \(L_5\), for instance, becomes an observation at \(L_4\). It may trigger retry or repair at \(L_3\), and can eventually cause replanning at \(L_2\) or a reassessment of task progress at \(L_1\)~\citep{gao2024agentscope,wang2024voyager,shinn2023reflexion}.

The governance plane \(\Omega\) intersects these propagation paths rather than occupying a single stage ~\citep{calboreanu2026lattice}. It may prevent an unsafe action or restrict access before execution ~\citep{karuppuchamy2026governed}. After a failure, it may record an exception or require human approval before recovery continues. The layered stack therefore serves as both a decomposition of architectural responsibilities and a view of how execution evolves across layers. It also shows where feedback and failures meet governance.

\textbf{Protocol interfaces.}
Interoperability protocols may expose selected boundaries of this stack without defining the stack itself. For example, MCP primarily standardizes access between agents and external tools or data sources~\citep{mcp2025specification}, while A2A supports communication and delegation among agents across heterogeneous systems~\citep{linuxfoundation2026a2a}. Such protocols therefore implement interfaces between execution components, whereas the layered stack describes the architectural responsibilities and dependencies that remain present regardless of the specific protocol used.

\FloatBarrier
\section{Frameworks}
\label{sec:frameworks}

Development frameworks and platforms provide software support for constructing and running agent workflows. This section groups 32 frameworks and platforms into four construction paradigms and assesses their capabilities against 30 criteria across 10 dimensions. The comparison examines documented support and capability combinations to inform framework selection and identify additional implementation needs.
\subsection{Construction Paradigms}
\label{sec:frameworks-construction-paradigms}

\begin{figure}[!tp]
    \centering
    \includegraphics[width=0.85\linewidth]{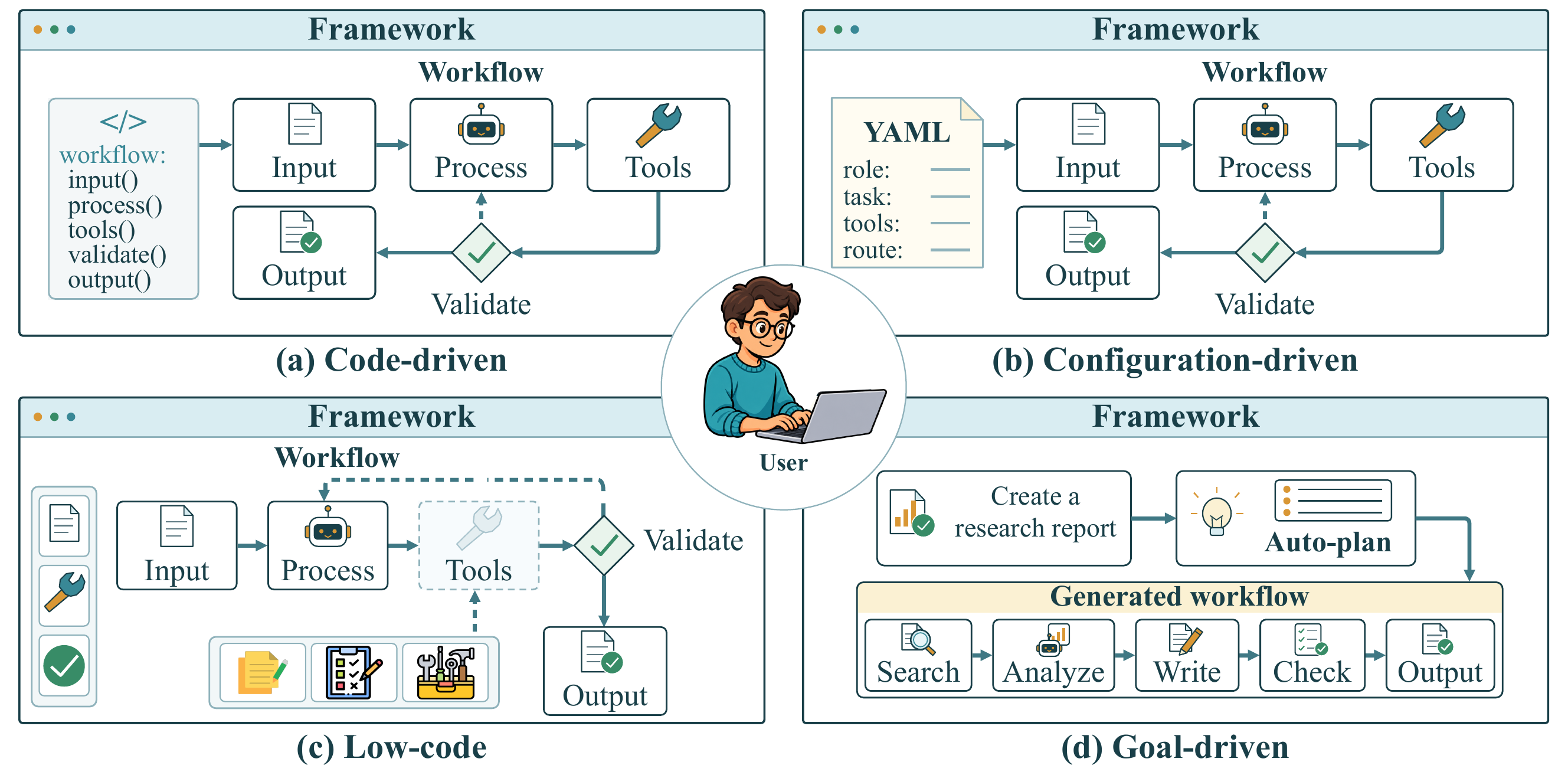}
    \caption{Four construction paradigms for agent workflow frameworks.}
    \label{fig:construction-paradigms}
\end{figure}

Frameworks differ in how users define a workflow. Some rely mainly on code, others on configuration files or visual editors, and some accept a goal and generate parts of the workflow automatically. We classify each framework by the method it emphasizes most. The categories may overlap and do not rank the frameworks. Figure~\ref{fig:construction-paradigms} illustrates these four construction paradigms.

\textbf{Code-driven frameworks.}
Users define agents, data, routes, tools, and error handling with functions, classes, APIs, callbacks, or graphs. LangGraph~\citep{langgraph_github2026}, AutoGen~\citep{wu2024autogen}, and the OpenAI Agents SDK~\citep{openai2026agentssdk} are representative examples. This approach gives developers detailed control but usually requires more implementation and debugging. Features written entirely in general-purpose user code are not counted as built-in framework support.

\textbf{Configuration-driven frameworks.}
Users describe roles, tasks, tools, dependencies, and execution settings in YAML, JSON, schemas, or domain-specific languages. Configuration files are easy to share and version, and they reduce repeated coding. Their limits depend on the options defined by the framework, so unusual routing, communication, or recovery behavior may still require code.

\textbf{Low-code frameworks.}
Users assemble workflows with visual canvases, nodes, templates, forms, and built-in connectors. Dify~\citep{dify_github2026}, Langflow~\citep{langflow_github2026}, and n8n~\citep{n8n_github2026} are representative examples. These tools support rapid prototyping and common integrations, but customization and portability depend on the components and deployment options supplied by the framework.

\textbf{Goal-driven frameworks.}
Users provide a goal, and the system decides how to divide the task, choose agents or tools, and arrange the steps. AutoGPT~\citep{autogpt_github2026} and BabyAGI~\citep{babyagi_github2026} are representative examples. This reduces the amount of structure users must define in advance, but the generated plan and decisions may be harder to inspect and reproduce.

These paradigms differ mainly in how much of the workflow is specified by the user. The same capability may appear as a programming interface, a configuration rule, a visual node, or a system-generated action. Frameworks in the same category can therefore provide very different capabilities. The next subsection compares those capabilities directly.

\subsection{Capability Support}
\label{sec:frameworks-capability-support}
Table~\ref{tab:framework-criteria-matrix} compares the frameworks across 10 dimensions and 30 criteria. The judgments use official documentation, source code, API references, and maintained examples available at the review cutoff. \textbf{Full Support} means that the framework provides an official, maintained mechanism that satisfies the criterion without requiring users to implement the capability themselves. \textbf{Partial Support} means that the official mechanism covers only part of the criterion, is restricted or experimental, or requires several official components to be combined. \textbf{No Support} means that we found no official evidence that the framework supports the criterion. \textbf{Unclear} is used when the available evidence does not allow a reliable judgment. The ratings record whether a capability is available; they do not compare how well different frameworks implement it.

\begin{table*}[!tp]
\centering
\scriptsize
\setlength{\tabcolsep}{1.25pt}
\renewcommand{\arraystretch}{1.06}
\renewcommand{\Yes}{\textcolor{green!35!black}{\cmark}}
\renewcommand{\Part}{\textcolor{blue!45!gray}{$\circ$}}
\renewcommand{\No}{\textcolor{red!45}{\xmark}}
\renewcommand{\Unk}{\textcolor{orange!70!black}{\textbf{?}}}
\newcommand{\vcritdrop}[1]{\raisebox{-1.70cm}{\vcrit{#1}}}
\newcommand{\frameworkdimsep}{\hspace{1.4pt}{\color{black!35}\vrule width 0.35pt}\hspace{1.4pt}}

\caption{Capability support across representative agent workflow frameworks.}
\label{tab:framework-criteria-matrix}

\begin{adjustbox}{max width=\textwidth}
\begin{tabular}{@{}>{\raggedright\arraybackslash}l@{\hspace{3pt}}C{0.52cm}@{\hspace{2.5pt}}*{3}{C{0.32cm}}@{\frameworkdimsep}*{3}{C{0.32cm}}@{\frameworkdimsep}*{3}{C{0.32cm}}@{\frameworkdimsep}*{5}{C{0.32cm}}@{\frameworkdimsep}*{3}{C{0.32cm}}@{\frameworkdimsep}*{3}{C{0.32cm}}@{\frameworkdimsep}*{3}{C{0.32cm}}@{\frameworkdimsep}*{2}{C{0.32cm}}@{\frameworkdimsep}*{2}{C{0.32cm}}@{\frameworkdimsep}*{3}{C{0.32cm}}@{}}
\toprule

\makecell[c]{\fontsize{9}{10.2}\selectfont\textbf{Framework}} & \textbf{Link}
& \multicolumn{3}{>{\columncolor{violet!12}}c@{\frameworkdimsep}}{\textbf{D1}}
& \multicolumn{3}{>{\columncolor{blue!9}}c@{\frameworkdimsep}}{\textbf{D2}}
& \multicolumn{3}{>{\columncolor{cyan!10}}c@{\frameworkdimsep}}{\textbf{D3}}
& \multicolumn{5}{>{\columncolor{green!10}}c@{\frameworkdimsep}}{\textbf{D4}}
& \multicolumn{3}{>{\columncolor{red!8}}c@{\frameworkdimsep}}{\textbf{D5}}
& \multicolumn{3}{>{\columncolor{orange!12}}c@{\frameworkdimsep}}{\textbf{D6}}
& \multicolumn{3}{>{\columncolor{yellow!18}}c@{\frameworkdimsep}}{\textbf{D7}}
& \multicolumn{2}{>{\columncolor{purple!10}}c@{\frameworkdimsep}}{\textbf{D8}}
& \multicolumn{2}{>{\columncolor{pink!12}}c@{\frameworkdimsep}}{\textbf{D9}}
& \multicolumn{3}{>{\columncolor{gray!14}}c}{\textbf{D10}}
\\[0.25ex]

\cmidrule(lr){3-5}\cmidrule(lr){6-8}\cmidrule(lr){9-11}\cmidrule(lr){12-16}\cmidrule(lr){17-19}\cmidrule(lr){20-22}\cmidrule(lr){23-25}\cmidrule(lr){26-27}\cmidrule(lr){28-29}\cmidrule(l){30-32}

\rowcolor{gray!4}
\multicolumn{2}{@{}>{\columncolor{gray!4}}l}{%
\begin{minipage}[c][3.95cm][c]{3.90cm}
\fontsize{6.51}{7.53}\selectfont\raggedright
{\fontsize{7.4}{7.5}\selectfont\textbf{Dimension legend: }}\par\vspace{0.7em}
D1: Workflow Modeling;\par
D2: Orchestration;\par
D3: Agent Abstraction;\par
D4: Interaction;\par
D5: Tool \& Protocol Integration;\par
D6: Memory \& Context;\par
D7: Security \& Safety;\par
D8: Observability \& Auditability;\par
D9: Evaluation \& Testing;\par
D10: Deployment \& Production.
\end{minipage}}
& \vcritdrop{State and Data Modeling}
& \vcritdrop{Dynamic Workflow Modeling}
& \vcritdrop{Modular Reusability}

& \vcritdrop{Control-Flow Execution}
& \vcritdrop{Runtime Routing and Control}
& \vcritdrop{Asynchronous Execution}

& \vcritdrop{Role and Goal Specification}
& \vcritdrop{Multi-Agent Composition}
& \vcritdrop{Agent Communication}

& \vcritdrop{Human Input}
& \vcritdrop{Pause and Resume}
& \vcritdrop{Human Override}
& \vcritdrop{CLI Support}
& \vcritdrop{GUI Support}

& \vcritdrop{Tool Invocation}
& \vcritdrop{MCP}
& \vcritdrop{A2A}

& \vcritdrop{Context Management}
& \vcritdrop{State Management}
& \vcritdrop{RAG}

& \vcritdrop{Human Approval}
& \vcritdrop{Sandboxed Execution}
& \vcritdrop{Access Control}

& \vcritdrop{Trace Logging}
& \vcritdrop{Resource Monitoring}

& \vcritdrop{Dataset-Based Evaluation}
& \vcritdrop{Evaluator Node}

& \vcritdrop{Cross-Platform}
& \vcritdrop{Serving and API Integration}
& \vcritdrop{Open Source}
\\[0.5ex]

& & \multicolumn{3}{>{\columncolor{violet!12}}c@{\frameworkdimsep}}{\rule{0pt}{1.0ex}}
& \multicolumn{3}{>{\columncolor{blue!9}}c@{\frameworkdimsep}}{\rule{0pt}{1.0ex}}
& \multicolumn{3}{>{\columncolor{cyan!10}}c@{\frameworkdimsep}}{\rule{0pt}{1.0ex}}
& \multicolumn{5}{>{\columncolor{green!10}}c@{\frameworkdimsep}}{\rule{0pt}{1.0ex}}
& \multicolumn{3}{>{\columncolor{red!8}}c@{\frameworkdimsep}}{\rule{0pt}{1.0ex}}
& \multicolumn{3}{>{\columncolor{orange!12}}c@{\frameworkdimsep}}{\rule{0pt}{1.0ex}}
& \multicolumn{3}{>{\columncolor{yellow!18}}c@{\frameworkdimsep}}{\rule{0pt}{1.0ex}}
& \multicolumn{2}{>{\columncolor{purple!10}}c@{\frameworkdimsep}}{\rule{0pt}{1.0ex}}
& \multicolumn{2}{>{\columncolor{pink!12}}c@{\frameworkdimsep}}{\rule{0pt}{1.0ex}}
& \multicolumn{3}{>{\columncolor{gray!14}}c}{\rule{0pt}{1.0ex}}
\\[-0.2ex]

\midrule


\addlinespace[0.30ex]
\rowcolor{gray!14}\multicolumn{32}{c}{\textbf{Code-driven}}\\
\addlinespace[0.30ex]

\frameworkrow
{OpenAI Agents SDK~\citep{openai2026agentssdk} & \href{https://github.com/openai/openai-agents-python}{\textsf{Link}}}
{
  \Part, \Yes, \Yes, 
  \Part, \Part, \Yes, 
  \Yes, \Yes, \Yes, 
  \Yes, \Yes, \Part, \Part, \Part, 
  \Yes, \Yes, \No, 
  \Part, \Part, \Part, 
  \Yes, \Yes, \Part, 
  \Yes, \Part, 
  \Part, \Part, 
  \Yes, \Part, \Yes 
}

\frameworkrow
{Google ADK~\citep{google_adk_github2026} & \href{https://github.com/google/adk-python}{\textsf{Link}}}
{
  \Yes, \Yes, \Yes, 
  \Yes, \Yes, \Yes, 
  \Yes, \Yes, \Yes, 
  \Yes, \Yes, \Yes, \Yes, \Yes, 
  \Yes, \Yes, \Yes, 
  \Yes, \Yes, \Yes, 
  \Yes, \Part, \Yes, 
  \Yes, \Yes, 
  \Yes, \Part, 
  \Yes, \Yes, \Yes 
}

\frameworkrow
{Microsoft Semantic Kernel~\citep{semantic_kernel_github2026} & \href{https://github.com/microsoft/semantic-kernel}{\textsf{Link}}}
{
  \Part, \Part, \Yes, 
  \Yes, \Part, \Yes, 
  \Yes, \Yes, \Part, 
  \Yes, \Part, \Part, \No, \No, 
  \Yes, \Yes, \Part, 
  \Yes, \Part, \Yes, 
  \Yes, \Part, \Part, 
  \Yes, \Yes, 
  \Part, \No, 
  \Yes, \Part, \Yes 
}

\frameworkrow
{AutoGen~\citep{wu2024autogen} & \href{https://github.com/microsoft/autogen}{\textsf{Link}}}
{
  \Part, \Yes, \Part, 
  \Yes, \Yes, \Yes, 
  \Part, \Yes, \Yes, 
  \Yes, \Part, \Part, \Part, \Yes, 
  \Yes, \Yes, \No, 
  \Part, \Yes, \Yes, 
  \Part, \Yes, \Part, 
  \Part, \Part, 
  \Yes, \No, 
  \Yes, \Part, \Yes 
}

\frameworkrow
{LangChain~\citep{langchain_github2026} & \href{https://github.com/langchain-ai/langchain}{\textsf{Link}}}
{
  \Yes, \Yes, \Yes, 
  \Part, \Part, \Yes, 
  \Yes, \Yes, \Yes, 
  \Yes, \Yes, \Yes, \Part, \Part, 
  \Yes, \Yes, \Part, 
  \Yes, \Yes, \Yes, 
  \Yes, \Yes, \Part, 
  \Part, \Part, 
  \Yes, \Part, 
  \Yes, \Yes, \Yes 
}

\frameworkrow
{LangGraph~\citep{langgraph_github2026} & \href{https://github.com/langchain-ai/langgraph}{\textsf{Link}}}
{
  \Yes, \Yes, \Yes, 
  \Yes, \Yes, \Yes, 
  \Yes, \Yes, \Yes, 
  \Yes, \Yes, \Yes, \Yes, \Part, 
  \Yes, \Part, \Part, 
  \Yes, \Yes, \Part, 
  \Yes, \Part, \Yes, 
  \Part, \Part, 
  \Yes, \Part, 
  \Yes, \Yes, \Yes 
}

\frameworkrow
{Agno~\citep{agno_github2026} & \href{https://github.com/agno-agi/agno}{\textsf{Link}}}
{
  \Yes, \Yes, \Yes, 
  \Yes, \Yes, \Yes, 
  \Yes, \Yes, \Yes, 
  \Yes, \Yes, \Yes, \Yes, \Yes, 
  \Yes, \Yes, \Yes, 
  \Yes, \Yes, \Yes, 
  \Yes, \Part, \Yes, 
  \Yes, \Yes, 
  \Part, \Yes, 
  \Yes, \Yes, \Yes 
}

\frameworkrow
{CAMEL~\citep{li2023camel} & \href{https://github.com/camel-ai/camel}{\textsf{Link}}}
{
  \Yes, \Part, \Yes, 
  \Part, \Yes, \Part, 
  \Yes, \Yes, \Yes, 
  \Yes, \Yes, \Part, \Part, \Yes, 
  \Yes, \Yes, \No, 
  \Yes, \Yes, \Yes, 
  \Yes, \Yes, \Part, 
  \Part, \Part, 
  \Yes, \Part, 
  \Yes, \Part, \Yes 
}

\frameworkrow
{LlamaIndex~\citep{llamaindex_github2026} & \href{https://github.com/run-llama/llama_index}{\textsf{Link}}}
{
  \Yes, \Yes, \Yes, 
  \Yes, \Yes, \Yes, 
  \Part, \Yes, \Yes, 
  \Yes, \Yes, \Part, \Yes, \Part, 
  \Yes, \Yes, \Yes, 
  \Yes, \Yes, \Yes, 
  \Part, \Part, \Part, 
  \Yes, \Part, 
  \Yes, \Part, 
  \Yes, \Yes, \Yes 
}

\frameworkrow
{Microsoft Agent Framework~\citep{microsoft_agent_framework_docs2026} & \href{https://github.com/microsoft/agent-framework}{\textsf{Link}}}
{
  \Yes, \Yes, \Yes, 
  \Yes, \Yes, \Yes, 
  \Yes, \Yes, \Yes, 
  \Yes, \Yes, \Yes, \No, \Part, 
  \Yes, \Yes, \Yes, 
  \Yes, \Yes, \Yes, 
  \Yes, \Yes, \Part, 
  \Yes, \Part, 
  \Yes, \Yes, 
  \Yes, \Yes, \Yes 
}

\frameworkrow
{OpenAI Swarm~\citep{openai_swarm_github2026} & \href{https://github.com/openai/swarm}{\textsf{Link}}}
{
  \Yes, \Part, \Part, 
  \Part, \Yes, \Part, 
  \Part, \Yes, \Yes, 
  \Part, \Part, \Part, \Part, \No, 
  \Yes, \No, \No, 
  \Part, \Part, \No, 
  \Part, \No, \No, 
  \Part, \No, 
  \Part, \No, 
  \Yes, \Part, \Yes 
}

\addlinespace[0.30ex]
\rowcolor{gray!14}\multicolumn{32}{c}{\textbf{Configuration-driven}}\\
\addlinespace[0.30ex]

\frameworkrow
{CrewAI~\citep{crewai_github2026} & \href{https://github.com/crewAIInc/crewAI}{\textsf{Link}}}
{
  \Yes, \Yes, \Part, 
  \Yes, \Yes, \Yes, 
  \Yes, \Yes, \Yes, 
  \Yes, \Yes, \Yes, \Yes, \No, 
  \Yes, \Yes, \Yes, 
  \Yes, \Yes, \Yes, 
  \Yes, \Unk, \No, 
  \Yes, \Yes, 
  \Part, \Part, 
  \Yes, \Unk, \Yes 
}

\frameworkrow
{AgentSPEX~\citep{wang2026agentspex} & \href{https://github.com/ScaleML/AgentSPEX}{\textsf{Link}}}
{
  \Yes, \Yes, \Yes, 
  \Yes, \No, \No, 
  \No, \No, \No, 
  \No, \Yes, \No, \No, \Part, 
  \Part, \Part, \No, 
  \Part, \Yes, \No, 
  \No, \Yes, \No, 
  \Yes, \No, 
  \Unk, \No, 
  \Yes, \No, \Yes 
}

\frameworkrow
{ADL/MICA~\citep{zeng2025adl} & \href{https://github.com/Mica-labs/MICA}{\textsf{Link}}}
{
  \Part, \Yes, \Part, 
  \Part, \Part, \No, 
  \Yes, \Yes, \Unk, 
  \Yes, \No, \No, \Part, \Yes, 
  \Yes, \No, \No, 
  \No, \No, \Yes, 
  \Part, \Yes, \No, 
  \No, \No, 
  \No, \No, 
  \Yes, \Part, \Yes 
}

\frameworkrow
{Nika~\citep{nika_github2026} & \href{https://github.com/supernovae-st/nika}{\textsf{Link}}}
{
  \Yes, \Unk, \Yes, 
  \Yes, \Part, \Yes, 
  \Part, \Part, \No, 
  \Yes, \Yes, \No, \Yes, \Part, 
  \Part, \Yes, \No, 
  \Part, \No, \No, 
  \No, \Unk, \No, 
  \Yes, \No, 
  \No, \No, 
  \Yes, \No, \Yes 
}

\frameworkrow
{Rasa~\citep{rasa_github2026} & \href{https://rasa.com/docs/}{\textsf{Link}}}
{
  \Yes, \Yes, \Yes, 
  \Part, \Part, \Unk, 
  \Yes, \Yes, \Yes, 
  \Yes, \Yes, \Yes, \Yes, \Yes, 
  \Yes, \Yes, \Yes, 
  \Part, \Yes, \Unk, 
  \Unk, \No, \Part, 
  \Part, \No, 
  \Yes, \Part, 
  \Yes, \Yes, \Yes 
}

\frameworkrow
{Docker-agent~\citep{docker_cagent_github2026} & \href{https://github.com/docker/docker-agent}{\textsf{Link}}}
{
  \Yes, \Yes, \Yes, 
  \Part, \Part, \Yes, 
  \Yes, \Yes, \Part, 
  \Yes, \Part, \Part, \Yes, \Part, 
  \Yes, \Yes, \Yes, 
  \Yes, \Part, \Yes, 
  \Yes, \Yes, \Unk, 
  \No, \Part, 
  \Yes, \Part, 
  \Yes, \Yes, \Yes 
}

\frameworkrow
{Nemo Agent Toolkit~\citep{nemo_agent_toolkit_github2026} & \href{https://github.com/NVIDIA/NeMo-Agent-Toolkit}{\textsf{Link}}}
{
  \Part, \Yes, \Part, 
  \Yes, \Part, \Yes, 
  \Yes, \Yes, \Yes, 
  \Yes, \Part, \Part, \Yes, \Yes, 
  \Yes, \Yes, \Yes, 
  \Part, \Part, \Yes, 
  \Yes, \Yes, \Yes, 
  \Unk, \Yes, 
  \Yes, \No, 
  \Yes, \Yes, \Yes 
}

\frameworkrow
{DeerFlow~\citep{deerflow_github2026} & \href{https://deerflow.tech/}{\textsf{Link}}}
{
  \Yes, \Part, \Yes, 
  \Part, \Yes, \Part, 
  \Yes, \Yes, \Part, 
  \Part, \No, \No, \Part, \Part, 
  \Yes, \Yes, \No, 
  \Yes, \No, \Part, 
  \No, \Yes, \No, 
  \Part, \No, 
  \No, \No, 
  \Yes, \Yes, \Yes 
}

\addlinespace[0.30ex]
\rowcolor{gray!14}\multicolumn{32}{c}{\textbf{Low-code}}\\
\addlinespace[0.30ex]

\frameworkrow
{Dify~\citep{dify_github2026} & \href{https://github.com/langgenius/dify}{\textsf{Link}}}
{
  \Yes, \Yes, \Part, 
  \Part, \Part, \Yes, 
  \Part, \Yes, \No, 
  \Yes, \Yes, \Part, \Part, \Yes, 
  \Yes, \Yes, \No, 
  \Yes, \Part, \Yes, 
  \Yes, \Yes, \Yes, 
  \Yes, \Yes, 
  \Part, \No, 
  \Yes, \Yes, \Part 
}

\frameworkrow
{Langflow~\citep{langflow_github2026} & \href{https://github.com/langflow-ai/langflow}{\textsf{Link}}}
{
  \Part, \Yes, \Yes, 
  \Part, \Yes, \Unk, 
  \Part, \Part, \No, 
  \Part, \Part, \No, \Part, \Yes, 
  \Yes, \Yes, \No, 
  \Part, \Part, \Yes, 
  \No, \No, \Yes, 
  \Yes, \Yes, 
  \Part, \Yes, 
  \Yes, \Yes, \Yes 
}

\frameworkrow
{n8n~\citep{n8n_github2026} & \href{https://github.com/n8n-io/n8n}{\textsf{Link}}}
{
  \Yes, \Yes, \Yes, 
  \Yes, \Part, \Yes, 
  \Yes, \Part, \No, 
  \Yes, \Yes, \Part, \Yes, \Yes, 
  \Yes, \Yes, \No, 
  \Yes, \Part, \Yes, 
  \Yes, \Yes, \Yes, 
  \Yes, \Part, 
  \Yes, \Yes, 
  \Yes, \Yes, \Part 
}

\frameworkrow
{AutoGen Studio~\citep{dibia2024autogen} & \href{https://github.com/microsoft/autogen/tree/main/python/packages/autogen-studio}{\textsf{Link}}}
{
  \Part, \Yes, \Yes, 
  \Yes, \Yes, \Yes, 
  \Yes, \Yes, \Yes, 
  \Yes, \Part, \Part, \Yes, \Yes, 
  \Yes, \Part, \No, 
  \Part, \Part, \Yes, 
  \Part, \Yes, \Part, 
  \Yes, \Part, 
  \Part, \No, 
  \Yes, \Yes, \Yes 
}

\frameworkrow
{OpenAI Agent Builder~\citep{openai_agent_builder_docs2026} & \href{https://platform.openai.com/agent-builder}{\textsf{Link}}}
{
  \Yes, \Yes, \Part, 
  \Part, \Yes, \Unk, 
  \Yes, \Yes, \No, 
  \Part, \Part, \Part, \No, \Yes, 
  \Yes, \Yes, \No, 
  \Part, \Yes, \Yes, 
  \Yes, \Yes, \Unk, 
  \Yes, \Part, 
  \Yes, \Part, 
  \Part, \Part, \No 
}

\frameworkrow
{Microsoft Copilot Studio~\citep{microsoft_copilot_studio_docs2026} & \href{https://learn.microsoft.com/en-us/microsoft-copilot-studio/}{\textsf{Link}}}
{
  \Yes, \Yes, \Yes, 
  \Yes, \Yes, \Yes, 
  \Yes, \Yes, \Yes, 
  \Yes, \Yes, \Part, \Yes, \Yes, 
  \Yes, \Yes, \Yes, 
  \Yes, \Yes, \Yes, 
  \Yes, \Yes, \Yes, 
  \Yes, \Yes, 
  \Yes, \Yes, 
  \Yes, \Yes, \No 
}

\frameworkrow
{Relevance AI~\citep{relevance_ai_docs2026} & \href{https://relevanceai.com/docs/get-started/introduction}{\textsf{Link}}}
{
  \Yes, \Yes, \Yes, 
  \Yes, \Yes, \Yes, 
  \Yes, \Yes, \Yes, 
  \Yes, \Part, \Part, \Unk, \Yes, 
  \Yes, \Yes, \No, 
  \Yes, \Part, \Yes, 
  \Yes, \Unk, \Yes, 
  \Yes, \Yes, 
  \Yes, \Part, 
  \Yes, \Yes, \No 
}

\frameworkrow
{Google Opal~\citep{google_opal_docs2026} & \href{https://developers.google.com/opal}{\textsf{Link}}}
{
  \Part, \Yes, \Part, 
  \Part, \Yes, \Unk, 
  \Part, \No, \No, 
  \Yes, \Part, \Part, \No, \Yes, 
  \Yes, \No, \No, 
  \Part, \Part, \Part, 
  \No, \Yes, \Part, 
  \Yes, \Part, 
  \No, \No, 
  \Part, \Part, \No 
}

\addlinespace[0.30ex]
\rowcolor{gray!14}\multicolumn{32}{c}{\textbf{Goal-driven}}\\
\addlinespace[0.30ex]

\frameworkrow
{Hermes Agent~\citep{hermes_agent_github2026} & \href{https://github.com/NousResearch/hermes-agent}{\textsf{Link}}}
{
  \Yes, \Part, \Yes, 
  \Yes, \Part, \Yes, 
  \Yes, \Yes, \Part, 
  \Yes, \Yes, \Part, \Yes, \Yes, 
  \Yes, \Yes, \Yes, 
  \Yes, \Yes, \Part, 
  \Yes, \Yes, \Part, 
  \Yes, \Part, 
  \No, \No, 
  \Yes, \Yes, \Yes 
}

\frameworkrow
{AutoGPT~\citep{autogpt_github2026} & \href{https://github.com/Significant-Gravitas/AutoGPT}{\textsf{Link}}}
{
  \Yes, \Yes, \Yes, 
  \Part, \Yes, \Yes, 
  \Part, \Yes, \Part, 
  \Yes, \Yes, \Part, \Yes, \Yes, 
  \Yes, \Part, \No, 
  \Yes, \Yes, \Part, 
  \Yes, \Yes, \Part, 
  \Part, \Part, 
  \Yes, \Part, 
  \Yes, \Yes, \Yes 
}

\frameworkrow
{GPT-Engineer~\citep{gpt_engineer_github2026} & \href{https://github.com/AntonOsika/gpt-engineer}{\textsf{Link}}}
{
  \Yes, \No, \Part, 
  \Part, \No, \No, 
  \No, \No, \No, 
  \Part, \No, \No, \Part, \No, 
  \Part, \No, \No, 
  \Part, \Part, \No, 
  \Part, \Yes, \No, 
  \Part, \Part, 
  \Yes, \No, 
  \Yes, \No, \Yes 
}

\frameworkrow
{EvoAgentX~\citep{wang2025evoagentx} & \href{https://github.com/ANative-Lab/EvoAgentX}{\textsf{Link}}}
{
  \Yes, \No, \Part, 
  \Yes, \Part, \Part, 
  \Part, \Part, \Part, 
  \Yes, \Yes, \Yes, \Part, \No, 
  \Yes, \Yes, \No, 
  \Part, \Yes, \Yes, 
  \Yes, \Yes, \No, 
  \Part, \No, 
  \Yes, \Yes, 
  \Yes, \Yes, \Yes 
}

\frameworkrow
{BabyAGI~\citep{babyagi_github2026} & \href{https://github.com/yoheinakajima/babyagi}{\textsf{Link}}}
{
  \No, \No, \Part, 
  \Part, \No, \Part, 
  \No, \No, \No, 
  \No, \No, \No, \No, \Part, 
  \Yes, \No, \No, 
  \No, \No, \No, 
  \No, \No, \No, 
  \Part, \Part, 
  \No, \No, 
  \Yes, \Yes, \Yes 
}

\bottomrule
\end{tabular}
\end{adjustbox}

\vspace{0.25em}
{\raggedright\footnotesize
\textit{Evidence cutoff.}
Capability judgments reflect publicly available evidence reviewed
through Oct 8, 2026.\par
\textit{Cell notation.}
\Yes: full support;
\Part: incomplete, restricted, or incompletely integrated support;
\No: no identifiable framework support;
\Unk: insufficient or conflicting evidence.
Detailed support boundaries are defined globally and for each
criterion in Section~\ref{sec:frameworks-capability-support}.\par
}
\end{table*}

\subsubsection{Workflow Modeling}
\label{sec:frameworks-workflow-modeling}

Workflow Modeling covers three questions: how a framework represents workflow data, whether it can change the workflow structure while a task is in progress, and whether complete workflow units can be reused.

\textbf{State and Data Modeling.} This criterion asks whether the framework explicitly defines the data used by a workflow and passes that data between nodes, agents, tools, or sub-workflows~\citep{guo2024large,langgraph_github2026}. Full Support requires built-in schemas, typed state, structured variables, message or artifact objects, or a shared workflow context. Partial Support covers basic dictionaries, message histories, or platform variables without a clear data structure or update rule. Ordinary variables in user code do not count. Saving and restoring state are assessed under State Management.

\textbf{Dynamic Workflow Modeling.} This criterion asks whether a framework can add or change workflow steps, subgraphs, transitions, or choices after execution has begun, based on current data, model decisions, tool results, user input, or external events~\citep{yao2023tree,yue-etal-2026-static}. Full Support requires the changed structure to be represented and managed by the framework. A generated text plan or a call to a user-written function is insufficient. Partial Support covers generated plans or adaptive branches that operate only within predefined extension points. Choosing among fixed routes is assessed under Runtime Routing and Control.

\textbf{Modular Reusability.} This criterion asks whether a complete workflow or sub-workflow can be packaged with a clear interface, given parameters, and reused in another workflow~\citep{karpas2022mrkl,shen2023hugginggpt}. Full Support requires native subgraphs, reusable flows, components, or templates. Reusing an agent, prompt, tool, or ordinary function without packaging a complete workflow counts as Partial Support.

\subsubsection{Orchestration}
\label{sec:frameworks-orchestration}

Orchestration covers how a framework moves a workflow from one step to the next, changes its route during execution, and handles work that must wait or continue in the background.

\textbf{Control-Flow Execution.} This criterion covers sequences, conditions, loops, synchronization, and parallel branches~\citep{van2003workflow,langgraph_github2026}. Full Support requires reusable framework features for the main control-flow patterns. A single branching feature, model-selected branching without explicit workflow controls, or manual composition in user code counts as Partial Support.

\textbf{Runtime Routing and Control.} This criterion asks whether the framework can use current data, outputs, or events to choose the next agent, task, or route while a workflow is running~\citep{openai_agents_handoffs,yue2025masrouter}. Full Support requires the framework to carry out the choice and transfer or revise control. A single handoff, a fixed router, or a limited manager pattern counts as Partial Support. Merely listing possible routes does not count.

\textbf{Asynchronous Execution.} This criterion covers tasks that wait, run in the background, respond to events, or proceed concurrently~\citep{yang2024swe,zhou2024webarena}. Full Support requires the framework to preserve the workflow's information while work is waiting or running concurrently. Basic async APIs, token streaming, or isolated parallel calls without background task management count as Partial Support.

\subsubsection{Agent Abstraction}
\label{sec:frameworks-agent-abstraction}

Agent Abstraction covers how frameworks describe an agent, organize several agents, and support communication among them.

\textbf{Role and Goal Specification.} This criterion asks whether a framework provides structured fields or objects for an agent's role, goal, responsibility, task scope, and instructions~\citep{hong2024metagpt}. Full Support requires these descriptions to be stored in reusable agent definitions. Free-form prompts or simple role labels count as Partial Support. User permission roles such as owner or administrator are assessed under Access Control.

\textbf{Multi-Agent Composition.} This criterion asks whether several agents can be organized as a persistent team, graph, group chat, handoff structure, or manager--worker arrangement~\citep{chen2024agentverse,qian2024chatdev}. Full Support requires a built-in structure with reusable membership or connections. Calling one agent as a tool, manually chaining agents, or offering only one fixed pattern counts as Partial Support.

\textbf{Agent Communication.} This criterion covers message exchange, shared context, task transfer, and handoffs among agents in the same framework~\citep{wu2024autogen,bellifemine2001developing}. Full Support requires communication objects, channels, histories, handoffs, or protocols that users can configure or inspect. Implicit shared state, one-way delegation, or fixed platform-controlled exchanges count as Partial Support. Communication between independently implemented systems is assessed under A2A.

\subsubsection{Interaction}
\label{sec:frameworks-interaction}

Interaction covers how people provide information, pause work, change an ongoing workflow, and operate it through command-line or graphical interfaces.

\textbf{Human Input.} This criterion asks whether a person can answer questions or provide new information after a workflow has started~\citep{nakano2022webgptbrowserassistedquestionansweringhuman,madaan2023self}. Full Support requires the reply to return to the same workflow instance. Input supplied only before execution, or a simple confirmation step, counts as Partial Support.

\textbf{Pause and Resume.} This criterion asks whether a workflow can stop, retain its current state, and later continue the same execution~\citep{langgraph_github2026}. Full Support requires both durable suspension and state-preserving continuation. An interruption without saved state, an incomplete checkpoint, or a wait feature available only at selected nodes counts as Partial Support.

\textbf{Human Override.} This criterion asks whether a person can change an intermediate result, tool parameter, agent decision, workflow state, or future route and then continue from that change~\citep{shinn2023reflexion}. Approve/reject controls, feedback added only as a new message, or edits limited to one predefined field count as Partial Support. Human Approval is assessed separately because approving an action does not allow the user to change it.

\textbf{CLI Support.} This criterion covers an official command-line interface for building, running, debugging, testing, exporting, or deploying workflows~\citep{yang2024swe,wang2025openhands}. Full Support requires a maintained CLI for several of these tasks. A demo shell, a single launch command, or a narrow utility counts as Partial Support.

\textbf{GUI Support.} This criterion covers an official graphical interface for building, debugging, running, reviewing, or managing workflows~\citep{dify_github2026,langflow_github2026}. Full Support requires a maintained interface that covers a substantial part of this process. A read-only viewer, a small playground, or an interface for only chat or monitoring counts as Partial Support.

\subsubsection{Tool and Protocol Integration}
\label{sec:frameworks-tool-protocol-integration}

This dimension separates built-in tool use from standard protocols for connecting external tools or independently developed agents.

\textbf{Tool Invocation.} This criterion asks whether functions, databases, browsers, code executors, or services can be registered and called within a workflow~\citep{schick2023toolformer,patil2024gorillalargelanguagemodel,qin2024toolllmfacilitatinglargelanguage}. Full Support requires structured tool definitions and framework-managed calls and results. A limited built-in tool set, manual wrappers, or calls without structured registration count as Partial Support.

\textbf{MCP.} This criterion covers official support for connecting tools, resources, or data through the Model Context Protocol~\citep{mcp2025specification,ehtesham2025survey}. Full Support requires a maintained first-party client, server, adapter, or compatibility layer that implements the main operations of at least one documented MCP role and connects them to workflow execution. Experimental or restricted implementations count as Partial Support. Ordinary API calls, community plugins, and user-written adapters do not count.

\textbf{A2A.} This criterion covers communication between independently developed agent systems through Agent2Agent-compatible cards, endpoints, messages, tasks, or adapters~\citep{linuxfoundation2026a2a,surapaneni2025a2a}. Full Support requires first-party support for discovering or identifying agents, exchanging tasks or messages across systems, and tracking those tasks. Experimental, one-way, or incomplete support counts as Partial Support. Communication among agents inside one framework does not count.

\subsubsection{Memory and Context}
\label{sec:frameworks-memory-context}

This dimension separates the information shown to a model, the information needed to continue a workflow, and knowledge retrieved from external sources.

\textbf{Context Management.} This criterion covers conversation history and mechanisms that select, trim, summarize, filter, or add information before it is sent to a model~\citep{mei2025survey,liu2024lost}. Full Support requires explicit policies or reusable components that manage this information across workflow steps. Basic message history or a fixed context window counts as Partial Support.

\textbf{State Management.} This criterion asks whether the framework stores the information needed to continue a workflow, such as completed steps, pending tasks, intermediate results, and tool outputs~\citep{deelman2015pegasus}. Full Support requires the framework to save this information and restore the same workflow after an interruption. In-memory state, limited checkpoints, or storage without a reliable continuation mechanism counts as Partial Support.

\textbf{RAG.} This criterion covers knowledge bases, document indexes, retrieval systems, and retriever components used inside workflows~\citep{lewis2020retrieval,gao2024retrievalaugmentedgenerationlargelanguage}. Full Support requires framework-managed document import, indexing, and retrieval. A limited connector or dependence on an external service that manages these steps counts as Partial Support.

\subsubsection{Security and Safety}
\label{sec:frameworks-security-safety}

Security and Safety covers human authorization, isolated execution, and enforceable permissions.

\textbf{Human Approval.} This criterion asks whether selected actions can be blocked until a person reviews and authorizes them~\citep{bertino1999specification}. Full Support requires configurable approval points that pause the same workflow and record the decision. Generic confirmations or approval limited to selected built-in tools count as Partial Support.

\textbf{Sandboxed Execution.} This criterion asks whether code, tools, or external operations can run in an isolated environment with limits on file, process, or network access~\citep{ruan2024identifying,lu2025toolsandbox,openai2026sdkEvolution}. Full Support requires an official sandbox, container, remote executor, or equivalent isolation. Protection available only in some configurations or for some operations counts as Partial Support.

\textbf{Access Control.} This criterion covers permissions that restrict which users or agents may access tools, credentials, data, projects, or workflows~\citep{ahn2000injecting,botha2001separation}. Full Support requires a built-in permission model with defined roles or scopes. Workspace-level permissions, credential scopes, tool allowlists, or controls limited to a hosted edition count as Partial Support. Instructions written in a prompt do not count.

\subsubsection{Observability and Auditability}
\label{sec:frameworks-observability-auditability}
This dimension asks whether users can reconstruct what happened during an execution and monitor its cost, speed, and failures.

\textbf{Trace Logging.} This criterion covers records of workflow steps, model and tool calls, agent messages, handoffs, state changes, errors, and intermediate outputs~\citep{openai_agents_tracing,langsmith_docs2026}. Full Support requires a structured, searchable trace that links several kinds of events. Ordinary logs or traces limited to model calls, tools, or one hosted component count as Partial Support.

\textbf{Resource Monitoring.} This criterion covers token use, cost, latency, execution time, call counts, failures, queue state, and throughput~\citep{wang2025survey,dong2024agentops}. Full Support requires integrated monitoring of several measures across workflow runs. Per-call token counts, timing, or cost information without aggregation counts as Partial Support.

\subsubsection{Evaluation and Testing}
\label{sec:frameworks-evaluation-testing}
Evaluation and Testing covers repeated testing over datasets and evaluators that operate as part of a workflow.

\textbf{Dataset-Based Evaluation.} This criterion asks whether a framework can run workflows over datasets, test cases, examples, benchmarks, or scenarios and summarize the results~\citep{liu2024agentbench,ma2024agentboardanalyticalevaluationboard,yao2025taubench}. Full Support requires dataset or batch execution together with scoring, metrics, comparison, or reporting. Generic batch execution without integrated evaluation records counts as Partial Support.

\textbf{Evaluator Node.} This criterion asks whether a reusable rule, grader, assertion, rubric, LLM judge, or evaluator agent can run as a workflow step~\citep{zhuge2025agentasajudgeevaluateagentsagents,liu2023gevalnlgevaluationusing}. Full Support requires the evaluator to read workflow outputs, state, or traces, return a structured result, and make that result available to later steps for recording, branching, retrying, or revision. A fixed grader, a documented pattern built from generic nodes, or an evaluator outside the workflow counts as Partial Support. An unrelated external script does not count.

\subsubsection{Deployment and Production}
\label{sec:frameworks-deployment-production}
This dimension covers where a framework can run, how other systems can call its workflows, and what its license permits.

\textbf{Cross-Platform.} This criterion asks whether a framework can be installed and run on several operating systems or deployment environments~\citep{wang2025openhands,wolstencroft2013taverna}. Full Support requires official support for several major environments, such as Linux, macOS, Windows, or portable containers. Dependence on experimental ports or compatibility layers counts as Partial Support. Browser or API access to a remote service is assessed under Serving and API Integration.

\textbf{Serving and API Integration.} This criterion asks whether external systems can call a workflow through an API, endpoint, webhook, hosted application, embeddable service, or SDK~\citep{openai2026agentssdk,nygard2007release}. Full Support requires an official interface for external calls. Local wrappers, limited webhooks, optional deployment products, or user-managed servers count as Partial Support.

\textbf{Open Source.} This criterion asks whether the source code for the framework's main workflow capabilities is available under a license that permits use, modification, redistribution, and further development~\citep{n8n_github2026,dify_github2026}. A source-available license that restricts commercial hosting, multi-tenant use, redistribution, branding, or competing services counts as Partial Support. Closed code, or public code without a reuse license, receives No Support.

\subsection{Comparative Findings}
\label{sec:frameworks-comparative-findings}
Based on the definitions in Section~\ref{sec:frameworks-capability-support}, Table~\ref{tab:framework-criteria-matrix} reports 960 support ratings for 32 frameworks across 30 criteria.

\begin{figure*}[!tp]
\centering
\begin{adjustbox}{width=0.94\textwidth,center}
\begin{tikzpicture}[
  x=0.105cm,
  y=0.56cm,
  font=\fontsize{7.8}{9.0}\selectfont,
  dimcode/.style={anchor=north west,inner sep=0pt,
    font=\fontsize{7.5}{8.7}\selectfont},
  dimname/.style={anchor=north east,align=right,inner sep=0pt,
    font=\fontsize{7.5}{8.7}\selectfont},
  pct/.style={inner sep=0pt,text=dimlabel,font=\fontsize{7.8}{9.0}\selectfont},
  unclearvalue/.style={anchor=west,inner sep=0pt,text=black!70,
    font=\fontsize{7.2}{8.5}\selectfont}
]
\definecolor{dimfull}{HTML}{526B91}
\definecolor{dimpartial}{HTML}{A9C0D4}
\definecolor{dimno}{HTML}{C5B9D0}
\definecolor{dimunclear}{HTML}{E3E5E8}
\definecolor{dimlabel}{HTML}{172A37}

\foreach \x in {0,20,40,60,80,100} {
  \draw[gray!24,dashed,line width=0.3pt]
    (\x,0.45) -- (\x,10.50);
  \draw[black!70,line width=0.4pt]
    (\x,0.45) -- (\x,0.31);
  \node[anchor=north,inner sep=1pt]
    at (\x,0.19) {\x\%};
}

\newcommand{\dimPercent}[1]{%
  \pgfmathprintnumber[fixed,precision=1,fixed zerofill]{#1}\%}

\newcommand{\dimensionSupportBar}[8]{%
  \pgfmathsetmacro{\dimFullEnd}{100*#5/#4}%
  \pgfmathsetmacro{\dimPartialEnd}{100*(#5+#6)/#4}%
  \pgfmathsetmacro{\dimNoEnd}{100*(#5+#6+#7)/#4}%
  \pgfmathsetmacro{\dimPartialPct}{100*#6/#4}%
  \pgfmathsetmacro{\dimNoPct}{100*#7/#4}%
  \pgfmathsetmacro{\dimUnclearPct}{100*#8/#4}%
  \node[dimcode] at (-46.5,{#1+0.27}) {#2};
  \node[dimname] at (-2.5,{#1+0.27})
    {#3\\[-0.2pt]{\fontsize{6.8}{7.8}\selectfont\textcolor{black!65}{\mbox{($N=#4$)}}}};
  \fill[dimfull] (0,{#1-0.33})
    rectangle (\dimFullEnd,{#1+0.33});
  \fill[dimpartial] (\dimFullEnd,{#1-0.33})
    rectangle (\dimPartialEnd,{#1+0.33});
  \fill[dimno] (\dimPartialEnd,{#1-0.33})
    rectangle (\dimNoEnd,{#1+0.33});
  \ifnum#8>0
    \fill[dimunclear] (\dimNoEnd,{#1-0.33})
      rectangle (100,{#1+0.33});
  \fi
  \node[pct,text=white] at ({\dimFullEnd/2},#1)
    {\dimPercent{\dimFullEnd}};
  \node[pct] at ({(\dimFullEnd+\dimPartialEnd)/2},#1)
    {\dimPercent{\dimPartialPct}};
  \pgfmathtruncatemacro{\dimSmallNo}{\dimNoPct<6}%
  \ifnum\dimSmallNo=1
    \draw[dimno!65!black,line width=0.3pt]
      ({(\dimPartialEnd+\dimNoEnd)/2},{#1+0.33}) --
      ({(\dimPartialEnd+\dimNoEnd)/2},{#1+0.49});
    \node[pct,anchor=south,text=dimno!45!black]
      at ({(\dimPartialEnd+\dimNoEnd)/2},{#1+0.52})
      {\dimPercent{\dimNoPct}};
  \else
    \node[pct] at ({(\dimPartialEnd+\dimNoEnd)/2},#1)
      {\dimPercent{\dimNoPct}};
  \fi
  \ifnum#8>0
    \draw[black!40,line width=0.3pt] (100,#1) -- (101.6,#1);
  \fi
  \node[unclearvalue] at (102.3,#1) {\dimPercent{\dimUnclearPct}};
}

\node[anchor=south,inner sep=0pt,text=black!60,
  font=\fontsize{6.7}{7.8}\selectfont] at (105,10.65) {Unclear};

\dimensionSupportBar{10}{D1}{Workflow Modeling}{96}{67}{24}{4}{1}
\dimensionSupportBar{9}{D2}{Orchestration}{96}{54}{32}{6}{4}
\dimensionSupportBar{8}{D3}{Agent Abstraction}{96}{60}{19}{16}{1}
\dimensionSupportBar{7}{D4}{Interaction}{160}{82}{53}{24}{1}
\dimensionSupportBar{6}{D5}{Tool and Protocol Integration}{96}{62}{10}{24}{0}
\dimensionSupportBar{5}{D6}{Memory and Context}{96}{53}{31}{11}{1}
\dimensionSupportBar{4}{D7}{Security and Safety}{96}{48}{23}{19}{6}
\dimensionSupportBar{3}{D8}{Observability and Auditability}{64}{27}{27}{9}{1}
\dimensionSupportBar{2}{D9}{Evaluation and Testing}{64}{23}{20}{20}{1}
\dimensionSupportBar{1}{D10}{Deployment and Production}{96}{76}{12}{7}{1}

\draw[black!75,line width=0.55pt] (0,10.50) -- (0,0.45) -- (100,0.45);
\node[anchor=north,inner sep=0pt,font=\fontsize{7.8}{9.0}\selectfont]
  at (50,-0.43) {Percentage of criterion--framework ratings};

\node[anchor=north,draw=black!30,line width=0.35pt,
  inner xsep=9pt,inner ysep=6pt,font=\fontsize{7.8}{9.0}\selectfont]
  at ([yshift=-7pt]current bounding box.south) {
  \textcolor{dimfull}{\rule{9pt}{6pt}}\enspace Full Support
  \hspace{0.6cm}
  \textcolor{dimpartial}{\rule{9pt}{6pt}}\enspace Partial Support
  \hspace{0.6cm}
  \textcolor{dimno}{\rule{9pt}{6pt}}\enspace No Support
  \hspace{0.6cm}
  \textcolor{dimunclear}{\rule{9pt}{6pt}}\enspace Unclear
};
\end{tikzpicture}
\end{adjustbox}
\par\vspace{0.35em}
{\raggedright\footnotesize
\textit{Note.} Each bar summarizes criterion--framework ratings within a dimension.
$N$ is the number of criteria in that dimension multiplied by 32 frameworks.
Unclear denotes insufficient or conflicting evidence; its percentages are shown
to the right of the bars. Percentages may not sum to 100\% due to rounding.\par}
\caption{Distribution of support ratings by capability dimension.}
\label{fig:framework-support-distribution}
\end{figure*}

\textbf{Observability and evaluation.}
Support is stronger for construction and deployment than for observability and evaluation (Figure~\ref{fig:framework-support-distribution}). Full Support reaches 69.8\% in Workflow Modeling and 79.2\% in Deployment and Production, compared with 42.2\% in Observability and Auditability and 35.9\% in Evaluation and Testing. Research clarifies the significance of this gap: AgentOps identifies lifecycle artifacts for tracing~\citep{dong2024agentops}, while AgentBoard, ToolSandbox, and Agent-as-a-Judge provide progress measures, state-based milestone checks, and task-specific judgments, respectively~\citep{ma2024agentboardanalyticalevaluationboard,lu2025toolsandbox,zhuge2025agentasajudgeevaluateagentsagents}. Recording execution and assessing it therefore require distinct capabilities. Only seven frameworks fully support both Trace Logging and Dataset-Based Evaluation. Selection should check their joint availability and how execution records enter evaluation.

\textbf{Composition and control.}
Dynamic Workflow Modeling receives Full Support in 23 frameworks, Runtime Routing and Control in 17, and both in 14. A related gap separates Multi-Agent Composition from Agent Communication, with broader support for the former. AutoGen's programmable conversations and MetaGPT's SOPs illustrate explicit interaction arrangements~\citep{wu2024autogen,hong2024metagpt}, while AgentVerse adjusts group composition during collaborative problem solving~\citep{chen2024agentverse}. These examples distinguish organizing interactions from revising the participating team. Together, the two comparisons motivate checking structural flexibility, communication, and runtime control as complementary requirements before determining whether additional implementation is needed.

\textbf{Human intervention.}
Human Input receives Full Support in 25 frameworks, Pause and Resume in 18, and Human Override in eight. Examples illustrate different participation mechanisms: AutoGen incorporates human replies into agent conversations~\citep{wu2024autogen}. LangGraph allows execution to pause for review and continue with edited state~\citep{langgraph_github2026}. For tasks requiring correction, the decisive requirement is whether users can explicitly modify the ongoing workflow and have those changes affect subsequent execution.

\textbf{Protocol interoperability.}
Ehtesham et al.~\citep{ehtesham2025survey} distinguish MCP's tool and resource access from A2A's agent discovery, task exchange, and lifecycle handling. Tool Invocation and MCP receive Full Support in 29 and 23 frameworks, while 10 fully support A2A and 19 provide no A2A support. Applications requiring A2A therefore need to verify its support independently of tool access. The A2A ratings do not assess alternative communication mechanisms.

\textbf{Framework selection.}
Paradigm-level profiles support initial screening. We compute Full Support proportions separately for code-driven ($n=11$), configuration-driven ($n=8$), low-code ($n=8$), and goal-driven ($n=5$) frameworks. Code-driven frameworks lead in workflow modeling (75.8\%), orchestration (72.7\%), and agent abstraction (87.9\%), as well as in interaction, tool and protocol integration, and memory and context. Low-code frameworks have the highest proportions in security and safety (66.7\%), observability and auditability (75.0\%), and evaluation and testing (43.8\%). Within configuration-driven frameworks, modeling and deployment exceed orchestration and evaluation. Goal-driven frameworks lead in deployment and production (93.3\%) and have the lowest proportions in agent abstraction and observability. The observability result makes inspection of generated execution a particular selection concern~\citep{ dong2024agentops}. These group profiles identify areas to examine, while the framework-level matrix and implementation evidence are needed to verify required capability combinations and their integration.

\section{Applications}
\label{sec:application}

Agent workflow design depends on intended outcomes, operating conditions, and application constraints. This section examines five application requirement dimensions and connects them to workflow design, framework selection, and evaluation. It then analyzes three workflow forms based on the primary result to be validated: artifact-oriented, discovery-oriented, and decision-oriented workflows.

\subsection{Requirement Dimensions}
\label{sec:application-requirement-dimensions}

At the workflow level, application requirements concern the outputs produced and outcomes achieved, the execution information retained, and the controls that govern operation~\citep{qiao2024taskweavercodefirstagentframework,wang2025openhands}. We use these recurring properties to define five application requirement dimensions: result effectiveness, traceability, operational efficiency, robustness, and safety governance~\citep{ma2024agentboardanalyticalevaluationboard,lu2025toolsandbox}. The discussion below connects each dimension to workflow construction, framework selection, and evaluation.

\textbf{Result effectiveness} asks whether workflow execution achieves the intended outcome under its conditions of use. Relevant qualities include correctness, completeness, suitability, and practical utility \citep{ma2024agentboardanalyticalevaluationboard}. Constructing a workflow therefore begins with explicit success criteria and checks that can show whether they have been met. Tests and tool feedback can guide revision when outcomes are directly observable. Outcomes that are harder to assess require independent evaluation or human review \citep{lu2025toolsandbox}. A suitable framework should allow checks at the appropriate steps and return their feedback to the revision process. Evaluation records should include test results, tool feedback, and review outcomes.

\textbf{Traceability} is the ability to reconstruct an execution and connect the final output to its key inputs, information sources, intermediate states, tool operations, result versions, and human interventions \citep{lewis2020retrieval}. Construction requires stable links among these records, together with object identifiers and version information \citep{ma2024agentboardanalyticalevaluationboard}. A suitable framework should store the records as distinct, connected objects. Evaluation should then establish that the final output can be followed back to its sources and key processing steps \citep{lu2025toolsandbox}.

\textbf{Operational efficiency} covers the time and resources consumed between receiving a request and completing the corresponding task. Relevant measures include end-to-end latency, throughput, model and tool-call costs, and computing, network, and storage overhead \citep{chen2024tmlr-frugalgpt}. Efficient design makes dependencies explicit, runs independent steps in parallel, and limits unnecessary model, retrieval, and tool calls. Parallel function calling \citep{kim2024llm} and model selection \citep{ong2025routellm} can reduce latency or cost when the dependency structure permits their use. Relevant framework capabilities include parallel execution, model selection, and call limits. Evaluation should report the total time and cost of the complete workflow.

\textbf{Robustness} is the ability to preserve expected behavior and control boundaries across repeated runs, changing inputs, local failures, and environmental changes. It also determines when a workflow should retry, degrade, switch paths, or stop. Common faults call for bounded retries, alternative paths, and saved intermediate states~\citep{koehler2011recovery,poola2017taxonomy}. Before rolling back, compensating for, or handing over an operation that modifies external environment state, the workflow should confirm whether that operation has already run. Selecting a framework should therefore consider exception handling, state persistence, alternative paths, and human takeover. Evaluation should test recovery from faults and check that completed operations are not repeated.

\textbf{Safety governance} covers the controls used to prevent unacceptable consequences and manage permissions, human intervention, auditing, and accountability. These controls are usually hard constraints when a workflow can affect people, funds, or real systems \citep{bertino1999specification}. Construction should specify which actions may run automatically, which must be recorded, and which require approval, while limiting permissions to the needs of the current step \citep{botha2001separation}. High-risk workflows should separate recommendation, review, authorization, and execution \citep{debenedetti2024agentdojo}. The framework should support permission and runtime isolation, human approval, auditing, and emergency termination; evaluation should verify that these controls work as intended.

\subsection{Workflow Forms}
\label{sec:application-workflow-forms}

\begin{figure}[!tp]
    \centering
    \includegraphics[width=\linewidth]{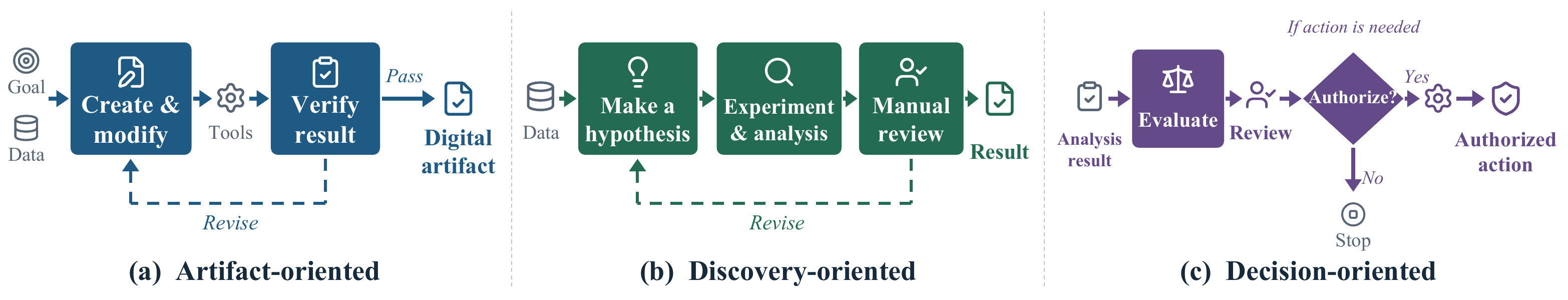}
    \caption{Three forms of application-driven agent workflows.}
    \label{fig:application-workflow-forms}
\end{figure}

The five dimensions in Section~\ref{sec:application-requirement-dimensions} apply to all three forms in Figure~\ref{fig:application-workflow-forms}. The three forms differ in what must be verified. For artifact-oriented workflows it is a digital artifact or external state, for discovery-oriented workflows an evidence-supported conclusion, and for decision-oriented workflows a recommended action or the effect of an authorized operation.

\noindent\textbf{Artifact-oriented workflows.}
The primary output is a digital artifact, or the intended outcome is a verifiable external environment state. Product construction and system operation commonly take this form, producing a software system or data product, or establishing a specified external environment state. These workflows create, modify, or organize software and data, or change external environment state, in settings where the outputs and outcomes can be checked \citep{drouin2024workarena,xie2024osworld}. A typical workflow reads the current state, performs an operation, checks the result, and adjusts its next step when needed \citep{yang2024swe}. Construction therefore depends on reliable tool access, current-state feedback, and result checking. Work on real systems and executable code also requires suitable permission limits and runtime isolation
\citep{wang2025openhands,debenedetti2024agentdojo}.

\noindent\textbf{Discovery-oriented workflows.}
An evidence-supported conclusion is the primary output. This form is common in knowledge analysis and scientific exploration, where conclusions are drawn from literature, data, computation, or experiments \citep{bran2024chemcrow}. Each conclusion should remain connected to the sources, versions of data and methods, assumptions, and observations that support it \citep{xin2025agenticscience}, and the analytical process should be open to review. A typical workflow defines a question, gathers evidence, develops a hypothesis, conducts an analysis or experiment, and submits the result to independent review \citep{Boiko2023}. Required framework support includes retrieval and scientific-tool integration, source and version records, preservation of the analytical process, repeatable execution, and independent evaluation \citep{ruan2024llmrdf}. Physical experiments also need approval and termination mechanisms suited to their risks \citep{mandal2025afmagent,tang2025risksaiscientists}.

\noindent\textbf{Decision-oriented workflows.}
The primary output is a recommendation for the next action; when an authorized operation is carried out, its outcome is the effect on people, assets, rights, or organizational operations~\citep{bertino1999specification,botha2001separation}. Clinical and financial applications commonly take this form~\citep{kim2024mdagents,schmidgall2026agentclinic,yang2024finrobot}. It concerns deciding whether to act; a workflow that only implements an already specified technical state change is Artifact-oriented. A typical workflow collects and verifies evidence and produces a recommendation. If execution is required, professional review and authorization precede action and monitoring. The framework should support distinct roles, scoped permissions, human approval, audit logs of actions and approvals, permission withdrawal, and emergency termination~\citep{zhao2026healthcareagents}. If evidence or authorization is insufficient, the workflow should stop and refer the case to an appropriate professional.

Applications can combine the forms in Figure~\ref{fig:application-workflow-forms}. A discovery stage may inform a decision stage, for example. Assess each against its own primary result and requirements, including authorization and accountability wherever an action is executed.

\section{Optimization}
\label{sec:optimization}
Agent workflows can pursue a given task objective through different arrangements of agents, resources, and execution steps. Optimization seeks to improve task performance and resource efficiency within application constraints. This section examines optimization objectives, the components targeted for change, and methods for modifying them.

\subsection{Optimization Objectives}
\label{sec:optimization-objectives}
The five requirement dimensions in Section~\ref{sec:application-requirement-dimensions} guide the choice of objectives and constraints. An objective states what should improve, a metric measures it, and a constraint excludes unacceptable alternatives. Maximizing task success within a budget is one such formulation. For joint accuracy and cost optimization, a Pareto frontier compares evaluated candidates~\citep{kapoor2025aiagents}. Among candidates satisfying the constraints, it retains those for which no alternative improves one objective without worsening the other. Application priorities guide the choice among them.

Table~\ref{tab:optimization-metrics} lists representative metrics and their sources. Workflow quality-of-service (QoS) models combine the time, cost, and reliability of individual activities into workflow-level measures~\citep{cardoso2004qos}. Step-level execution reliability does not establish whether LLM decisions are semantically correct or their errors propagate to later steps. A run that stops early because of failure may use fewer LLM calls. Call counts should therefore be assessed together with task success~\citep{prasad2024adapt}. Comparisons require a stated workload, operating conditions, and accounting scope.

Traceability concerns whether records connect the final result to the execution that produced it. Applying provenance completeness measures~\citep{cheah2012provenance} to adaptive workflows requires identifying the events and dependencies expected for that execution. An unexecuted branch is not a missing record.

Robustness evaluation distinguishes consistent task completion from recovery after failure. For consistency, $\mathrm{pass}^{k}$ requires success in all $k$ repeated trials of a task~\citep{yao2025taubench}, whereas scenario goal completion requires success on all task variants within a scenario~\citep{trivedi2024appworld}. Recovery must be assessed for both speed and correctness. Recovery time measures the duration needed to restore execution state~\citep{koehler2011recovery}, while evaluation must also verify correct continuation without repeating completed external actions.

Safety evaluation concerns specific threats and policies. Attack success rates measure how often the evaluated attacks achieve their objective~\citep{debenedetti2024agentdojo}. Policy-compliant completion measures how often tasks finish without violating the evaluated policies~\citep{levy2026stwebagentbench}. Neither result establishes safety under untested threats or policies.

\begin{table*}[!tp]
\centering
\caption{Representative metrics for agent workflow optimization.}
\label{tab:optimization-metrics}
\small
\setlength{\tabcolsep}{6pt}
\renewcommand{\arraystretch}{1.15}
\begin{tabularx}{\textwidth}{>{\RaggedRight\arraybackslash}p{0.27\textwidth}>{\RaggedRight\arraybackslash}X}
\toprule

\textbf{Requirement dimension} & \textbf{Representative metrics} \\
\midrule

\rowcolor{surveybluebg}
Result effectiveness
& success rate~\citep{ma2024agentboardanalyticalevaluationboard}; progress rate~\citep{ma2024agentboardanalyticalevaluationboard}; report quality score (RACE)~\citep{du2026deepresearchbench} \\
\addlinespace[4pt]

\rowcolor{white}
Traceability
& provenance completeness~\citep{cheah2012provenance} \\
\addlinespace[4pt]

\rowcolor{surveybluebg}
Operational efficiency
& execution cost~\citep{zhang2025aflow}; latency~\citep{kim2024llm}; tokens~\citep{kim2024llm}; LLM calls~\citep{prasad2024adapt}; throughput~\citep{luo2026agentix} \\
\addlinespace[4pt]

\rowcolor{white}
Robustness
& $\mathrm{pass}^{k}$~\citep{yao2025taubench}; scenario goal completion (SGC)~\citep{trivedi2024appworld}; recovery time~\citep{koehler2011recovery} \\
\addlinespace[4pt]

\rowcolor{surveybluebg}
Safety governance
& attack success rate~\citep{debenedetti2024agentdojo}; utility under attack~\citep{debenedetti2024agentdojo}; completion under policy (CuP)~\citep{levy2026stwebagentbench} \\
\bottomrule
\end{tabularx}
\end{table*}

\subsection{Optimization Targets}
\label{sec:optimization-targets}

Within each optimization comparison, the task specification $g$ fixes the intended outcome, success criteria, and necessary constraints. Revising that outcome defines a new task specification, whereas changing how it is achieved can modify several constituents of $\mathcal{W}$ in Section~\ref{sec:architecture}.

For agents in $\mathcal{A}$, optimization can change instructions, demonstrations supplied as worked examples in prompts, and the model used by each agent. It can also revise retained experience, such as failure reflections or reusable task steps, and train execution-policy parameters. Agent Lightning~\citep{agentlightning2025}, for example, trains task-executing agents from workflow data. The learned parameters belong to the executing agents rather than a workflow generator. Resources $\mathcal{R}$ include tools, services, data, and execution environments. Changing a tool implementation or assigning calls to serving engines changes $\mathcal{R}$, whereas replacing an agent's model changes $\mathcal{A}$. Deployment conditions are targets when deliberately selected by the optimizer and comparison conditions when held fixed.

Orchestration $\mathcal{O}$ concerns decomposition, dependencies, responsibility allocation, and available control or communication paths. Coordination $\mathcal{C}$ governs message propagation and state synchronization within those arrangements, including shared-memory updates. Revising a recovery path changes $\mathcal{O}$, while synchronizing state during recovery concerns $\mathcal{C}$. Local tool selection belongs to an agent's decision policy, while revising tool-exposure steps or invocation dependencies also changes $\mathcal{O}$. Classification follows the changed object, not simply whether a change occurs at runtime.

Governance $\Omega$ specifies permissions, budgets, approvals, and recording requirements. Enforcement mechanisms may change, but mandatory requirements remain binding even if relaxing them lowers execution cost~\citep{bertino1999specification,agentspec2026}.

\subsection{Optimization Methods}
\label{sec:optimization-methods}

We examine four overlapping, non-exhaustive groups of optimization mechanisms. Table~\ref{tab:workflow-optimization-methods} identifies their targets. Performance comparisons draw on reported experimental results from workflow instances within the scope and execution model of Sections~\ref{sec:background-definition-scope} and~\ref{sec:architecture-agent-execution}.

\begin{table*}[!tp]
\centering
\caption{Representative methods for optimizing agent workflows and their components.}
\label{tab:workflow-optimization-methods}
\fontsize{8.5}{10.5}\selectfont
\setlength{\tabcolsep}{5pt}
\renewcommand{\arraystretch}{1.15}
\begin{NiceTabular}{>{\RaggedRight\arraybackslash}p{0.17\textwidth}>{\RaggedRight\arraybackslash}p{0.22\textwidth}>{\RaggedRight\arraybackslash}p{\dimexpr0.61\textwidth-6\tabcolsep\relax}}
\toprule
\textbf{Category} & \textbf{Method} & \textbf{Workflow targets} \\
\midrule
\Block[l,t,fill=surveybluebg]{5-1}{\textcolor{surveyblueink}{\textbf{Feedback-guided search}}} & AgentPrune~\citep{zhang2025agentprune}
& communication links ($\mathcal{O}$) \\
 & AFlow~\citep{zhang2025aflow}
& control-flow ($\mathcal{O}$); prompts ($\mathcal{A}$) \\
 & AgentSquare~\citep{agentsquare2025}
& module configurations ($\mathcal{A}$); planning control ($\mathcal{O}$) \\
 & DGM~\citep{dgm2026}
& tool implementations ($\mathcal{R}$); execution logic ($\mathcal{O}$) \\
 & ScoreFlow~\citep{wang2025scoreflow}
& workflow operator composition ($\mathcal{O}$); prompts ($\mathcal{A}$) \\
\addlinespace[2pt]
\midrule
\addlinespace[2pt]
\Block[l,t,fill=surveybluebg]{7-1}{\textcolor{surveyblueink}{\textbf{Selection and routing}}} & MasRouter~\citep{yue2025masrouter}
& team arrangement ($\mathcal{O}$); roles and models ($\mathcal{A}$) \\
 & MaAS~\citep{zhang2025maas}
& workflow operator composition ($\mathcal{O}$); prompts ($\mathcal{A}$) \\
 & NeuralFSM~\citep{wang2026neuralfsm}
& state transitions ($\mathcal{O}$) and message routing ($\mathcal{C}$) \\
 & SWE-Router~\citep{swerouter2026}
& model selection ($\mathcal{A}$); restart decisions ($\mathcal{O}$) \\
 & EcoAct~\citep{ecoact2024}
& tool registration ($\mathcal{O}$); tool-description context ($\mathcal{A}$) \\
 & AgentDropoutV2~\citep{agentdropoutv22026}
& message filtering and revision ($\mathcal{C}$); retries and fallback ($\mathcal{O}$) \\
 & DALA~\citep{fan2026dala}
& message selection and compression ($\mathcal{C}$) \\
\addlinespace[2pt]
\midrule
\addlinespace[2pt]
\Block[l,t,fill=surveybluebg]{3-1}{\textcolor{surveyblueink}{\textbf{Experience and context updates}}} & Reflexion~\citep{shinn2023reflexion}
& experience memory ($\mathcal{A}$) \\
 & AWM~\citep{wang2025workflowmemory}
& workflow memory ($\mathcal{A}$) \\
 & ACE~\citep{zhang2026ace}
& reusable context ($\mathcal{A}$) \\
\addlinespace[2pt]
\midrule
\addlinespace[2pt]
\Block[l,t,fill=surveybluebg]{4-1}{\textcolor{surveyblueink}{\textbf{Planning and scheduling}}} & ADaPT~\citep{prasad2024adapt}
& task decomposition ($\mathcal{O}$) \\
 & LATS~\citep{zhou2024lats}
& action-branch exploration ($\mathcal{O}$) \\
 & LLMCompiler~\citep{kim2024llm}
& tool-call dependencies and schedule ($\mathcal{O}$) \\
 & Agentix~\citep{luo2026agentix}
& scheduling ($\mathcal{O}$); serving-engine assignment ($\mathcal{R}$) \\
\bottomrule
\end{NiceTabular}
\end{table*}

\textbf{Feedback-guided search.} These methods evaluate candidate workflows, then use the results to revise workflow designs or train workflow generators. AFlow~\citep{zhang2025aflow} searches code-defined prompts, workflow operators (i.e., reusable nodes or steps), and control-flow using execution scores and search history. ScoreFlow~\citep{wang2025scoreflow} instead trains a generator with score-based preferences to produce input-specific workflow operator compositions and prompts. Its learned parameters belong to the generator rather than the task-executing agents. Generating a workflow for each input before execution differs from revising its structure in response to feedback while it runs. Both methods can produce coding workflows in which test feedback guides revisions to the code being generated for the current task. Validation scores instead evaluate candidate workflows and guide changes to the workflow design or its generator. Beyond prompts and workflow operator compositions, Darwin G{\"o}del Machine (DGM)~\citep{dgm2026} revises editing tools and the logic for repeated attempts and review, retaining a candidate archive while keeping foundation-model weights fixed.

\textbf{Selection and routing.} The timing of selection determines which evidence is available and which execution costs have already been incurred. Before execution, MasRouter selects collaboration modes, agent roles, and LLM assignments for the input task~\citep{yue2025masrouter}. SWE-Router~\citep{swerouter2026} instead uses the first few steps of mini-SWE-agent with a cheaper model to decide whether to continue or switch to a stronger model. On a switch, the stronger model starts again from the original problem description rather than continuing the cheaper model's trajectory. Reported costs include the cheaper model's initial steps even when execution restarts. Selection can also determine what information later agents receive. DALA~\citep{fan2026dala} selects messages through auctions under a per-round token budget, using bids based on predicted value and length. Agents may send shorter messages or remain silent. This changes message propagation within existing connections, whereas deleting communication links changes orchestration. A message budget alone does not establish lower end-to-end cost because message generation and selection must also be counted.

\textbf{Experience and context updates.} With executing model weights fixed, experience updates change guidance whose value depends on its content, maintenance, and reuse within or across tasks. Failure reflections, as in Reflexion~\citep{shinn2023reflexion}, guide later attempts, whereas Agent Workflow Memory (AWM)~\citep{wang2025workflowmemory} abstracts successful interactions into reusable subtask steps. AWM supplies textual guidance for later actions rather than executing remembered workflows as new tools. To maintain accumulated guidance, ACE~\citep{zhang2026ace} adds or revises context entries through generation, reflection, and curation. Its online setting carries updates across tasks, while its offline setting prepares context before use. Evaluation must separate the effect of retained guidance from that of extra attempts. Within-task retry gains do not establish transfer to unrelated tasks, and incorrect feedback can preserve an unhelpful lesson.

\textbf{Planning and scheduling.} Execution feedback can change the work to be performed as well as its order. In its WebShop instance, Language Agent Tree Search (LATS)~\citep{zhou2024lats} explores alternative action trajectories using environment feedback, value estimates, and reflection. This is execution planning rather than a search for a reusable workflow design. Failure-triggered decomposition can introduce additional subtasks~\citep{prasad2024adapt}, so the work available for scheduling can evolve during execution. Dependency-based scheduling determines when tool calls can proceed. LLMCompiler~\citep{kim2024llm} dispatches calls by input dependencies and replans when observations require additional work. Its WebShop comparison with ReAct uses the same underlying model and reports higher success but longer latency. Parallel dispatch therefore does not guarantee lower task latency when execution includes more exploration. In a complementary deployment view, Agentix~\citep{luo2026agentix} prioritizes calls by accumulated program service time and observed critical-path estimates, and assigns calls to serving engines. Its evaluations keep application control logic unchanged, so the results concern serving latency and throughput rather than improved task reasoning.

Whole-task evaluation must separate optimization investment from execution cost~\citep{kapoor2025aiagents}. Lower per-run spending does not establish that search or training costs are recovered. Reuse allows these costs to be spread across subsequent executions. Accounting should include candidate evaluation, context updates, retries, and runtime control overhead when they contribute to the result. Conditions for learning or selection must be distinguished from test conditions. AFlow~\citep{zhang2025aflow} separates search validation from testing and examines transfer between executor models, supporting reuse only under the tested changes. The selected model is a decision variable when chosen by the optimizer, and a potential confound otherwise. Combinations, such as routing inside a generated workflow, require joint evaluation rather than adding separately reported gains. Among the 19 methods in Table~\ref{tab:workflow-optimization-methods}, workflow orchestration and agent configuration are the most frequent optimization targets. Within the objectives and constraints in Section~\ref{sec:optimization-objectives}, method choice depends on the changed component, feedback available at decision time, and scope of reuse.

\section{Challenges}
\label{sec:challenges}
Building on the preceding analyses, this section examines open challenges in long-horizon reliability, scalable multi-agent collaboration, and execution across system boundaries. It identifies research questions and outlines directions for further investigation.

\subsection{Reliability over Long-Horizon Execution}
\label{sec:challenges-long-horizon}

\textbf{Long-horizon state reliability.}
Long-running workflows depend on state established in earlier steps. General AgentBench reports a context ceiling in sequential test-time scaling, and studies of multi-turn conversations show that longer interactions do not necessarily improve performance~\citep{li2026benchmark,ICLR2026_59f6421e}. Stateful tool use introduces further dependencies between actions~\citep{lu2025toolsandbox}. Memory may preserve earlier information, but stored content can become stale or inconsistent~\citep{du2026memory}. This becomes difficult when later steps rely on earlier tool results that are no longer available in the model context. A key research question is how to retain or update state while preserving the information required by the subsequent steps.

\textbf{Completion verification and recovery.}
Successful model or tool calls do not establish task completion. General AgentBench identifies a verification gap between generating candidate trajectories and recognizing successful ones~\citep{li2026benchmark}. $\tau$-bench evaluates the resulting external environment state~\citep{yao2025taubench}, while ToolSandbox tests intermediate behavior under stateful dependencies~\citep{lu2025toolsandbox}. Agent Skills can make procedures reusable~\citep{zhang2025equipping}, but their triggering and execution also require evaluation~\citep{kundel2026testing}. 
An open question is where to place verification checkpoints and how to resume safely when earlier actions have changed the external state~\citep{li2026benchmark,lu2025toolsandbox,yao2025taubench,kundel2026testing}.
In workflows with stale observations or failed tool calls, researchers could compare end-of-task verification with checkpoints placed according to task dependencies and measure verified completion rates, repeated actions during recovery, and verification overhead.

\textbf{Temporal validity.}
An otherwise correct result may be unusable if produced too late. Model cascades illustrate the trade-off between computational cost and output quality~\citep{chen2024tmlr-frugalgpt}; LLMCompiler shows how parallelizing independent calls can reduce latency~\citep{kim2024llm}. In settings that depend on changing environmental observations, as illustrated by PaLM-E~\citep{driess2023palmeembodiedmultimodallanguage}, information may become stale before an action is taken. Reducing latency alone is insufficient if an action uses an outdated observation. Evaluation must account for whether a decision remains valid at execution time~\citep{kim2024llm, driess2023palmeembodiedmultimodallanguage, chen2024tmlr-frugalgpt}.

\subsection{Scalable Multi-Agent Collaboration}
\label{sec:challenges-multi-agent}
Long-horizon execution stresses state over time. Multi-agent workflows must also coordinate work across agents.

\textbf{Coordination costs at scale.}
Adding agents does not guarantee better performance. Failure analyses link problems to coordination design and inadequate verification~\citep{NEURIPS2025_b1041e52}. Controlled experiments show that outcomes depend on agent capability and task-appropriate coordination~\citep{kim2026capable}. General AgentBench likewise finds that more candidate trajectories are of limited value without reliable selection~\citep{li2026benchmark}. Scaling studies report diminishing returns for homogeneous teams, with potential gains from complementary agents~\citep{yang2026understanding}. Parallel execution may reduce task time, but additional handoffs and repeated work can offset those gains. 
A central question is when the gains from specialization justify the cost of coordination~\citep{li2026benchmark,yang2026understanding,kim2026capable,NEURIPS2025_b1041e52}. Under matched total inference budgets, researchers could compare single-agent workflows, homogeneous teams, and teams of specialists across tasks with different coordination demands, measuring task success rates, execution latency, and communication overhead.

\textbf{State management and monitoring.}
With multiple agents, intermediate outputs may enter shared workspaces and influence subsequent decisions. Errors can propagate, while duplicated outputs may appear to provide independent evidence. Such failures can reflect coordination design rather than isolated agent mistakes~\citep{NEURIPS2025_b1041e52}. Internal communication also creates privacy risks: AgentLeak finds that sensitive information may be exposed before the final response~\citep{el2026agentleak}. A final response cannot reveal all such information flows or identify which agent introduced an incorrect shared result. One research direction is to identify which updates and communication events require validation or monitoring, and limit execution overhead~\citep{el2026agentleak, NEURIPS2025_b1041e52}.

\subsection{Workflow Execution Across System Boundaries}
\label{sec:challenges-cross-system}
Cross-platform delegation extends coordination beyond a single system's interfaces and control assumptions.

\textbf{Semantic interoperability.}
Protocols can connect systems without ensuring that requests have the same meaning. MCP standardizes access to external resources~\citep{mcp2025specification}, while A2A supports communication between agents across frameworks~\citep{linuxfoundation2026a2a}. These protocols address different parts of execution~\citep{ehtesham2025survey}. Likewise, packaged Agent Skills depend on the receiving runtime and its available resources~\citep{zhang2025equipping}. A remote agent may accept a message yet make different assumptions about the required output or the state of the task. Interoperability therefore requires compatible interpretations of tasks, beyond valid message exchange~\citep{zhang2025equipping, ehtesham2025survey, mcp2025specification, linuxfoundation2026a2a}.

\textbf{Authorization across delegation.}
Delegating a user request to remote agents changes who can act on it. MCP specifies authorization requirements for protected resources~\citep{mcp2025specification}; A2A enables delegation across agent boundaries~\citep{linuxfoundation2026a2a}. AgentRFC identifies risks in credential handling and consent when protocols are combined~\citep{zheng2026agentrfc}. Untrusted external content presents another risk: AgentDojo demonstrates prompt-injection attacks through tool outputs~\citep{debenedetti2024agentdojo}. Permission to access a service does not necessarily imply permission to perform every action available through it. A key research problem is how to preserve and enforce authorization scope across successive delegations and prevent external content from being treated as authorized instructions~\citep{zheng2026agentrfc, debenedetti2024agentdojo, mcp2025specification, linuxfoundation2026a2a}.

\textbf{Traceability across systems.}
Cross-system failures are difficult to attribute to one component. Agentgateway offers traffic mediation and observability for MCP and A2A interactions~\citep{agentgateway_connectivity}, but integration-level traces cannot alone verify task outcomes. AgentRFC raises concerns about audit completeness across combined protocols~\citep{zheng2026agentrfc}; AgentDojo illustrates the importance of recording untrusted inputs that influence behavior~\citep{debenedetti2024agentdojo}. Otherwise, a successful local tool call may conceal an error introduced earlier in the delegation chain. An open problem is how to link execution records across systems so that delegated actions and their outcomes can be traced to the initiating request~\citep{zheng2026agentrfc,agentgateway_connectivity,debenedetti2024agentdojo}.
A benchmark could run the same delegated tasks across pairs of frameworks and assess whether the results meet the original task requirements, whether actions stay within the user's authorization scope, and whether the records support tracing those actions and outcomes to the initiating request.

\section{Conclusion}
\label{sec:conclusion}

This survey examined how agent workflows organize task activities and how their design can be assessed against application requirements. Distinguishing agent execution, workflow orchestration, and runtime coordination helps identify the capabilities a workflow needs and the components an optimization method changes. Our comparison of 32 frameworks across 30 criteria found more complete documented support for workflow construction and deployment than for monitoring and evaluation. Framework selection should therefore match available capabilities to the application's needs for result checking, execution records, and operational control. The same requirements should guide optimization, with gains assessed for the complete task under stated conditions and weighed against both optimization investment and execution costs. Longer tasks and collaboration across agents and systems call for more reliable completion verification and recovery mechanisms, while preserving consistent state, authorization, and traceability.    


\bibliographystyle{ACM-Reference-Format}
\bibliography{citation}

@article{kapoor2025aiagents,
  author  = {Kapoor, Sayash and Stroebl, Benedikt and Siegel, Zachary S. and Nadgir, Nitya and Narayanan, Arvind},
  title   = {{AI} Agents That Matter},
  journal = {Transactions on Machine Learning Research},
  year    = {2025},
  issn    = {2835-8856},
}

@inproceedings{zhang2025agentprune,
  author        = {Zhang, Guibin and Yue, Yanwei and Li, Zhixun and Yun, Sukwon and Wan, Guancheng and Wang, Kun and Cheng, Dawei and Yu, Jeffrey and Chen, Tianlong},
  title     = {Cut the Crap: An Economical Communication Pipeline for {LLM}-based Multi-Agent Systems},
  booktitle = {International Conference on Learning Representations},
  pages     = {75389--75428},
  year      = {2025},
  volume        = {2025},
  publisher     = {International Conference on Learning Representations (ICLR)},
}

@inproceedings{prasad2024adapt,
  author    = {Prasad, Archiki and Koller, Alexander and Hartmann, Mareike and Clark, Peter and Sabharwal, Ashish and Bansal, Mohit and Khot, Tushar},
  title     = {{ADaPT}: As-Needed Decomposition and Planning with Language Models},
  booktitle     = {Findings of the {A}ssociation for {C}omputational {L}inguistics: {NAACL} 2024},
  pages     = {4226--4252},
  year      = {2024},
  publisher = {Association for Computational Linguistics},
  address       = {Mexico City, Mexico},
  doi           = {10.18653/v1/2024.findings-naacl.264},
  month         = jun,
}

@inproceedings{khattab2024dspy,
  author    = {Khattab, Omar and Singhvi, Arnav and Maheshwari, Paridhi and Zhang, Zhiyuan and Santhanam, Keshav and A, Sri Vardhamanan and Haq, Saiful and Sharma, Ashutosh and Joshi, Thomas and Moazam, Hanna and Miller, Heather and Zaharia, Matei and Potts, Christopher},
  title     = {{DSPy}: Compiling Declarative Language Model Calls into State-of-the-Art Pipelines},
  booktitle = {International Conference on Learning Representations},
  pages     = {54928--54958},
  year      = {2024},
  volume        = {2024},
  publisher     = {International Conference on Learning Representations (ICLR)},
}

@inproceedings{zhang2025aflow,
  author        = {Zhang, Jiayi and Xiang, Jinyu and Yu, Zhaoyang and Teng, Fengwei and Chen, XiongHui and Chen, Jiaqi and Zhuge, Mingchen and Cheng, Xin and Hong, Sirui and Wang, Jinlin and Zheng, Bingnan and Liu, Bang and Luo, Yuyu and Wu, Chenglin},
  title     = {{AFlow}: Automating Agentic Workflow Generation},
  booktitle = {International Conference on Learning Representations},
  pages     = {34040--34077},
  year      = {2025},
  volume        = {2025},
  publisher     = {International Conference on Learning Representations (ICLR)},
}

@inproceedings{zhang2025maas,
  author    = {Zhang, Guibin and Niu, Luyang and Fang, Junfeng and Wang, Kun and Bai, Lei and Wang, Xiang},
  title     = {Multi-agent Architecture Search via Agentic Supernet},
  booktitle = {Proceedings of the 42nd International Conference on Machine Learning},
  series    = {Proceedings of Machine Learning Research},
  volume    = {267},
  pages     = {75834--75852},
  year      = {2025},
  publisher = {PMLR}
}

@article{van2003workflow,
  title={Workflow patterns},
  author={van der Aalst, Wil M. P. and ter Hofstede, Arthur H. M. and Kiepuszewski, Bartek and Barros, Alistair P.},
  journal={Distributed and Parallel Databases},
  volume={14},
  number={1},
  pages={5--51},
  year={2003},
  publisher     = {Springer Science and Business Media LLC},
  doi           = {10.1023/a:1022883727209},
}

@misc{mei2025survey,
  title={A survey of context engineering for large language models},
  author={Mei, Lingrui and Yao, Jiayu and Ge, Yuyao and Wang, Yiwei and Bi, Baolong and Cai, Yujun and Liu, Jiazhi and Li, Mingyu and Li, Zhong-Zhi and Zhang, Duzhen and Zhou, Chenlin and Mao, Jiayi and Xia, Tianze and Guo, Jiafeng and Liu, Shenghua},
  year={2025},
  archiveprefix = {arXiv},
  url           = {https://arxiv.org/abs/2507.13334},
  eprint        = {2507.13334},
}

@techreport{hollingsworth1995workflow,
  title         = {The Workflow Reference Model},
  author        = {Hollingsworth, David},
  number        = {TC00-1003},
  year={1995},
  institution   = {Workflow Management Coalition},
  month         = jan,
  note          = {Issue 1.1},
  type          = {Specification},
}

@techreport{omg2013bpmn,
  title={{Business Process Model and Notation (BPMN), Version 2.0.2}},
  author={{Object Management Group}},
  institution={Object Management Group},
  type={{OMG} Specification},
  number={formal/2013-12-09},
  year={2013},
  month=dec
}

@article{van2013business,
  title={Business process management: a comprehensive survey},
  author        = {van der Aalst, Wil M. P.},
  journal       = {ISRN Software Engineering},
  volume={2013},
  number={1},
  pages         = {1--37},
  year={2013},
  publisher     = {Wiley},
  doi           = {10.1155/2013/507984},
}

@article{liew2016scientific,
  title={Scientific workflows: moving across paradigms},
  author        = {Liew, Chee Sun and Atkinson, Malcolm P. and Galea, Michelle and Ang, Tan Fong and Martin, Paul and van Hemert, Jano I.},
  journal={ACM Computing Surveys},
  volume={49},
  number={4},
  year          = {2017},
  publisher     = {Association for Computing Machinery (ACM)},
  articleno     = {66},
  doi           = {10.1145/3012429},
  numpages      = {39},
}

@article{atkinson2017scientific,
  title={Scientific workflows: Past, present and future},
  author={Atkinson, Malcolm and Gesing, Sandra and Montagnat, Johan and Taylor, Ian},
  journal={Future Generation Computer Systems},
  volume={75},
  pages={216--227},
  year={2017},
  publisher     = {Elsevier BV},
  doi           = {10.1016/j.future.2017.05.041},
}

@inproceedings{schick2023toolformer,
  title={Toolformer: Language models can teach themselves to use tools},
  author        = {Schick, Timo and Dwivedi-Yu, Jane and Dessi, Roberto and Raileanu, Roberta and Lomeli, Maria and Hambro, Eric and Zettlemoyer, Luke and Cancedda, Nicola and Scialom, Thomas},
  booktitle={Advances in Neural Information Processing Systems},
  volume={36},
  pages={68539--68551},
  year={2023},
  address       = {Red Hook, NY, USA},
  doi           = {10.52202/075280-2997},
  publisher     = {Curran Associates, Inc.},
}

@misc{karpas2022mrkl,
  title={MRKL Systems: A modular, neuro-symbolic architecture that combines large language models, external knowledge sources and discrete reasoning},
  author        = {Karpas, Ehud and Abend, Omri and Belinkov, Yonatan and Lenz, Barak and Lieber, Opher and Ratner, Nir and Shoham, Yoav and Bata, Hofit and Levine, Yoav and Leyton-Brown, Kevin and Muhlgay, Dor and Rozen, Noam and Schwartz, Erez and Shachaf, Gal and Shalev-Shwartz, Shai and Shashua, Amnon and Tenenholtz, Moshe},
  year={2022},
  archiveprefix = {arXiv},
  url           = {https://arxiv.org/abs/2205.00445},
  eprint        = {2205.00445},
}

@article{wang2024voyager,
  title={Voyager: An open-ended embodied agent with large language models},
  author={Wang, Guanzhi and Xie, Yuqi and Jiang, Yunfan and Mandlekar, Ajay and Xiao, Chaowei and Zhu, Yuke and Fan, Linxi and Anandkumar, Anima},
  journal={Transactions on Machine Learning Research},
  year={2024}
}

@inproceedings{hong2024metagpt,
  title={{MetaGPT}: Meta programming for a multi-agent collaborative framework},
  author        = {Hong, Sirui and Zhuge, Mingchen and Chen, Jonathan and Zheng, Xiawu and Cheng, Yuheng and Wang, Jinlin and Zhang, Ceyao and Wang, Zili and Yau, Steven and Lin, Zijuan and Zhou, Liyang and Ran, Chenyu and Xiao, Lingfeng and Wu, Chenglin and Schmidhuber, J{\"u}rgen},
  booktitle={International Conference on Learning Representations},
  pages={23247--23275},
  year={2024},
  volume        = {2024},
  publisher     = {International Conference on Learning Representations (ICLR)},
}

@inproceedings{wu2024autogen,
  title={{AutoGen}: Enabling next-gen {LLM} applications via multi-agent conversations},
  author        = {Wu, Qingyun and Bansal, Gagan and Zhang, Jieyu and Wu, Yiran and Li, Beibin and Zhu, Erkang and Jiang, Li and Zhang, Xiaoyun and Zhang, Shaokun and Liu, Jiale and Awadallah, Ahmed Hassan and White, Ryen W. and Burger, Doug and Wang, Chi},
  booktitle={First Conference on Language Modeling},
  year={2024},
  numpages      = {46},
}

@misc{ehtesham2025survey,
  title={A survey of agent interoperability protocols: Model context protocol ({MCP}), agent communication protocol ({ACP}), agent-to-agent protocol ({A2A}), and agent network protocol ({ANP})},
  author={Ehtesham, Abul and Singh, Aditi and Gupta, Gaurav Kumar and Kumar, Saket},
  year={2025},
  archiveprefix = {arXiv},
  url           = {https://arxiv.org/abs/2505.02279},
  eprint        = {2505.02279},
}

@misc{wang2025survey,
  title={A survey on {AgentOps}: Categorization, challenges, and future directions},
  author={Wang, Zexin and Li, Jingjing and Zhou, Quan and Si, Haotian and Liu, Yuanhao and Li, Jianhui and Xie, Gaogang and Sun, Fei and Pei, Dan and Pei, Changhua},
  year={2025},
  archiveprefix = {arXiv},
  url           = {https://arxiv.org/abs/2508.02121},
  eprint        = {2508.02121},
}

@article{wang2024survey,
  title={A survey on large language model based autonomous agents},
  author        = {Wang, Lei and Ma, Chen and Feng, Xueyang and Zhang, Zeyu and Yang, Hao and Zhang, Jingsen and Chen, Zhiyuan and Tang, Jiakai and Chen, Xu and Lin, Yankai and Zhao, Wayne Xin and Wei, Zhewei and Wen, Jirong},
  journal={Frontiers of Computer Science},
  volume={18},
  number={6},
  year={2024},
  publisher     = {Springer Science and Business Media LLC},
  articleno     = {186345},
  doi           = {10.1007/s11704-024-40231-1},
  numpages      = {26},
}

@article{xi2025rise,
  title={The rise and potential of large language model based agents: A survey},
  author        = {Xi, Zhiheng and Chen, Wenxiang and Guo, Xin and He, Wei and Ding, Yiwen and Hong, Boyang and Zhang, Ming and Wang, Junzhe and Jin, Senjie and Zhou, Enyu and Zheng, Rui and Fan, Xiaoran and Wang, Xiao and Xiong, Limao and Zhou, Yuhao and Wang, Weiran and Jiang, Changhao and Zou, Yicheng and Liu, Xiangyang and Yin, Zhangyue and Dou, Shihan and Weng, Rongxiang and Qin, Wenjuan and Zheng, Yongyan and Qiu, Xipeng and Huang, Xuanjing and Zhang, Qi and Gui, Tao},
  journal={Science China Information Sciences},
  volume={68},
  number={2},
  year={2025},
  publisher     = {Springer Science and Business Media LLC},
  articleno     = {121101},
  doi           = {10.1007/s11432-024-4222-0},
  numpages      = {44},
}

@inproceedings{guo2024large,
  title={Large language model based multi-agents: A survey of progress and challenges},
  author        = {Guo, Taicheng and Chen, Xiuying and Wang, Yaqi and Chang, Ruidi and Pei, Shichao and Chawla, Nitesh V. and Wiest, Olaf and Zhang, Xiangliang},
  booktitle={Proceedings of the Thirty-Third International Joint Conference on Artificial Intelligence},
  pages={8048--8057},
  year={2024},
  address       = {California},
  doi           = {10.24963/ijcai.2024/890},
  publisher     = {International Joint Conferences on Artificial Intelligence Organization},
}

@article{du2026survey,
  title={A survey on the optimization of large language model-based agents},
  author={Du, Shangheng and Zhao, Jiabao and Shi, Jinxin and Xie, Zhentao and Jiang, Xin and Bai, Yanhong and He, Liang},
  journal={ACM Computing Surveys},
  volume={58},
  number={9},
  year={2026},
  publisher     = {Association for Computing Machinery (ACM)},
  articleno     = {223},
  doi           = {10.1145/3789261},
  numpages      = {37},
}

@misc{dong2024agentops,
  title={{AgentOps}: Enabling observability of {LLM} agents},
  author={Dong, Liming and Lu, Qinghua and Zhu, Liming},
  year={2024},
  archiveprefix = {arXiv},
  url           = {https://arxiv.org/abs/2411.05285},
  eprint        = {2411.05285},
  primaryclass  = {cs.AI},
}

@article{deelman2015pegasus,
  title={{Pegasus}, a Workflow Management System for Science Automation},
  author        = {Deelman, Ewa and Vahi, Karan and Juve, Gideon and Rynge, Mats and Callaghan, Scott and Maechling, Philip J. and Mayani, Rajiv and Chen, Weiwei and Ferreira da Silva, Rafael and Livny, Miron and Wenger, Kent},
  journal={Future Generation Computer Systems},
  volume={46},
  pages={17--35},
  year={2015},
  doi           = {10.1016/j.future.2014.10.008},
  publisher     = {Elsevier BV},
}

@book{nygard2007release,
  title={Release It!: Design and Deploy Production-Ready Software},
  author={Nygard, Michael T.},
  publisher={Pragmatic Bookshelf},
  isbn={978-0-9787-3921-8},
  year={2007},
  address       = {Raleigh, NC, USA},
}

@inproceedings{yao2023tree,
  title={Tree of thoughts: Deliberate problem solving with large language models},
  author={Yao, Shunyu and Yu, Dian and Zhao, Jeffrey and Shafran, Izhak and Griffiths, Tom and Cao, Yuan and Narasimhan, Karthik},
  booktitle={Advances in Neural Information Processing Systems},
  volume={36},
  pages={11809--11822},
  year={2023},
  address       = {Red Hook, NY, USA},
  doi           = {10.52202/075280-0517},
  publisher     = {Curran Associates, Inc.},
}

@article{botha2001separation,
  title={Separation of duties for access control enforcement in workflow environments},
  author={Botha, Reinhardt A. and Eloff, Jan H. P.},
  journal={IBM Systems Journal},
  volume={40},
  number={3},
  pages={666--682},
  year={2001},
  publisher={IBM},
  doi           = {10.1147/sj.403.0666},
}

@inproceedings{ahn2000injecting,
  title={Injecting {RBAC} to secure a web-based workflow system},
  author={Ahn, Gail-Joon and Sandhu, Ravi and Kang, Myong and Park, Joon},
  booktitle={Proceedings of the Fifth ACM Workshop on Role-Based Access Control},
  pages={1--10},
  year={2000},
  address       = {New York, NY, USA},
  doi           = {10.1145/344287.344295},
  publisher     = {ACM},
}

@article{bertino1999specification,
  title={The specification and enforcement of authorization constraints in workflow management systems},
  author={Bertino, Elisa and Ferrari, Elena and Atluri, Vijay},
  journal={ACM Transactions on Information and System Security},
  volume={2},
  number={1},
  pages={65--104},
  year={1999},
  publisher     = {Association for Computing Machinery (ACM)},
  doi           = {10.1145/300830.300837},
}

@inproceedings{liu2024agentbench,
  title={{AgentBench}: Evaluating {LLMs} as agents},
  author        = {Liu, Xiao and Yu, Hao and Zhang, Hanchen and Xu, Yifan and Lei, Xuanyu and Lai, Hanyu and Gu, Yu and Ding, Hangliang and Men, Kaiwen and Yang, Kejuan and Zhang, Shudan and Deng, Xiang and Zeng, Aohan and Du, Zhengxiao and Zhang, Chenhui and Shen, Sheng and Zhang, Tianjun and Su, Yu and Sun, Huan and Huang, Minlie and Dong, Yuxiao and Tang, Jie},
  booktitle={International Conference on Learning Representations},
  pages={52989--53046},
  year={2024},
  volume        = {2024},
  publisher     = {International Conference on Learning Representations (ICLR)},
}

@inproceedings{zhou2024webarena,
  title={{WebArena}: A realistic web environment for building autonomous agents},
  author        = {Zhou, Shuyan and Xu, Frank F and Zhu, Hao and Zhou, Xuhui and Lo, Robert and Sridhar, Abishek and Cheng, Xianyi and Ou, Tianyue and Bisk, Yonatan and Fried, Daniel and Alon, Uri and Neubig, Graham},
  booktitle={International Conference on Learning Representations},
  pages={15585--15606},
  year={2024},
  volume        = {2024},
  publisher     = {International Conference on Learning Representations (ICLR)},
}

@inproceedings{debenedetti2024agentdojo,
  title={{AgentDojo}: A dynamic environment to evaluate prompt injection attacks and defenses for {LLM} agents},
  author={Debenedetti, Edoardo and Zhang, Jie and Balunovic, Mislav and Beurer-Kellner, Luca and Fischer, Marc and Tram{\`e}r, Florian},
  booktitle={Advances in Neural Information Processing Systems},
  volume={37},
  pages={82895--82920},
  year={2024},
  address       = {Red Hook, NY, USA},
  doi           = {10.52202/079017-2636},
  publisher     = {Curran Associates, Inc.},
}

@inproceedings{lu2025toolsandbox,
  title={{ToolSandbox}: A Stateful, Conversational, Interactive Evaluation Benchmark for {LLM} Tool Use Capabilities},
  author={Lu, Jiarui and Holleis, Thomas and Zhang, Yizhe and Aumayer, Bernhard and Nan, Feng and Bai, Haoping and Ma, Shuang and Ma, Shen and Li, Mengyu and Yin, Guoli and Wang, Zirui and Pang, Ruoming},
  booktitle={Findings of the Association for Computational Linguistics: NAACL 2025},
  pages={1160--1183},
  year={2025},
  month={apr},
  publisher={Association for Computational Linguistics},
  address       = {Albuquerque, New Mexico},
  doi           = {10.18653/v1/2025.findings-naacl.65},
}

@inproceedings{wang2025openhands,
  title={{OpenHands}: An open platform for {AI} software developers as generalist agents},
  author        = {Wang, Xingyao and Li, Boxuan and Song, Yufan and Xu, Frank F and Tang, Xiangru and Zhuge, Mingchen and Pan, Jiayi and Song, Yueqi and Li, Bowen and Singh, Jaskirat and Tran, Hoang and Li, Fuqiang and Ma, Ren and Zheng, Mingzhang and Qian, Bill and Shao, Daniel and Muennighoff, Niklas and Zhang, Yizhe and Hui, Binyuan and Lin, Junyang and Brennan, Robert and Peng, Hao and Ji, Heng and Neubig, Graham},
  booktitle={International Conference on Learning Representations},
  pages={65882--65919},
  year={2025},
  volume        = {2025},
  publisher     = {International Conference on Learning Representations (ICLR)},
}

@inproceedings{ruan2024identifying,
  title={Identifying the Risks of LM Agents with an LM-Emulated Sandbox},
  author={Ruan, Yangjun and Dong, Honghua and Wang, Andrew and Pitis, Silviu and Zhou, Yongchao and Ba, Jimmy and Dubois, Yann and Maddison, Chris and Hashimoto, Tatsunori},
  booktitle={International Conference on Learning Representations},
  pages={27031--27098},
  year={2024},
  volume        = {2024},
  publisher     = {International Conference on Learning Representations (ICLR)},
}

@article{liu2024lost,
  title={Lost in the middle: How language models use long contexts},
  author        = {Liu, Nelson F. and Lin, Kevin and Hewitt, John and Paranjape, Ashwin and Bevilacqua, Michele and Petroni, Fabio and Liang, Percy},
  journal={Transactions of the Association for Computational Linguistics},
  volume={12},
  pages={157--173},
  year={2024},
  publisher={MIT Press},
  doi           = {10.1162/tacl_a_00638},
}

@incollection{poola2017taxonomy,
  title={A taxonomy and survey of fault-tolerant workflow management systems in cloud and distributed computing environments},
  author={Poola, Deepak and Salehi, Mohsen Amini and Ramamohanarao, Kotagiri and Buyya, Rajkumar},
  pages={285--320},
  year={2017},
  publisher={Elsevier},
  booktitle     = {Software Architecture for Big Data and the Cloud},
  doi           = {10.1016/b978-0-12-805467-3.00015-6},
  address       = {Cambridge, MA, USA},
}

@article{wolstencroft2013taverna,
  title={The Taverna workflow suite: designing and executing workflows of Web Services on the desktop, web or in the cloud},
  author        = {Wolstencroft, Katherine and Haines, Robert and Fellows, Donal and Williams, Alan and Withers, David and Owen, Stuart and Soiland-Reyes, Stian and Dunlop, Ian and Nenadic, Aleksandra and Fisher, Paul and Bhagat, Jiten and Belhajjame, Khalid and Bacall, Finn and Hardisty, Alex and Nieva de la Hidalga, Abraham and Balcazar Vargas, Maria P. and Sufi, Shoaib and Goble, Carole},
  journal       = {Nucleic Acids Research},
  volume={41},
  number={W1},
  pages={W557--W561},
  year={2013},
  publisher     = {Oxford University Press (OUP)},
  doi           = {10.1093/nar/gkt328},
}

@inproceedings{qian2024chatdev,
  title={{ChatDev}: Communicative agents for software development},
  author        = {Qian, Chen and Liu, Wei and Liu, Hongzhang and Chen, Nuo and Dang, Yufan and Li, Jiahao and Yang, Cheng and Chen, Weize and Su, Yusheng and Cong, Xin and Xu, Juyuan and Li, Dahai and Liu, Zhiyuan and Sun, Maosong},
  booktitle={Proceedings of the 62nd Annual Meeting of the Association for Computational Linguistics (Volume 1: Long Papers)},
  pages={15174--15186},
  year={2024},
  address       = {Bangkok, Thailand},
  doi           = {10.18653/v1/2024.acl-long.810},
  publisher     = {Association for Computational Linguistics},
}

@inproceedings{ong2025routellm,
  title={{RouteLLM}: Learning to route {LLMs} from preference data},
  author={Ong, Isaac and Almahairi, Amjad and Wu, Vincent and Chiang, Wei-Lin and Wu, Tianhao and Gonzalez, Joseph E and Kadous, M Waleed and Stoica, Ion},
  booktitle={International Conference on Learning Representations},
  pages={34433--34448},
  year={2025},
  volume        = {2025},
  publisher     = {International Conference on Learning Representations (ICLR)},
}

@inproceedings{shinn2023reflexion,
  title={Reflexion: Language Agents with Verbal Reinforcement Learning},
  author        = {Shinn, Noah and Cassano, Federico and Gopinath, Ashwin and Narasimhan, Karthik and Yao, Shunyu},
  booktitle={Advances in Neural Information Processing Systems},
  volume={36},
  pages={8634--8652},
  year={2023},
  publisher={Curran Associates, Inc.},
  address       = {Red Hook, NY, USA},
  doi           = {10.52202/075280-0377},
}

@inproceedings{NEURIPS2025_b1041e52,
 author = {Cemri, Mert and Pan, Melissa Z and Yang, Shuyi and Agrawal, Lakshya A and Chopra, Bhavya and Tiwari, Rishabh and Keutzer, Kurt and Parameswaran, Aditya and Klein, Dan and Ramchandran, Kannan and Zaharia, Matei A and Gonzalez, Joseph and Stoica, Ion},
 booktitle = {Advances in Neural Information Processing Systems},
 publisher = {Curran Associates, Inc.},
 title = {Why do multi-agent {LLM} systems fail?},
 volume = {38},
 year = {2025},
  address       = {Red Hook, NY, USA},
  doi           = {10.52202/085713-4082},
  pages         = {135676--135729},
}

@inproceedings{yue2025masrouter,
  title={{MasRouter}: Learning to route {LLMs} for multi-agent systems},
  author={Yue, Yanwei and Zhang, Guibin and Liu, Boyang and Wan, Guancheng and Wang, Kun and Cheng, Dawei and Qi, Yiyan},
  booktitle     = {Proceedings of the 63rd Annual Meeting of the {A}ssociation for {C}omputational {L}inguistics (Volume 1: Long Papers)},
  pages={15549--15572},
  year={2025},
  publisher={Association for Computational Linguistics},
  address       = {Vienna, Austria},
  doi           = {10.18653/v1/2025.acl-long.757},
  month         = jul,
}

@article{bellifemine2001developing,
  title={Developing multi-agent systems with a {FIPA}-compliant agent framework},
  author={Bellifemine, Fabio and Poggi, Agostino and Rimassa, Giovanni},
  journal={Software: Practice and Experience},
  volume={31},
  number={2},
  pages={103--128},
  year={2001},
  publisher     = {Wiley},
  doi           = {10.1002/1097-024x(200102)31:2<103::aid-spe358>3.0.co;2-o},
}

@article{Boiko2023,
  author        = {Boiko, Daniil A. and MacKnight, Robert and Kline, Ben and Gomes, Gabe},
  title   = {Autonomous Chemical Research with Large Language Models},
  journal = {Nature},
  volume  = {624},
  pages   = {570--578},
  year    = {2023},
  doi           = {10.1038/s41586-023-06792-0},
  number        = {7992},
  publisher     = {Springer Science and Business Media LLC},
}

@article{Gottweis2026,
  author        = {Gottweis, Juraj and Weng, Wei-Hung and Daryin, Alexander and Tu, Tao and Sirkovic, Petar and Myaskovsky, Artiom and Glowaty, Grzegorz and Weissenberger, Felix and Orlandi, Alessio and Popovici, Dan and Palepu, Anil and Rong, Keran and Tanno, Ryutaro and Saab, Khaled and Zhang, Fan and Blum, Jacob and Carroll, Andrew and Kulkarni, Kavita and Toma{\v s}ev, Nenad and Zverinski, Dina and Rendulic, Ivor and Vedadi, Elahe and Hasler, Florian and Rimanic, Luka and Boia, Marina and Budiselic, Ivan and Feinstein, Ben and Bellaiche, Mathias and Sheffer, Tom and Freyberg, Jan and Ratcliff, Jeremy and Bertolli, Ottavia and Chou, Katherine and Hassidim, Avinatan and Gokturk, Burak and Vahdat, Amin and Guan, Yuan and Dhillon, Vikram and Vaishnav, Eeshit Dhaval and Lee, Byron and Costa, Tiago R. D. and Penad{\'e}s, Jos{\'e} R. and Peltz, Gary and Matias, Yossi and Manyika, James and Hassabis, Demis and Xu, Yunhan and Kohli, Pushmeet and Pawlosky, Annalisa and Karthikesalingam, Alan and Natarajan, Vivek},
  title   = {Accelerating Scientific Discovery with Co-Scientist},
  journal = {Nature},
  volume  = {655},
  pages   = {487--496},
  year    = {2026},
  doi           = {10.1038/s41586-026-10644-y},
  number        = {8122},
  publisher     = {Springer Science and Business Media LLC},
}

@inproceedings{yao2023react,
  title     = {{ReAct}: Synergizing Reasoning and Acting in Language Models},
  author    = {Yao, Shunyu and Zhao, Jeffrey and Yu, Dian and Du, Nan and Shafran, Izhak and Narasimhan, Karthik and Cao, Yuan},
  booktitle = {International Conference on Learning Representations},
  year      = {2023},
  numpages      = {33},
  publisher     = {International Conference on Learning Representations (ICLR)},
}

@inproceedings{jimenez2024swebenchlanguagemodelsresolve,
  author        = {Jimenez, Carlos E and Yang, John and Wettig, Alexander and Yao, Shunyu and Pei, Kexin and Press, Ofir and Narasimhan, Karthik},
  title     = {{SWE}-bench: Can Language Models Resolve Real-World {GitHub} Issues?},
  booktitle = {International Conference on Learning Representations},
  year      = {2024},
  pages         = {54107--54157},
  volume        = {2024},
  publisher     = {International Conference on Learning Representations (ICLR)},
}

@inproceedings{yang2024swe,
  title={{SWE}-agent: Agent-computer interfaces enable automated software engineering},
  author        = {Yang, John and Jimenez, Carlos and Wettig, Alexander and Lieret, Kilian and Yao, Shunyu and Narasimhan, Karthik and Press, Ofir},
  booktitle={Advances in Neural Information Processing Systems},
  volume={37},
  pages={50528--50652},
  year={2024},
  address       = {Red Hook, NY, USA},
  doi           = {10.52202/079017-1601},
  publisher     = {Curran Associates, Inc.},
}

@misc{nakano2022webgptbrowserassistedquestionansweringhuman,
      title={{WebGPT}: Browser-assisted question-answering with human feedback}, 
  author        = {Nakano, Reiichiro and Hilton, Jacob and Balaji, Suchir and Wu, Jeff and Ouyang, Long and Kim, Christina and Hesse, Christopher and Jain, Shantanu and Kosaraju, Vineet and Saunders, William and Jiang, Xu and Cobbe, Karl and Eloundou, Tyna and Krueger, Gretchen and Button, Kevin and Knight, Matthew and Chess, Benjamin and Schulman, John},
      year={2021}, 
  archiveprefix = {arXiv},
  url           = {https://arxiv.org/abs/2112.09332},
  eprint        = {2112.09332},
}

@misc{qiao2024taskweavercodefirstagentframework,
      title={{TaskWeaver}: A Code-First Agent Framework},
  author        = {Qiao, Bo and Li, Liqun and Zhang, Xu and He, Shilin and Kang, Yu and Zhang, Chaoyun and Yang, Fangkai and Dong, Hang and Zhang, Jue and Wang, Lu and Ma, Minghua and Zhao, Pu and Qin, Si and Qin, Xiaoting and Du, Chao and Xu, Yong and Lin, Qingwei and Rajmohan, Saravan and Zhang, Dongmei},
  year          = {2023},
  archiveprefix = {arXiv},
  url           = {https://arxiv.org/abs/2311.17541},
  eprint        = {2311.17541},
}

@inproceedings{hong2025datainterpreterllmagent,
  author        = {Hong, Sirui and Lin, Yizhang and Liu, Bang and Liu, Bangbang and Wu, Binhao and Zhang, Ceyao and Li, Danyang and Chen, Jiaqi and Zhang, Jiayi and Wang, Jinlin and Zhang, Li and Zhang, Lingyao and Yang, Min and Zhuge, Mingchen and Guo, Taicheng and Zhou, Tuo and Tao, Wei and Tang, Robert and Lu, Xiangtao and Zheng, Xiawu and Liang, Xinbing and Fei, Yaying and Cheng, Yuheng and Ni, Yongxin and Gou, Zhibin and Xu, Zongze and Luo, Yuyu and Wu, Chenglin},
  title     = {Data Interpreter: An {LLM} agent for data science},
  booktitle     = {Findings of the {A}ssociation for {C}omputational {L}inguistics: {ACL} 2025},
  pages     = {19796--19821},
  year      = {2025},
  address       = {Vienna, Austria},
  doi           = {10.18653/v1/2025.findings-acl.1016},
  month         = jul,
  publisher     = {Association for Computational Linguistics},
}

@inproceedings{chen2024agentverse,
  title={{AgentVerse}: Facilitating multi-agent collaboration and exploring emergent behaviors},
  author={Chen, Weize and Su, Yusheng and Zuo, Jingwei and Yang, Cheng and Yuan, Chenfei and Chan, Chi-Min and Yu, Heyang and Lu, Yaxi and Hung, Yi-Hsin and Qian, Chen and Qin, Yujia and Cong, Xin and Xie, Ruobing and Liu, Zhiyuan and Sun, Maosong and Zhou, Jie},
  booktitle={International Conference on Learning Representations},
  pages={20094--20136},
  year={2024},
  volume        = {2024},
  publisher     = {International Conference on Learning Representations (ICLR)},
}

@article{Lu2026,
  author        = {Lu, Chris and Lu, Cong and Lange, Robert Tjarko and Yamada, Yutaro and Hu, Shengran and Foerster, Jakob and Ha, David and Clune, Jeff},
  title   = {Towards end-to-end automation of {AI} research},
  journal = {Nature},
  volume  = {651},
  pages   = {914--919},
  year    = {2026},
  doi           = {10.1038/s41586-026-10265-5},
  number        = {8107},
  publisher     = {Springer Science and Business Media LLC},
}

@misc{anthropic2024building,
  author  = {{Anthropic}},
  title   = {Building effective agents},
  year    = {2024},
  date    = {2024-12-19},
  url     = {https://www.anthropic.com/engineering/building-effective-agents},
  lastaccessed  = {May 31, 2026},
}

@misc{openai2025newtoolsagents,
  author  = {{OpenAI}},
  title   = {New tools for building agents},
  year    = {2025},
  date    = {2025-03-11},
  url     = {https://openai.com/index/new-tools-for-building-agents/},
  lastaccessed  = {May 31, 2026},
}

@misc{adimulam2026orchestration,
  title={The Orchestration of Multi-Agent Systems: Architectures, Protocols, and Enterprise Adoption},
  author={Adimulam, Apoorva and Gupta, Rajesh and Kumar, Sumit},
  year={2026},
  archiveprefix = {arXiv},
  url           = {https://arxiv.org/abs/2601.13671},
  eprint        = {2601.13671},
}

@misc{mcp2025specification,
  author  = {{Model Context Protocol}},
  title   = {Specification (2025-11-25)},
  year    = {2025},
  date    = {2025-11-25},
  url     = {https://modelcontextprotocol.io/specification/2025-11-25},
  lastaccessed  = {May 31, 2026},
}

@misc{openai2026agentssdk,
  author  = {{OpenAI}},
  title   = {{OpenAI Agents SDK}},
  year    = {2026},
  url     = {https://openai.github.io/openai-agents-python/},
  note          = {Official documentation},
  lastaccessed  = {May 31, 2026},
}

@misc{surapaneni2025a2a,
  author  = {Surapaneni, Rao and Jha, Miku and Vakoc, Michael and Segal, Todd},
  title   = {Announcing the {Agent2Agent} protocol ({A2A})},
  year    = {2025},
  date    = {2025-04-09},
  url     = {https://developers.googleblog.com/en/a2a-a-new-era-of-agent-interoperability/},
  note          = {Google Developers Blog},
  lastaccessed  = {May 31, 2026},
}

@misc{linuxfoundation2026a2a,
  author  = {{The Linux Foundation}},
  title   = {{Agent2Agent} ({A2A}) protocol},
  year    = {2026},
  url     = {https://a2a-protocol.org/latest/},
  note          = {Official documentation},
  lastaccessed  = {May 31, 2026},
}

@inproceedings{lewis2020retrieval,
  title={Retrieval-augmented generation for knowledge-intensive {NLP} tasks},
  author        = {Lewis, Patrick and Perez, Ethan and Piktus, Aleksandra and Petroni, Fabio and Karpukhin, Vladimir and Goyal, Naman and Küttler, Heinrich and Lewis, Mike and Yih, Wen-tau and Rocktäschel, Tim and Riedel, Sebastian and Kiela, Douwe},
  booktitle={Advances in Neural Information Processing Systems},
  volume={33},
  pages={9459--9474},
  year={2020},
  address       = {Red Hook, NY, USA},
  publisher     = {Curran Associates, Inc.},
}

@article{chen2024tmlr-frugalgpt,
  title     = {{Frugal{GPT}: How to Use Large Language Models While Reducing Cost and Improving Performance}},
  author    = {Chen, Lingjiao and Zaharia, Matei and Zou, James},
  journal   = {Transactions on Machine Learning Research},
  year      = {2024},
  numpages      = {14},
}

@inproceedings{jeong2024adaptive,
  title={{Adaptive-RAG}: Learning to adapt retrieval-augmented large language models through question complexity},
  author        = {Jeong, Soyeong and Baek, Jinheon and Cho, Sukmin and Hwang, Sung Ju and Park, Jong},
  booktitle={Proceedings of the 2024 Conference of the North American Chapter of the Association for Computational Linguistics: Human Language Technologies (Volume 1: Long Papers)},
  pages={7036--7050},
  year={2024},
  address       = {Mexico City, Mexico},
  doi           = {10.18653/v1/2024.naacl-long.389},
  publisher     = {Association for Computational Linguistics},
}

@inproceedings{shen2023hugginggpt,
  title={{HuggingGPT}: Solving {AI} tasks with {ChatGPT} and its friends in {Hugging Face}},
  author={Shen, Yongliang and Song, Kaitao and Tan, Xu and Li, Dongsheng and Lu, Weiming and Zhuang, Yueting},
  booktitle={Advances in Neural Information Processing Systems},
  volume={36},
  pages={38154--38180},
  year={2023},
  address       = {Red Hook, NY, USA},
  doi           = {10.52202/075280-1657},
  publisher     = {Curran Associates, Inc.},
}

@inproceedings{kim2024llm,
  title={An {LLM} compiler for parallel function calling},
  author        = {Kim, Sehoon and Moon, Suhong and Tabrizi, Ryan and Lee, Nicholas and Mahoney, Michael W. and Keutzer, Kurt and Gholami, Amir},
  booktitle={Proceedings of the 41st International Conference on Machine Learning},
  series={Proceedings of Machine Learning Research},
  volume={235},
  pages={24370--24391},
  year={2024},
  publisher={PMLR},
  month         = {21--27 Jul},
}

@inproceedings{li2023camel,
  title={{CAMEL}: Communicative agents for ``mind'' exploration of large language model society},
  author={Li, Guohao and Hammoud, Hasan and Itani, Hani and Khizbullin, Dmitrii and Ghanem, Bernard},
  booktitle={Advances in Neural Information Processing Systems},
  volume={36},
  pages={51991--52008},
  year={2023},
  address       = {Red Hook, NY, USA},
  doi           = {10.52202/075280-2264},
  publisher     = {Curran Associates, Inc.},
}

@inproceedings{wang2025mixture,
  title={Mixture-of-agents enhances large language model capabilities},
  author={Wang, Junlin and Wang, Jue and Athiwaratkun, Ben and Zhang, Ce and Zou, James Y},
  booktitle={International Conference on Learning Representations},
  pages={33944--33963},
  year={2025},
  volume        = {2025},
  publisher     = {International Conference on Learning Representations (ICLR)},
}

@inproceedings{du2024improving,
  title={Improving factuality and reasoning in language models through multiagent debate},
  author={Du, Yilun and Li, Shuang and Torralba, Antonio and Tenenbaum, Joshua B and Mordatch, Igor},
  booktitle={Proceedings of the 41st International Conference on Machine Learning},
  pages={11733--11763},
  year={2024},
  publisher     = {PMLR},
  volume        = {235},
  series        = {Proceedings of Machine Learning Research},
}

@inproceedings{madaan2023self,
  title={Self-refine: Iterative refinement with self-feedback},
  author={Madaan, Aman and Tandon, Niket and Gupta, Prakhar and Hallinan, Skyler and Gao, Luyu and Wiegreffe, Sarah and Alon, Uri and Dziri, Nouha and Prabhumoye, Shrimai and Yang, Yiming and Gupta, Shashank and Majumder, Bodhisattwa Prasad and Hermann, Katherine and Welleck, Sean and Yazdanbakhsh, Amir and Clark, Peter},
  booktitle={Advances in Neural Information Processing Systems},
  volume={36},
  pages={46534--46594},
  year={2023},
  publisher={Curran Associates, Inc.},
  address       = {Red Hook, NY, USA},
  doi           = {10.52202/075280-2019},
}

@inproceedings{chan2024chateval,
  title={{ChatEval}: Towards better {LLM}-based evaluators through multi-agent debate},
  author={Chan, Chi-Min and Chen, Weize and Su, Yusheng and Yu, Jianxuan and Xue, Wei and Zhang, Shanghang and Fu, Jie and Liu, Zhiyuan},
  booktitle={International Conference on Learning Representations},
  pages={9079--9093},
  year={2024},
  volume        = {2024},
  publisher     = {International Conference on Learning Representations (ICLR)},
}

@misc{openai_agents_orchestration,
  author       = {{OpenAI}},
  title        = {Agent Orchestration},
  howpublished  = {OpenAI Agents SDK documentation},
  url          = {https://openai.github.io/openai-agents-python/multi_agent/},
  lastaccessed  = {May 31, 2026},
  year          = {n.d.},
}

@misc{openai_agents_handoffs,
  author       = {{OpenAI}},
  title        = {Handoffs},
  howpublished  = {OpenAI Agents SDK documentation},
  url          = {https://openai.github.io/openai-agents-python/handoffs/},
  lastaccessed  = {May 31, 2026},
  year          = {n.d.},
}

@misc{openai_agents_guardrails,
  author       = {{OpenAI}},
  title        = {Guardrails},
  howpublished  = {OpenAI Agents SDK documentation},
  url          = {https://openai.github.io/openai-agents-python/guardrails/},
  lastaccessed  = {May 31, 2026},
  year          = {n.d.},
}

@misc{openai_agents_sessions,
  author       = {{OpenAI}},
  title        = {Sessions},
  howpublished  = {OpenAI Agents SDK documentation},
  url          = {https://openai.github.io/openai-agents-python/sessions/},
  lastaccessed  = {May 31, 2026},
  year          = {n.d.},
}

@misc{openai_agents_tracing,
  author       = {{OpenAI}},
  title        = {Tracing},
  howpublished  = {OpenAI Agents SDK documentation},
  url          = {https://openai.github.io/openai-agents-python/tracing/},
  lastaccessed  = {May 31, 2026},
  year          = {n.d.},
}

@inproceedings{patil2024gorillalargelanguagemodel,
  title={Gorilla: Large language model connected with massive {APIs}},
  author        = {Patil, Shishir G. and Zhang, Tianjun and Wang, Xin and Gonzalez, Joseph E.},
  booktitle={Advances in Neural Information Processing Systems},
  volume={37},
  pages={126544--126565},
  year={2024},
  address       = {Red Hook, NY, USA},
  doi           = {10.52202/079017-4020},
  publisher     = {Curran Associates, Inc.},
}

@inproceedings{qin2024toolllmfacilitatinglargelanguage,
  title={{ToolLLM}: Facilitating large language models to master 16000+ real-world {APIs}},
  author        = {Qin, Yujia and Liang, Shihao and Ye, Yining and Zhu, Kunlun and Yan, Lan and Lu, Yaxi and Lin, Yankai and Cong, Xin and Tang, Xiangru and Qian, Bill and Zhao, Sihan and Hong, Lauren and Tian, Runchu and Xie, Ruobing and Zhou, Jie and Gerstein, Mark and Li, Dahai and Liu, Zhiyuan and Sun, Maosong},
  booktitle={International Conference on Learning Representations},
  year={2024},
  pages         = {9695--9717},
  volume        = {2024},
  publisher     = {International Conference on Learning Representations (ICLR)},
}

@misc{gao2024retrievalaugmentedgenerationlargelanguage,
      title={Retrieval-Augmented Generation for Large Language Models: A Survey}, 
  author        = {Gao, Yunfan and Xiong, Yun and Gao, Xinyu and Jia, Kangxiang and Pan, Jinliu and Bi, Yuxi and Dai, Yi and Sun, Jiawei and Wang, Meng and Wang, Haofen},
      year={2024}, 
  archiveprefix = {arXiv},
  url           = {https://arxiv.org/abs/2312.10997},
  eprint        = {2312.10997},
}

@inproceedings{ma2024agentboardanalyticalevaluationboard,
  title     = {{AgentBoard}: An Analytical Evaluation Board of Multi-turn {LLM} Agents},
  author    = {Ma, Chang and Zhang, Junlei and Zhu, Zhihao and Yang, Cheng and Yang, Yujiu and Jin, Yaohui and Lan, Zhenzhong and Kong, Lingpeng and He, Junxian},
  booktitle = {Advances in Neural Information Processing Systems},
  volume    = {37},
  pages={74325--74362},
  year      = {2024},
  address       = {Red Hook, NY, USA},
  doi           = {10.52202/079017-2365},
  publisher     = {Curran Associates, Inc.},
}

@inproceedings{liu2023gevalnlgevaluationusing,
  title={{G-Eval}: {NLG} evaluation using {GPT-4} with better human alignment},
  author={Liu, Yang and Iter, Dan and Xu, Yichong and Wang, Shuohang and Xu, Ruochen and Zhu, Chenguang},
  booktitle={Proceedings of the 2023 Conference on Empirical Methods in Natural Language Processing},
  pages={2511--2522},
  year={2023},
  address       = {Singapore},
  doi           = {10.18653/v1/2023.emnlp-main.153},
  publisher     = {Association for Computational Linguistics},
}

@inproceedings{zhuge2025agentasajudgeevaluateagentsagents,
      title={Agent-as-a-Judge: Evaluate Agents with Agents}, 
  author        = {Zhuge, Mingchen and Zhao, Changsheng and Ashley, Dylan R. and Wang, Wenyi and Khizbullin, Dmitrii and Xiong, Yunyang and Liu, Zechun and Chang, Ernie and Krishnamoorthi, Raghuraman and Tian, Yuandong and Shi, Yangyang and Chandra, Vikas and Schmidhuber, J{\"u}rgen},
      booktitle={Proceedings of the 42nd International Conference on Machine Learning},
      series={Proceedings of Machine Learning Research},
      volume={267},
      pages={80569--80611},
      year={2025},
      publisher={PMLR},
  month         = {13--19 Jul},
}

@misc{wang2026agentspex,
  title={{AgentSPEX}: An Agent SPecification and EXecution Language},
  author={Wang, Pengcheng and Huang, Jerry and Yao, Jiarui and Pan, Rui and Niu, Peizhi and Liu, Yaowenqi and Wang, Ruida and Lu, Renhao and Guo, Yuwei and Zhang, Tong},
  year={2026},
  archiveprefix = {arXiv},
  url           = {https://arxiv.org/abs/2604.13346},
  eprint        = {2604.13346},
}

@misc{zeng2025adl,
  title={ADL: A Declarative Language for Agent-Based Chatbots},
  author={Zeng, Sirui and Yan, Xifeng},
  year={2025},
  archiveprefix = {arXiv},
  url           = {https://arxiv.org/abs/2504.14787},
  eprint        = {2504.14787},
}

@misc{google_adk_github2026,
  author       = {{Google}},
  title        = {{Agent Development Kit (ADK)}},
  year         = {2026},
  url          = {https://github.com/google/adk-python},
  note          = {GitHub repository},
  lastaccessed  = {June 18, 2026},
}

@misc{semantic_kernel_github2026,
  author       = {{Microsoft}},
  title        = {{Semantic Kernel}},
  year         = {2026},
  url          = {https://github.com/microsoft/semantic-kernel},
  note          = {GitHub repository},
  lastaccessed  = {June 18, 2026},
}

@misc{microsoft_agent_framework_docs2026,
  author       = {{Microsoft}},
  title        = {{Microsoft Agent Framework Documentation}},
  year         = {2026},
  url          = {https://learn.microsoft.com/en-us/agent-framework/},
  note          = {Official documentation},
  lastaccessed  = {June 18, 2026},
}

@misc{deerflow_github2026,
  author        = {{ByteDance}},
  title        = {{DeerFlow}},
  year         = {2026},
  url           = {https://github.com/bytedance/deer-flow},
  note          = {GitHub repository},
  lastaccessed  = {June 18, 2026},
}

@misc{langchain_github2026,
  author       = {{LangChain AI}},
  title        = {{LangChain}},
  year         = {2026},
  url          = {https://github.com/langchain-ai/langchain},
  note          = {GitHub repository},
  lastaccessed  = {June 18, 2026},
}

@misc{langgraph_github2026,
  author       = {{LangChain AI}},
  title        = {{LangGraph}},
  year         = {2026},
  url          = {https://github.com/langchain-ai/langgraph},
  note          = {GitHub repository},
  lastaccessed  = {June 18, 2026},
}

@misc{agno_github2026,
  author       = {{Agno}},
  title        = {{Agno}},
  year         = {2026},
  url          = {https://github.com/agno-agi/agno},
  note          = {GitHub repository},
  lastaccessed  = {June 18, 2026},
}

@misc{llamaindex_github2026,
  author       = {{LlamaIndex}},
  title        = {{LlamaIndex}},
  year         = {2026},
  url          = {https://github.com/run-llama/llama_index},
  note          = {GitHub repository},
  lastaccessed  = {June 18, 2026},
}

@misc{crewai_github2026,
  author       = {{CrewAI Inc.}},
  title        = {{CrewAI}},
  year         = {2026},
  url          = {https://github.com/crewAIInc/crewAI},
  note          = {GitHub repository},
  lastaccessed  = {June 18, 2026},
}

@misc{nika_github2026,
  author       = {{Supernovae}},
  title        = {{Nika}},
  year         = {2026},
  url          = {https://github.com/supernovae-st/nika},
  note          = {GitHub repository},
  lastaccessed  = {June 18, 2026},
}

@misc{rasa_github2026,
  author       = {{RasaHQ}},
  title        = {{Rasa}},
  year         = {2026},
  url          = {https://github.com/RasaHQ/rasa},
  note          = {GitHub repository},
  lastaccessed  = {June 18, 2026},
}

@misc{docker_cagent_github2026,
  author       = {{Docker}},
  title        = {{Docker Agent}},
  year         = {2026},
  url          = {https://github.com/docker/docker-agent},
  note          = {GitHub repository},
  lastaccessed  = {June 18, 2026},
}

@misc{nemo_agent_toolkit_github2026,
  author       = {{NVIDIA}},
  title        = {{NeMo Agent Toolkit}},
  year         = {2026},
  url          = {https://github.com/NVIDIA/NeMo-Agent-Toolkit},
  note          = {GitHub repository},
  lastaccessed  = {June 18, 2026},
}

@misc{dify_github2026,
  author       = {{LangGenius}},
  title        = {{Dify}},
  year         = {2026},
  url          = {https://github.com/langgenius/dify},
  note          = {GitHub repository},
  lastaccessed  = {June 18, 2026},
}

@misc{langflow_github2026,
  author       = {{Langflow}},
  title        = {{Langflow}},
  year         = {2026},
  url          = {https://github.com/langflow-ai/langflow},
  note          = {GitHub repository},
  lastaccessed  = {June 18, 2026},
}

@misc{n8n_github2026,
  author       = {{n8n}},
  title        = {{n8n}},
  year         = {2026},
  url          = {https://github.com/n8n-io/n8n},
  note          = {GitHub repository},
  lastaccessed  = {June 18, 2026},
}

@inproceedings{dibia2024autogen,
  title={AutoGen Studio: A no-code developer tool for building and debugging multi-agent systems},
  author={Dibia, Victor and Chen, Jingya and Bansal, Gagan and Syed, Suff and Fourney, Adam and Zhu, Erkang and Wang, Chi and Amershi, Saleema},
  booktitle={Proceedings of the 2024 Conference on Empirical Methods in Natural Language Processing: System Demonstrations},
  pages={72--79},
  year={2024},
  address       = {Miami, Florida, USA},
  doi           = {10.18653/v1/2024.emnlp-demo.8},
  publisher     = {Association for Computational Linguistics},
}

@misc{openai_agent_builder_docs2026,
  author       = {{OpenAI}},
  title        = {{Agent Builder}},
  year         = {2026},
  url          = {https://developers.openai.com/api/docs/guides/agent-builder},
  note          = {Official documentation},
  lastaccessed  = {June 18, 2026},
}

@misc{microsoft_copilot_studio_docs2026,
  author       = {{Microsoft}},
  title        = {{Microsoft Copilot Studio Documentation}},
  year         = {2026},
  url          = {https://learn.microsoft.com/en-us/microsoft-copilot-studio/},
  note          = {Official documentation},
  lastaccessed  = {June 18, 2026},
}

@misc{relevance_ai_docs2026,
  author       = {{Relevance AI}},
  title        = {{Relevance AI Documentation}},
  year         = {2026},
  url          = {https://relevanceai.com/docs/get-started/introduction},
  note          = {Official documentation},
  lastaccessed  = {June 18, 2026},
}

@misc{openai_swarm_github2026,
  author       = {{OpenAI}},
  title        = {{Swarm}},
  year         = {2026},
  url          = {https://github.com/openai/swarm},
  note          = {GitHub repository},
  lastaccessed  = {June 18, 2026},
}

@misc{google_opal_docs2026,
  author       = {{Google}},
  title        = {{Opal}},
  year         = {2026},
  url          = {https://developers.google.com/opal},
  note          = {Official documentation},
  lastaccessed  = {June 18, 2026},
}

@misc{hermes_agent_github2026,
  author       = {{Nous Research}},
  title        = {{Hermes Agent}},
  year         = {2026},
  url          = {https://github.com/NousResearch/hermes-agent},
  note          = {GitHub repository},
  lastaccessed  = {June 18, 2026},
}

@misc{autogpt_github2026,
  author       = {{Significant Gravitas}},
  title        = {{AutoGPT}},
  year         = {2026},
  url          = {https://github.com/Significant-Gravitas/AutoGPT},
  note          = {GitHub repository},
  lastaccessed  = {June 18, 2026},
}

@misc{gpt_engineer_github2026,
  author        = {Osika, Anton},
  title        = {{gpt-engineer}},
  year         = {2026},
  url          = {https://github.com/AntonOsika/gpt-engineer},
  note          = {GitHub repository},
  lastaccessed  = {June 18, 2026},
}

@inproceedings{wang2025evoagentx,
  title={{EvoAgentX}: An automated framework for evolving agentic workflows},
  author={Wang, Yingxu and Liu, Siwei and Fang, Jinyuan and Meng, Zaiqiao},
  booktitle={Proceedings of the 2025 Conference on Empirical Methods in Natural Language Processing: System Demonstrations},
  pages={643--655},
  year={2025},
  address       = {Suzhou, China},
  doi           = {10.18653/v1/2025.emnlp-demos.47},
  publisher     = {Association for Computational Linguistics},
}

@misc{babyagi_github2026,
  author       = {{Yohei Nakajima}},
  title        = {{BabyAGI}},
  year         = {2026},
  url          = {https://github.com/yoheinakajima/babyagi},
  note          = {GitHub repository},
  lastaccessed  = {June 18, 2026},
}

@misc{langsmith_docs2026,
  author       = {{LangChain AI}},
  title        = {{LangSmith Documentation}},
  year         = {2026},
  url          = {https://docs.langchain.com/langsmith/home},
  note          = {Official documentation},
  lastaccessed  = {June 18, 2026},
}

@article{kreuzberger2023machine,
  title={Machine learning operations ({MLOps}): Overview, definition, and architecture},
  author={Kreuzberger, Dominik and K{\"u}hl, Niklas and Hirschl, Sebastian},
  journal       = {IEEE Access},
  volume={11},
  pages={31866--31879},
  year={2023},
  publisher     = {Institute of Electrical and Electronics Engineers (IEEE)},
  doi           = {10.1109/access.2023.3262138},
}

@article{zaharia2018accelerating,
  title={Accelerating the machine learning lifecycle with {MLflow}},
  author        = {Zaharia, Matei and Chen, Andrew and Davidson, Aaron and Ghodsi, Ali and Hong, Sue Ann and Konwinski, Andy and Murching, Siddharth and Nykodym, Tomas and Ogilvie, Paul and Parkhe, Mani and Xie, Fen and Zumar, Corey},
  journal={IEEE Data Eng. Bull.},
  volume={41},
  number={4},
  pages={39--45},
  year={2018}
}

@inproceedings{baylor2017tfx,
  title={{TFX}: A {TensorFlow}-based production-scale machine learning platform},
  author        = {Baylor, Denis and Breck, Eric and Cheng, Heng-Tze and Fiedel, Noah and Foo, Chuan Yu and Haque, Zakaria and Haykal, Salem and Ispir, Mustafa and Jain, Vihan and Koc, Levent and Koo, Chiu Yuen and Lew, Lukasz and Mewald, Clemens and Modi, Akshay Naresh and Polyzotis, Neoklis and Ramesh, Sukriti and Roy, Sudip and Whang, Steven Euijong and Wicke, Martin and Wilkiewicz, Jarek and Zhang, Xin and Zinkevich, Martin},
  booktitle={Proceedings of the 23rd ACM SIGKDD International Conference on Knowledge Discovery and Data Mining},
  pages={1387--1395},
  year={2017},
  address       = {New York, NY, USA},
  doi           = {10.1145/3097983.3098021},
  publisher     = {ACM},
}

@inproceedings{badertdinov2025swerebench,
  author        = {Badertdinov, Ibragim and Golubev, Alexander and Nekrashevich, Maksim and Shevtsov, Anton and Karasik, Simon and Andriushchenko, Andrei and Trofimova, Maria and Litvintseva, Daria and Yangel, Boris},
  title     = {{SWE}-rebench: An Automated Pipeline for Task Collection and Decontaminated Evaluation of Software Engineering Agents},
  booktitle = {Advances in Neural Information Processing Systems 38, Datasets and Benchmarks Track},
  pages={26420--26466},
  year      = {2025},
  address       = {Red Hook, NY, USA},
  doi           = {10.52202/085713-0788},
  publisher     = {Curran Associates, Inc.},
  volume        = {38},
}

@misc{bigeard2025financeagentbenchmark,
  author        = {Bigeard, Antoine and Nashold, Langston and Krishnan, Rayan and Wu, Shirley},
  title   = {Finance Agent Benchmark: Benchmarking {LLMs} on real-world financial research tasks},
  year    = {2025},
  archiveprefix = {arXiv},
  url           = {https://arxiv.org/abs/2508.00828},
  eprint        = {2508.00828},
}

@article{bran2024chemcrow,
  author        = {M. Bran, Andres and Cox, Sam and Schilter, Oliver and Baldassari, Carlo and White, Andrew D. and Schwaller, Philippe},
  title   = {Augmenting Large Language Models with Chemistry Tools},
  journal = {Nature Machine Intelligence},
  volume  = {6},
  pages   = {525--535},
  year    = {2024},
  doi           = {10.1038/s42256-024-00832-8},
  number        = {5},
  publisher     = {Springer Science and Business Media LLC},
}

@inproceedings{cao2024spider2v,
  author        = {Cao, Ruisheng and Lei, Fangyu and Wu, Haoyuan and Chen, Jixuan and Fu, Yeqiao and Gao, Hongcheng and Xiong, Xinzhuang and Zhang, Hanchong and Mao, Yuchen and Hu, Wenjing and Xie, Tianbao and Xu, Hongshen and Zhang, Danyang and Wang, Sida and Sun, Ruoxi and Yin, Pengcheng and Xiong, Caiming and Ni, Ansong and Liu, Qian and Zhong, Victor and Chen, Lu and Yu, Kai and Yu, Tao},
  title     = {{Spider2-V}: How Far Are Multimodal Agents from Automating Data Science and Engineering Workflows?},
  booktitle = {Advances in Neural Information Processing Systems 37, Datasets and Benchmarks Track},
  pages={107703--107744},
  year      = {2024},
  address       = {Red Hook, NY, USA},
  doi           = {10.52202/079017-3421},
  publisher     = {Curran Associates, Inc.},
  volume        = {37},
}

@inproceedings{drouin2024workarena,
  author        = {Drouin, Alexandre and Gasse, Maxime and Caccia, Massimo and Laradji, Issam H. and Verme, Manuel Del and Marty, Tom and Vazquez, David and Chapados, Nicolas and Lacoste, Alexandre},
  title     = {{WorkArena}: How Capable Are Web Agents at Solving Common Knowledge Work Tasks?},
  booktitle = {Proceedings of the 41st International Conference on Machine Learning},
  series    = {Proceedings of Machine Learning Research},
  volume    = {235},
  pages     = {11642--11662},
  year      = {2024},
  month         = {21--27 Jul},
  publisher     = {PMLR},
}

@article{ghareeb2026robin,
  author        = {Ghareeb, Ali E. and Chang, Benjamin and Mitchener, Ludovico and Yiu, Angela and Szostkiewicz, Caralyn J. and Shved, Dmytro and Gyimesi, Gavin J. and Laurent, Jon M. and Wright, Samantha M. and Razzak, Muhammed T. and White, Andrew D. and Finnemann, Silvia C. and Hinks, Michaela M. and Rodriques, Samuel G.},
  title   = {A Multi-Agent System for Automating Scientific Discovery},
  journal = {Nature},
  volume  = {655},
  pages   = {497--505},
  year    = {2026},
  doi           = {10.1038/s41586-026-10652-y},
  number        = {8122},
  publisher     = {Springer Science and Business Media LLC},
}

@inproceedings{jing2025dsbench,
  author        = {Jing, Liqiang and Huang, Zhehui and Wang, Xiaoyang and Yao, Wenlin and Yu, Wenhao and Ma, Kaixin and Zhang, Hongming and Du, Xinya and Yu, Dong},
  title     = {{DSBench}: How Far Are Data Science Agents from Becoming Data Science Experts?},
  booktitle = {International Conference on Learning Representations},
  year      = {2025},
  pages         = {32597--32649},
  volume        = {2025},
  publisher     = {International Conference on Learning Representations (ICLR)},
}

@inproceedings{kim2024mdagents,
  author        = {Kim, Yubin and Park, Chanwoo and Jeong, Hyewon and Chan, Yik Siu and Xu, Xuhai and McDuff, Daniel and Lee, Hyeonhoon and Ghassemi, Marzyeh and Breazeal, Cynthia and Park, Hae Won},
  title         = {{MDAgents}: An adaptive collaboration of {LLMs} for medical decision-making},
  booktitle     = {Advances in Neural Information Processing Systems},
  pages         = {79410--79452},
  year          = {2024},
  address       = {Red Hook, NY, USA},
  doi           = {10.52202/079017-2522},
  publisher     = {Curran Associates, Inc.},
  volume        = {37},
}

@inproceedings{li2025investorbench,
  author        = {Li, Haohang and Cao, Yupeng and Yu, Yangyang and Javaji, Shashidhar Reddy and Deng, Zhiyang and He, Yueru and Jiang, Yuechen and Zhu, Zining and Subbalakshmi, K.P. and Huang, Jimin and Qian, Lingfei and Peng, Xueqing and Suchow, Jordan W. and Xie, Qianqian},
  title     = {{InvestorBench}: A benchmark for financial decision-making tasks with {LLM}-based agent},
  booktitle     = {Proceedings of the 63rd Annual Meeting of the {A}ssociation for {C}omputational {L}inguistics (Volume 1: Long Papers)},
  pages     = {2509--2525},
  year      = {2025},
  address       = {Vienna, Austria},
  doi           = {10.18653/v1/2025.acl-long.126},
  month         = jul,
  publisher     = {Association for Computational Linguistics},
}

@article{li2025quicker,
  author        = {Li, Dubai and Jiang, Nan and Huang, Kangping and Tu, Ruiqi and Ouyang, Shuyu and Yu, Huayu and Qiao, Lin and Yu, Chen and Zhou, Tianshu and Tong, Danyang and Wang, Qian and Li, Mengtao and Zeng, Xiaofeng and Tian, Yu and Tian, Xinping and Li, Jingsong},
  title   = {Streamlining Evidence Based Clinical Recommendations with Large Language Models},
  journal = {npj Digital Medicine},
  volume  = {8},
  year    = {2025},
  articleno     = {793},
  doi           = {10.1038/s41746-025-02273-y},
  number        = {1},
  publisher     = {Springer Science and Business Media LLC},
  numpages      = {19},
}

@article{mandal2025afmagent,
  author        = {Mandal, Indrajeet and Soni, Jitendra and Zaki, Mohd and Smedskjaer, Morten M. and Wondraczek, Katrin and Wondraczek, Lothar and Gosvami, Nitya Nand and Krishnan, N. M. Anoop},
  title   = {Evaluating Large Language Model Agents for Automation of Atomic Force Microscopy},
  journal = {Nature Communications},
  volume  = {16},
  year    = {2025},
  articleno     = {9104},
  doi           = {10.1038/s41467-025-64105-7},
  number        = {1},
  publisher     = {Springer Science and Business Media LLC},
  numpages      = {15},
}

@article{ruan2024llmrdf,
  author        = {Ruan, Yixiang and Lu, Chenyin and Xu, Ning and He, Yuchen and Chen, Yixin and Zhang, Jian and Xuan, Jun and Pan, Jianzhang and Fang, Qun and Gao, Hanyu and Shen, Xiaodong and Ye, Ning and Zhang, Qiang and Mo, Yiming},
  title   = {An Automatic End-to-End Chemical Synthesis Development Platform Powered by Large Language Models},
  journal = {Nature Communications},
  volume  = {15},
  year    = {2024},
  articleno     = {10160},
  doi           = {10.1038/s41467-024-54457-x},
  number        = {1},
  numpages      = {16},
  publisher     = {Springer Science and Business Media LLC},
}

@article{schmidgall2026agentclinic,
  author        = {Schmidgall, Samuel and Ziaei, Rojin and Harris, Carl and Kim, Ji Woong and Reis, Eduardo Pontes and Jopling, Jeffrey and Moor, Michael},
  title   = {{AgentClinic}: A multimodal benchmark for tool-using clinical {AI} agents},
  journal = {npj Digital Medicine},
  volume  = {9},
  year    = {2026},
  articleno     = {499},
  doi           = {10.1038/s41746-026-02674-7},
  number        = {1},
  numpages      = {12},
  publisher     = {Springer Science and Business Media LLC},
}

@article{tang2025risksaiscientists,
  author        = {Tang, Xiangru and Jin, Qiao and Zhu, Kunlun and Yuan, Tongxin and Zhang, Yichi and Zhou, Wangchunshu and Qu, Meng and Zhao, Yilun and Tang, Jian and Zhang, Zhuosheng and Cohan, Arman and Greenbaum, Dov and Lu, Zhiyong and Gerstein, Mark},
  title   = {Risks of {AI} scientists: Prioritizing safeguarding over autonomy},
  journal = {Nature Communications},
  volume  = {16},
  year    = {2025},
  articleno     = {8317},
  doi           = {10.1038/s41467-025-63913-1},
  number        = {1},
  numpages      = {11},
  publisher     = {Springer Science and Business Media LLC},
}

@article{tian2026cognitiveworkflow,
  author        = {Tian, Jiazi and Fard, Pedram and Cagan, Cameron and Rezaii, Neguine and Rocha, Rebeka Bustamante and Wang, Liqin and Junior, Valdery Moura and Blacker, Deborah and Haas, Jennifer S. and Patel, Chirag J. and Murphy, Shawn N. and Moura, Lidia M.V.R. and Estiri, Hossein},
  title   = {An Autonomous Agentic Workflow for Clinical Detection of Cognitive Concerns Using Large Language Models},
  journal = {npj Digital Medicine},
  year    = {2026},
  articleno     = {51},
  doi           = {10.1038/s41746-025-02324-4},
  number        = {1},
  publisher     = {Springer Science and Business Media LLC},
  volume        = {9},
  numpages      = {9},
}

@inproceedings{wang2025workflowmemory,
  author        = {Wang, Zora Zhiruo and Mao, Jiayuan and Fried, Daniel and Neubig, Graham},
  title     = {Agent Workflow Memory},
  booktitle = {Proceedings of the 42nd International Conference on Machine Learning},
  series    = {Proceedings of Machine Learning Research},
  volume    = {267},
  pages     = {63897--63911},
  year      = {2025},
  month         = {13--19 Jul},
  publisher     = {PMLR},
}

@misc{xiao2024tradingagents,
  author        = {Xiao, Yijia and Sun, Edward and Luo, Di and Wang, Wei},
  title         = {{TradingAgents}: Multi-agents {LLM} financial trading framework},
  year          = {2024},
  archiveprefix = {arXiv},
  url           = {https://arxiv.org/abs/2412.20138},
  eprint        = {2412.20138},
  note          = {Presented at the First {MARW}: Multi-Agent {AI} in the Real World Workshop at {AAAI} 2025},
}

@inproceedings{xie2024osworld,
  author        = {Xie, Tianbao and Zhang, Danyang and Chen, Jixuan and Li, Xiaochuan and Zhao, Siheng and Cao, Ruisheng and Hua, Toh J. and Cheng, Zhoujun and Shin, Dongchan and Lei, Fangyu and Liu, Yitao and Xu, Yiheng and Zhou, Shuyan and Savarese, Silvio and Xiong, Caiming and Zhong, Victor and Yu, Tao},
  title     = {{OSWorld}: Benchmarking Multimodal Agents for Open-Ended Tasks in Real Computer Environments},
  booktitle = {Advances in Neural Information Processing Systems 37, Datasets and Benchmarks Track},
  pages={52040--52094},
  year      = {2024},
  address       = {Red Hook, NY, USA},
  doi           = {10.52202/079017-1650},
  publisher     = {Curran Associates, Inc.},
  volume        = {37},
}

@article{xin2025agenticscience,
  author        = {Xin, Hongliang and Kitchin, John R. and Kulik, Heather J.},
  title   = {Towards Agentic Science for Advancing Scientific Discovery},
  journal = {Nature Machine Intelligence},
  volume  = {7},
  pages   = {1373--1375},
  year    = {2025},
  doi           = {10.1038/s42256-025-01110-x},
  number        = {9},
  publisher     = {Springer Science and Business Media LLC},
}

@misc{yang2024finrobot,
  title         = {{FinRobot}: {AI} Agent for Equity Research and Valuation with Large Language Models},
  author        = {Zhou, Tianyu and Wang, Pinqiao and Wu, Yilin and Yang, Hongyang},
  howpublished     = {ICAIF 2024: The 1st Workshop on Large Language Models and Generative AI for Finance},
  year          = {2024},
  note          = {Non-archival workshop paper},
  url           = {https://arxiv.org/abs/2411.08804},
}

@inproceedings{yao2025taubench,
  title     = {{$\tau$}-bench: A Benchmark for Tool-Agent-User Interaction in Real-World Domains},
  author    = {Yao, Shunyu and Shinn, Noah and Razavi, Pedram and Narasimhan, Karthik},
  booktitle = {International Conference on Learning Representations},
  year      = {2025},
  pages         = {74824--74876},
  publisher     = {International Conference on Learning Representations (ICLR)},
}

@inproceedings{yoran2024assistantbench,
  author        = {Yoran, Ori and Amouyal, Samuel Joseph and Malaviya, Chaitanya and Bogin, Ben and Press, Ofir and Berant, Jonathan},
  title     = {{AssistantBench}: Can Web Agents Solve Realistic and Time-Consuming Tasks?},
  booktitle = {Proceedings of the 2024 Conference on Empirical Methods in Natural Language Processing},
  pages     = {8938--8968},
  year      = {2024},
  address       = {Miami, Florida, USA},
  doi           = {10.18653/v1/2024.emnlp-main.505},
  month         = nov,
  publisher     = {Association for Computational Linguistics},
}

@article{zhao2026healthcareagents,
  author        = {Zhao, Lina and Liu, Shengrui and Xin, Tangsiwei and Tan, Jiawen and Wang, Xiaoran and Li, Yafang and Bian, Zihao and Chen, Yiyang and Kong, Fanyi and Bian, Jinwei and Qian, Chen and Zhang, Zongjiu},
  title   = {{AI} Agent in Healthcare: Applications, Evaluations, and Future Directions},
  journal = {npj Artificial Intelligence},
  volume  = {2},
  year    = {2026},
  articleno     = {31},
  doi           = {10.1038/s44387-026-00076-4},
  number        = {1},
  numpages      = {12},
  publisher     = {Springer Science and Business Media LLC},
}

@misc{yang2026understanding,
  title={Understanding agent scaling in {LLM}-based multi-agent systems via diversity},
  author={Yang, Yingxuan and Qu, Chengrui and Wen, Muning and Shi, Laixi and Wen, Ying and Zhang, Weinan and Wierman, Adam and Gu, Shangding},
  year={2026},
  archiveprefix = {arXiv},
  url           = {https://arxiv.org/abs/2602.03794},
  eprint        = {2602.03794},
}

@misc{li2026benchmark,
  title={Benchmark test-time scaling of general {LLM} agents},
  author={Li, Xiaochuan and Ming, Ryan and Setlur, Pranav and Paladugu, Abhijay and Tang, Andy and Kang, Hao and Shao, Shuai and Jin, Rong and Xiong, Chenyan},
  year={2026},
  archiveprefix = {arXiv},
  url           = {https://arxiv.org/abs/2602.18998v1},
  eprint        = {2602.18998},
}

@misc{du2026memory,
  title={Memory for autonomous {LLM} agents: Mechanisms, evaluation, and emerging frontiers},
  author={Du, Pengfei},
  year={2026},
  archiveprefix = {arXiv},
  url           = {https://arxiv.org/abs/2603.07670},
  eprint        = {2603.07670},
}

@misc{zhang2025equipping,
  author        = {Zhang, Barry and Lazuka, Keith and Murag, Mahesh},
  title        = {Equipping Agents for the Real World with Agent Skills},
  year         = {2025},
  month        = oct,
  howpublished = {Anthropic Engineering},
  url          = {https://www.anthropic.com/engineering/equipping-agents-for-the-real-world-with-agent-skills},
  date          = {2025-10-16},
  lastaccessed  = {August 2, 2026},
}

@misc{kundel2026testing,
  author        = {Kundel, Dominik and Chua, Gabriel},
  title        = {Testing Agent Skills Systematically with Evals},
  year         = {2026},
  month        = jan,
  howpublished = {OpenAI Developers},
  url          = {https://developers.openai.com/blog/eval-skills},
  date          = {2026-01-22},
  lastaccessed  = {August 2, 2026},
}

@article{kim2026capable,
  author        = {Kim, Yubin and Gu, Ken and Park, Chanwoo and Park, Chunjong and Schmidgall, Samuel and Heydari, A. Ali and Yan, Yao and Zhang, Zhihan and Zhuang, Yuchen and Liu, Yun and Malhotra, Mark and Liang, Paul Pu and Won Park, Hae and Yang, Yuzhe and Xu, Xuhai and Du, Yilun and Patel, Shwetak and Althoff, Tim and McDuff, Daniel and Liu, Xin},
  title = {Capable language models can outgrow the benefits of collaboration},
  journal = {Nature Machine Intelligence},
  volume = {8},
  pages = {1157--1172},
  year = {2026},
  doi           = {10.1038/s42256-026-01268-y},
  number        = {7},
  publisher     = {Springer Science and Business Media LLC},
}

@article{el2026agentleak,
  title={{AgentLeak}: A benchmark for internal-channel privacy leakage in multi-agent {LLM} systems},
  author        = {Yagoubi, Faouzi El and Badu-Marfo, Godwin and Mallah, Ranwa Al},
  journal={IEEE Access},
  volume={14},
  pages={94960--94978},
  year={2026},
  publisher     = {Institute of Electrical and Electronics Engineers (IEEE)},
  doi           = {10.1109/access.2026.3704541},
}

@misc{agentgateway_connectivity,
  author       = {{agentgateway Project}},
  title        = {{agentgateway}: Agent Connectivity Solved},
  howpublished = {Linux Foundation Project Website},
  url          = {https://agentgateway.dev/},
  lastaccessed  = {August 2, 2026},
  year          = {n.d.},
}

@misc{zheng2026agentrfc,
  title={AgentRFC: Security Design Principles and Conformance Testing for Agent Protocols},
  author={Zheng, Shenghan and Zhang, Qifan},
  year={2026},
  archiveprefix = {arXiv},
  url           = {https://arxiv.org/abs/2603.23801},
  eprint        = {2603.23801},
}

@INPROCEEDINGS{yu2025survey,
  author={Yu, Chaojia and Cheng, Zihan and Cui, Hanwen and Gao, Yishuo and Luo, Zexu and Wang, Yijin and Zheng, Hangbin and Zhao, Yong},
  booktitle={2025 8th International Conference on Artificial Intelligence and Big Data (ICAIBD)}, 
  title={A Survey on Agent Workflow – Status and Future}, 
  year={2025},
  volume={},
  number={},
  pages={770-781},
  doi={10.1109/ICAIBD64986.2025.11082076}}

@article{cardoso2004qos,
  author    = {Cardoso, Jorge and Sheth, Amit and Miller, John and Arnold, Jonathan and Kochut, Krys},
  title     = {Quality of Service for Workflows and Web Service Processes},
  journal   = {Journal of Web Semantics},
  volume    = {1},
  number    = {3},
  pages     = {281--308},
  year      = {2004},
  publisher     = {Elsevier BV},
  doi           = {10.1016/j.websem.2004.03.001},
}

@inproceedings{trivedi2024appworld,
  author    = {Trivedi, Harsh and Khot, Tushar and Hartmann, Mareike and Manku, Ruskin and Dong, Vinty and Li, Edward and Gupta, Shashank and Sabharwal, Ashish and Balasubramanian, Niranjan},
  title     = {{AppWorld}: A Controllable World of Apps and People for Benchmarking Interactive Coding Agents},
  booktitle     = {Proceedings of the 62nd Annual Meeting of the {A}ssociation for {C}omputational {L}inguistics (Volume 1: Long Papers)},
  year      = {2024},
  pages     = {16022--16076},
  address   = {Bangkok, Thailand},
  publisher = {Association for Computational Linguistics},
  doi           = {10.18653/v1/2024.acl-long.850},
  month         = aug,
}

@misc{wang2025scoreflow,
  author  = {Wang, Yinjie and Yang, Ling and Li, Guohao and Wang, Mengdi and Aragam, Bryon},
  title   = {{ScoreFlow}: Mastering {LLM} Agent Workflows via Score-based Preference Optimization},
  year    = {2025},
  archiveprefix = {arXiv},
  url           = {https://arxiv.org/abs/2502.04306},
  eprint        = {2502.04306},
}

@inproceedings{zhang2026ace,
  author        = {Zhang, Qizheng and Hu, Changran and Upasani, Shubhangi and Ma, Boyuan and Hong, Fenglu and Kamanuru, Vamsidhar and Rainton, Jay and Wu, Chen and Ji, Mengmeng and Li, Hanchen and Thakker, Urmish and Zou, James Y and Olukotun, Kunle},
  title     = {Agentic Context Engineering: Evolving Contexts for Self-Improving Language Models},
  booktitle = {International Conference on Learning Representations},
  pages     = {86069--86100},
  year      = {2026},
  volume        = {2026},
}

@inproceedings{agentsquare2025,
  author    = {Shang, Yu and Li, Yu and Zhao, Keyu and Ma, Likai and Liu, Jiahe and Xu, Fengli and Li, Yong},
  title     = {{AgentSquare}: Automatic {LLM} Agent Search in Modular Design Space},
  booktitle = {International Conference on Learning Representations},
  pages     = {3841--3865},
  year      = {2025},
  volume        = {2025},
  publisher     = {International Conference on Learning Representations (ICLR)},
}

@inproceedings{dgm2026,
  author    = {Zhang, Jenny and Hu, Shengran and Lu, Cong and Lange, Robert and Clune, Jeff},
  title     = {{Darwin G{\"o}del Machine}: Open-Ended Evolution of Self-Improving Agents},
  booktitle = {International Conference on Learning Representations},
  pages     = {104223--104294},
  year      = {2026},
}

@misc{ecoact2024,
  author        = {Zhang, Shaokun and Zhang, Jieyu and Ding, Dujian and Garcia, Mirian Hipolito and Mallick, Ankur and Madrigal, Daniel and Xia, Menglin and R{\"u}hle, Victor and Wu, Qingyun and Wang, Chi},
  title         = {{EcoAct}: Economic Agent Determines When to Register What Action},
  year          = {2024},
  note          = {Version 1, 3 November 2024},
  archiveprefix = {arXiv},
  url           = {https://arxiv.org/abs/2411.01643v1},
  eprint        = {2411.01643v1},
}

@misc{swerouter2026,
  author  = {Son, Seongho and Yoon, Sangwoong and Tang, Jiahua and Wang, Shuhan and Wolf, Lorenz and Bogunovic, Ilija},
  title   = {{SWE-Router}: Routing in Multi-turn Agentic Software Engineering Tasks},
  year    = {2026},
  note    = {Presented at the 5th Deep Learning for Code Workshop, ICML 2026},
  archiveprefix = {arXiv},
  url           = {https://arxiv.org/abs/2607.00053},
  eprint        = {2607.00053},
}

@inproceedings{zhou2024lats,
  author    = {Zhou, Andy and Yan, Kai and Shlapentokh-Rothman, Michal and Wang, Haohan and Wang, Yu-Xiong},
  title     = {Language Agent Tree Search Unifies Reasoning, Acting, and Planning in Language Models},
  booktitle = {Proceedings of the 41st International Conference on Machine Learning},
  series    = {Proceedings of Machine Learning Research},
  volume    = {235},
  pages     = {62138--62160},
  year      = {2024},
  publisher = {PMLR},
}

@inproceedings{luo2026agentix,
  author    = {Luo, Michael and Shi, Xiaoxiang and Cai, Colin and Zhang, Tianjun and Wong, Justin and Wang, Yichuan and Wang, Chi and Huang, Yanping and Chen, Zhifeng and Gonzalez, Joseph E. and Stoica, Ion},
  title     = {{Agentix}: An Efficient Serving Engine for {LLM} Agents as General Programs},
  booktitle = {23rd USENIX Symposium on Networked Systems Design and Implementation (NSDI 26)},
  pages     = {2443--2459},
  year      = {2026},
  address   = {Renton, WA},
  publisher = {USENIX Association},
}

@misc{agentlightning2025,
  author  = {Luo, Xufang and Zhang, Yuge and He, Zhiyuan and Wang, Zilong and Zhao, Siyun and Li, Dongsheng and Qiu, Luna K. and Yang, Yuqing},
  title   = {{Agent Lightning}: Train {ANY AI} Agents with Reinforcement Learning},
  year    = {2025},
  archiveprefix = {arXiv},
  url           = {https://arxiv.org/abs/2508.03680},
  eprint        = {2508.03680},
}

@misc{agentdropoutv22026,
  author  = {Wang, Yutong and Xiong, Siyuan and Liu, Xuebo and Zhou, Wenkang and Ding, Liang and Zhang, Miao and Zhang, Min},
  title   = {{AgentDropoutV2}: Optimizing Information Flow in Multi-Agent Systems via Test-Time Rectify-or-Reject Pruning},
  year    = {2026},
  note    = {Version 2, 28 May 2026},
  archiveprefix = {arXiv},
  url           = {https://arxiv.org/abs/2602.23258v2},
  eprint        = {2602.23258},
}

@inproceedings{agentspec2026,
  author    = {Wang, Haoyu and Poskitt, Christopher M. and Sun, Jun},
  title     = {{AgentSpec}: Customizable Runtime Enforcement for Safe and Reliable {LLM} Agents},
  booktitle = {Proceedings of the 2026 IEEE/ACM 48th International Conference on Software Engineering},
  pages     = {2938--2950},
  year      = {2026},
  publisher     = {ACM},
  address       = {New York, NY, USA},
  doi           = {10.1145/3744916.3764546},
}

@inproceedings{cheah2012provenance,
  author    = {Cheah, You-Wei and Plale, Beth},
  title     = {Provenance Analysis: Towards Quality Provenance},
  booktitle = {2012 IEEE 8th International Conference on E-Science},
  year      = {2012},
  month     = oct,
  pages     = {1--8},
  publisher = {IEEE},
  doi           = {10.1109/escience.2012.6404480},
  address       = {Piscataway, NJ, USA},
}

@inproceedings{koehler2011recovery,
  author    = {K{\"o}hler, Sven and Riddle, Sean and Zinn, Daniel and McPhillips, Timothy and Lud{\"a}scher, Bertram},
  title     = {Improving Workflow Fault Tolerance through Provenance-Based Recovery},
  booktitle = {Scientific and Statistical Database Management},
  series    = {Lecture Notes in Computer Science},
  volume    = {6809},
  year      = {2011},
  pages     = {207--224},
  publisher     = {Springer Berlin Heidelberg},
  address   = {Berlin, Heidelberg},
  doi           = {10.1007/978-3-642-22351-8_12},
}

@inproceedings{du2026deepresearchbench,
  author    = {Du, Mingxuan and Xu, Benfeng and Zhu, Chiwei and Zhang, Licheng and Wang, Xiaorui and Mao, Zhendong},
  title     = {{DeepResearch Bench}: A Comprehensive Benchmark for Deep Research Agents},
  booktitle = {International Conference on Learning Representations},
  year      = {2026},
  pages     = {42414--42448},
  volume        = {2026},
}

@inproceedings{levy2026stwebagentbench,
  author        = {Levy, Ido and wiesel, Ben and Marreed, Sami and Oved, Alon and Yaeli, Avi and Shlomov, Segev},
  title     = {{ST-WebAgentBench}: A Benchmark for Evaluating Safety and Trustworthiness in Web Agents},
  booktitle = {International Conference on Learning Representations},
  year      = {2026},
  pages     = {122213--122255},
  volume        = {2026},
}

@inproceedings{driess2023palmeembodiedmultimodallanguage,
  title        = {PaLM-E: An Embodied Multimodal Language Model},
  author        = {Driess, Danny and Xia, Fei and Sajjadi, Mehdi S. M. and Lynch, Corey and Chowdhery, Aakanksha and Ichter, Brian and Wahid, Ayzaan and Tompson, Jonathan and Vuong, Quan and Yu, Tianhe and Huang, Wenlong and Chebotar, Yevgen and Sermanet, Pierre and Duckworth, Daniel and Levine, Sergey and Vanhoucke, Vincent and Hausman, Karol and Toussaint, Marc and Greff, Klaus and Zeng, Andy and Mordatch, Igor and Florence, Pete},
  year         = {2023},
  booktitle     = {Proceedings of the 40th International Conference on Machine Learning},
  pages         = {8469--8488},
  publisher     = {PMLR},
  series        = {Proceedings of Machine Learning Research},
  volume        = {202},
}

@article{fan2026dala,
  author  = {Fan, Yijia and Zhang, Jusheng and Cai, Kaitong and Yang, Jing and Tang, Chengpei and Wang, Jian and Wang, Keze},
  title   = {Cost-Effective Communication: An Auction-based Method for Language Agent Interaction},
  journal = {Proceedings of the AAAI Conference on Artificial Intelligence},
  volume  = {40},
  number  = {35},
  pages   = {29412--29420},
  year    = {2026},
  doi           = {10.1609/aaai.v40i35.40182},
  publisher     = {Association for the Advancement of Artificial Intelligence (AAAI)},
}

@inproceedings{wang2026neuralfsm,
  author    = {Wang, Jiye and Wang, Yu and Li, Jianbin and Yang, Shiduo and Guo, Kenan and Zhao, Yuanhe},
  title     = {{NeuralFSM}: Adaptive Multi-Agent Coordination via Learning Finite-State Execution Policy},
  booktitle     = {Proceedings of the 64th Annual Meeting of the {A}ssociation for {C}omputational {L}inguistics (Volume 1: Long Papers)},
  pages     = {33414--33436},
  year      = {2026},
  publisher = {Association for Computational Linguistics},
  address       = {San Diego, California, United States},
  doi           = {10.18653/v1/2026.acl-long.1543},
  month         = jul,
}

@article{li2024llmmas,
  author  = {Li, Xinyi and Wang, Sai and Zeng, Siqi and Wu, Yu and Yang, Yi},
  title   = {A Survey on {LLM}-Based Multi-Agent Systems: Workflow, Infrastructure, and Challenges},
  journal = {Vicinagearth},
  volume  = {1},
  number  = {1},
  year    = {2024},
  articleno     = {9},
  doi           = {10.1007/s44336-024-00009-2},
  numpages      = {43},
  publisher     = {Springer Science and Business Media LLC},
}

@misc{tran2025collaboration,
  author  = {Tran, Khanh-Tung and Dao, Dung and Nguyen, Minh-Duong and Pham, Quoc-Viet and O'Sullivan, Barry and Nguyen, Hoang D.},
  title   = {Multi-Agent Collaboration Mechanisms: A Survey of {LLM}s},
  year    = {2025},
  archiveprefix = {arXiv},
  url           = {https://arxiv.org/abs/2501.06322},
  eprint        = {2501.06322},
}

@misc{chen2024llmmas,
  author  = {Chen, Shuaihang and Liu, Yuanxing and Han, Wei and Zhang, Weinan and Liu, Ting},
  title   = {A Survey on {LLM}-Based Multi-Agent System: Recent Advances and New Frontiers in Application},
  year    = {2024},
  archiveprefix = {arXiv},
  url           = {https://arxiv.org/abs/2412.17481},
  eprint        = {2412.17481},
}

@misc{varunkumar2026agentic,
  author        = {V, Arunkumar and R., Gangadharan G. and Buyya, Rajkumar},
  title   = {Agentic Artificial Intelligence ({AI}): Architectures, Taxonomies, and Evaluation of Large Language Model Agents},
  year    = {2026},
  archiveprefix = {arXiv},
  url           = {https://arxiv.org/abs/2601.12560},
  eprint        = {2601.12560},
}

@inproceedings{li2024paradigms,
  title     = {A Review of Prominent Paradigms for {LLM}-Based Agents: Tool Use, Planning (Including {RAG}), and Feedback Learning},
  author    = {Li, Xinzhe},
  editor    = {Rambow, Owen and Wanner, Leo and Apidianaki, Marianna and Al-Khalifa, Hend and Eugenio, Barbara Di and Schockaert, Steven},
  booktitle = {Proceedings of the 31st International Conference on Computational Linguistics},
  month     = jan,
  year      = {2025},
  address   = {Abu Dhabi, UAE},
  publisher = {Association for Computational Linguistics},
  pages     = {9760--9779},
  url       = {https://aclanthology.org/2025.coling-main.652/},
}

@misc{derouiche2025frameworks,
  author  = {Derouiche, Hana and Brahmi, Zaki and Mazeni, Haithem},
  title   = {Agentic {AI} Frameworks: Architectures, Protocols, and Design Challenges},
  year    = {2025},
  archiveprefix = {arXiv},
  url           = {https://arxiv.org/abs/2508.10146},
  eprint        = {2508.10146},
}

@misc{ren2026selfimprovements,
  author        = {Ren, Zhe and Chen, Yimeng and Guo, Dandan and Rong, Guowei and Li, Tonghui and Xiong, R. B. and Lan, Qingfeng and Wang, Wenyi and Nanbo, Li and Yang, Yibo and Zhuge, Mingchen and Schmidhuber, J{\"u}rgen},
  title   = {Self-Improvements in Modern Agentic Systems: A Survey},
  year    = {2026},
  archiveprefix = {arXiv},
  url           = {https://arxiv.org/abs/2607.13104},
  eprint        = {2607.13104},
}

@misc{zong2026coevolution,
  author  = {Zong, Qing and Liu, Jiayu and Shen, Junhao and Tang, Zecong and Wu, Linsi and Liu, Yuxuan and Wang, Rui and Wang, Zhaowei and Wang, Weiqi and Qian, Cheng and Chen, Xiusi and Song, Yangqiu},
  title   = {Co-Evolution in Agentic Systems: Toward Self-Directed Evolution Beyond Human Design},
  year    = {2026},
  archiveprefix = {arXiv},
  url           = {https://arxiv.org/abs/2608.10299},
  eprint        = {2608.10299},
}

@misc{meng2026harness,
  author        = {Meng, Qianyu and Wang, Yanan and Chen, Liyi and Li, Yihang and Wu, Wei and Jiang, Wenyuan and Wang, Qimeng and Lu, Chengqiang and Gao, Yan and Wu, Yi and Hu, Yao},
  title         = {Agent Harness for Large Language Model Agents: A Survey},
  year          = {2026},
  url           = {https://doi.org/10.20944/preprints202604.0428.v3},
  howpublished  = {Preprints.org},
  note          = {Preprint, Version 3, 28 April 2026},
}

@misc{ning2026code,
  author        = {Ning, Xuying and Tieu, Katherine and Fu, Dongqi and Wei, Tianxin and Li, Zihao and Bei, Yuanchen and Zou, Jiaru and Ai, Mengting and Liu, Zhining and Li, Ting-Wei and Chen, Lingjie and Zhao, Yanjun and Yang, Ke and Li, Bingxuan and Qian, Cheng and Li, Gaotang and Lin, Xiao and Zeng, Zhichen and Qiu, Ruizhong and Chen, Sirui and Sun, Yifan and Yang, Xiyuan and Wang, Ruida and Pan, Rui and Yang, Chenyuan and Zhang, Dylan and Fang, Liri and Cui, Zikun and Cao, Yang and Chen, Pan and Sun, Dorothy and Chen, Ren and Srinivasan, Mahesh and Mathur, Nipun and Xia, Yinglong and Li, Hong and Yan, Hong and Lu, Pan and Zhang, Lingming and Zhang, Tong and Tong, Hanghang and He, Jingrui},
  title   = {Code as Agent Harness},
  year    = {2026},
  archiveprefix = {arXiv},
  url           = {https://arxiv.org/abs/2605.18747},
  eprint        = {2605.18747},
}

@misc{guo2026taskcompletion,
  author  = {Guo, Jianyuan and Hao, Zhiwei and Wang, Chengcheng and Fan, Cheng and Luo, Tingzhang and Li, Hongguang and Gao, Ying and Mei, Hefei and Peng, Jiankun and Xu, Rongjian and Dong, Minjing and Wu, Han and Zheng, Mengyu and Han, Kai and Wang, Shiqi and Xu, Chang and Wang, Yunhe},
  title   = {From Question Answering to Task Completion: A Survey on Agent System and Harness Design},
  year    = {2026},
  url           = {https://doi.org/10.20944/preprints202606.1312.v1},
  howpublished  = {Preprints.org},
  note          = {Preprint},
}

@inproceedings{ICLR2026_59f6421e,
 author = {Laban, Philippe and Hayashi, Hiroaki and Zhou, Yingbo and Neville, Jennifer},
 booktitle = {International Conference on Learning Representations},
 pages = {54738--54778},
 title = {{LLM}s Get Lost In Multi-Turn Conversation},
 volume = {2026},
 year = {2026}
}

@misc{openai2026sdkEvolution,
  author       = {{OpenAI}},
  title        = {The Next Evolution of the Agents SDK},
  year         = {2026},
  month        = apr,
  howpublished  = {OpenAI Blog},
  lastaccessed  = {September 19, 2026},
  url           = {https://openai.com/index/the-next-evolution-of-the-agents-sdk/},
}

@misc{bolin2026unrolling,
  author       = {Bolin, Michael},
  title        = {Unrolling the Codex Agent Loop},
  year         = {2026},
  month        = jan,
  howpublished  = {OpenAI Blog},
  lastaccessed  = {September 19, 2026},
  url           = {https://openai.com/index/unrolling-the-codex-agent-loop/},
}

@article{wang2014bigdataworkflows,
  author  = {Wang, Jianwu and Crawl, Daniel and Altintas, Ilkay and Li, Weizhong},
  title   = {Big Data Applications Using Workflows for Data Parallel Computing},
  journal = {Computing in Science \& Engineering},
  volume  = {16},
  number  = {4},
  pages   = {11--21},
  year    = {2014},
  doi           = {10.1109/mcse.2014.50},
  publisher     = {Institute of Electrical and Electronics Engineers (IEEE)},
}

@inproceedings{miao2017provdb,
  author    = {Miao, Hui and Chavan, Amit and Deshpande, Amol},
  title     = {{ProvDB}: Lifecycle Management of Collaborative Analysis Workflows},
  booktitle = {Proceedings of the 2nd Workshop on Human-In-the-Loop Data Analytics},
  series    = {HILDA '17},
  pages     = {1--6},
  year      = {2017},
  publisher = {ACM},
  address       = {New York, NY, USA},
  doi           = {10.1145/3077257.3077267},
}

@inproceedings{sparks2017keystoneml,
  author    = {Sparks, Evan R. and Venkataraman, Shivaram and Kaftan, Tomer and Franklin, Michael J. and Recht, Benjamin},
  title     = {{KeystoneML}: Optimizing Pipelines for Large-Scale Advanced Analytics},
  booktitle = {2017 IEEE 33rd International Conference on Data Engineering (ICDE)},
  pages     = {535--546},
  year      = {2017},
  publisher = {IEEE},
  doi           = {10.1109/icde.2017.109},
  address       = {Piscataway, NJ, USA},
}

@inproceedings{wu2022aichains,
  author        = {Wu, Tongshuang and Terry, Michael and Cai, Carrie Jun},
  title     = {{AI Chains}: Transparent and Controllable Human-AI Interaction by Chaining Large Language Model Prompts},
  booktitle = {CHI Conference on Human Factors in Computing Systems},
  series    = {CHI '22},
  pages     = {1--22},
  year      = {2022},
  publisher = {ACM},
  address       = {New York, NY, USA},
  doi           = {10.1145/3491102.3517582},
}

@inproceedings{wu2022promptchainer,
  author        = {Wu, Tongshuang and Jiang, Ellen and Donsbach, Aaron and Gray, Jeff and Molina, Alejandra and Terry, Michael and Cai, Carrie J},
  title     = {{PromptChainer}: Chaining Large Language Model Prompts through Visual Programming},
  booktitle = {CHI Conference on Human Factors in Computing Systems Extended Abstracts},
  series    = {CHI EA '22},
  pages     = {1--10},
  year      = {2022},
  publisher = {ACM},
  address       = {New York, NY, USA},
  doi           = {10.1145/3491101.3519729},
}

@article{chang1996agentworkflow,
  author  = {Chang, Jin W. and Scott, Colin T.},
  title   = {Agent-based workflow: {TRP Support Environment (TSE)}},
  journal = {Computer Networks and ISDN Systems},
  volume  = {28},
  number  = {7--11},
  pages   = {1501--1511},
  year    = {1996},
  doi           = {10.1016/0169-7552(96)00068-2},
  publisher     = {Elsevier BV},
}

@inproceedings{altintas2004kepler,
  author    = {Altintas, Ilkay and Berkley, Chad and Jaeger, Efrat and Jones, Matthew and Lud{\"a}scher, Bertram and Mock, Steve},
  title     = {{Kepler}: An Extensible System for Design and Execution of Scientific Workflows},
  booktitle = {Proceedings of the 16th International Conference on Scientific and Statistical Database Management},
  pages     = {423--424},
  year      = {2004},
  publisher = {IEEE},
  doi           = {10.1109/ssdm.2004.1311241},
  address       = {Piscataway, NJ, USA},
}

@misc{githubActionsDocs,
  author       = {{GitHub}},
  title        = {Understanding {GitHub Actions}},
  howpublished = {GitHub Docs},
  url          = {https://docs.github.com/en/actions/get-started/understand-github-actions},
  lastaccessed  = {October 4, 2026},
  year          = {n.d.},
}

@misc{uipathRpa,
  author       = {{UiPath}},
  title        = {What is robotic process automation ({RPA})?},
  url          = {https://www.uipath.com/rpa/robotic-process-automation},
  lastaccessed  = {October 4, 2026},
  year          = {n.d.},
}

@inproceedings{berthold2008knime,
  author = {Berthold, Michael R. and Cebron, Nicolas and Dill, Fabian and Gabriel, Thomas R. and K{\"o}tter, Tobias and Meinl, Thorsten and Ohl, Peter and Sieb, Christoph and Thiel, Kilian and Wiswedel, Bernd},
  title = {{KNIME}: The Konstanz Information Miner},
  editor = {Preisach, Christine and Burkhardt, Hans and Schmidt-Thieme, Lars and Decker, Reinhold},
  booktitle = {Data Analysis, Machine Learning and Applications},
  series = {Studies in Classification, Data Analysis, and Knowledge Organization},
  pages = {319--326},
  year = {2008},
  publisher     = {Springer Berlin Heidelberg},
  address = {Berlin, Heidelberg},
  doi           = {10.1007/978-3-540-78246-9_38},
}

@inproceedings{brown2020language,
 author = {Brown, Tom and Mann, Benjamin and Ryder, Nick and Subbiah, Melanie and Kaplan, Jared D and Dhariwal, Prafulla and Neelakantan, Arvind and Shyam, Pranav and Sastry, Girish and Askell, Amanda and Agarwal, Sandhini and Herbert-Voss, Ariel and Krueger, Gretchen and Henighan, Tom and Child, Rewon and Ramesh, Aditya and Ziegler, Daniel and Wu, Jeffrey and Winter, Clemens and Hesse, Chris and Chen, Mark and Sigler, Eric and Litwin, Mateusz and Gray, Scott and Chess, Benjamin and Clark, Jack and Berner, Christopher and McCandlish, Sam and Radford, Alec and Sutskever, Ilya and Amodei, Dario},
 booktitle = {Advances in Neural Information Processing Systems},
 pages = {1877--1901},
 publisher = {Curran Associates, Inc.},
 title = {Language Models are Few-Shot Learners},
 volume = {33},
 year = {2020},
  address       = {Red Hook, NY, USA},
}

@techreport{oasis2007wsbpel,
  author        = {{OASIS Web Services Business Process Execution Language Technical Committee}},
  title         = {{Web Services Business Process Execution Language Version 2.0}},
  institution   = {OASIS},
  type          = {OASIS Standard},
  number        = {wsbpel-v2.0-OS},
  year          = {2007},
  month         = apr,
  note          = {11 April 2007},
  lastaccessed  = {November 2, 2026},
}

@article{van2005yawl,
  author = {van der Aalst, Wil M. P. and ter Hofstede, Arthur H. M.},
  title = {{YAWL}: Yet Another Workflow Language},
  journal = {Information Systems},
  volume = {30},
  number = {4},
  pages = {245--275},
  year = {2005},
  month = jun,
  publisher     = {Elsevier BV},
  doi           = {10.1016/j.is.2004.02.002},
}

@inproceedings{zhao2007swift,
  author = {Zhao, Yong and Hategan, Mihael and Clifford, Ben and Foster, Ian and von Laszewski, Gregor and Nefedova, Veronika and Raicu, Ioan and Stef-Praun, Tiberiu and Wilde, Michael},
  title = {{Swift}: Fast, Reliable, Loosely Coupled Parallel Computation},
  booktitle = {2007 IEEE Congress on Services (Services 2007)},
  pages = {199--206},
  year = {2007},
  month = jul,
  publisher = {IEEE},
  doi           = {10.1109/services.2007.63},
  address       = {Piscataway, NJ, USA},
}

@article{durfee1987coherent,
  title   = {Coherent Cooperation Among Communicating Problem Solvers},
  author  = {Durfee, Edmund H. and Lesser, Victor R. and Corkill, Daniel D.},
  journal = {IEEE Transactions on Computers},
  volume  = {C-36},
  number  = {11},
  pages   = {1275--1291},
  year    = {1987},
  doi     = {10.1109/TC.1987.5009468},
  month         = nov,
  publisher     = {Institute of Electrical and Electronics Engineers (IEEE)},
}

@article{durfee1991partial,
  title   = {Partial Global Planning: A Coordination Framework for Distributed Hypothesis Formation},
  author  = {Durfee, Edmund H. and Lesser, Victor R.},
  journal = {IEEE Transactions on Systems, Man, and Cybernetics},
  volume  = {21},
  number  = {5},
  pages   = {1167--1183},
  year    = {1991},
  doi     = {10.1109/21.120067},
  month         = sep,
  publisher     = {Institute of Electrical and Electronics Engineers (IEEE)},
}

@article{smith1980contract,
  title   = {The Contract Net Protocol: High-Level Communication and Control in a Distributed Problem Solver},
  author  = {Smith, Reid G.},
  journal = {IEEE Transactions on Computers},
  volume  = {C-29},
  number  = {12},
  pages   = {1104--1113},
  year    = {1980},
  doi     = {10.1109/TC.1980.1675516},
  month         = dec,
  publisher     = {Institute of Electrical and Electronics Engineers (IEEE)},
}

@misc{gao2024agentscope,
  title         = {{AgentScope}: A Flexible yet Robust Multi-Agent Platform},
  author        = {Gao, Dawei and Li, Zitao and Pan, Xuchen and Kuang, Weirui and Ma, Zhijian and Qian, Bingchen and Wei, Fei and Zhang, Wenhao and Xie, Yuexiang and Chen, Daoyuan and Yao, Liuyi and Peng, Hongyi and Zhang, Zeyu and Zhu, Lin and Cheng, Chen and Shi, Hongzhu and Li, Yaliang and Ding, Bolin and Zhou, Jingren},
  year          = {2024},
  archiveprefix = {arXiv},
  eprint        = {2402.14034},
  url           = {https://arxiv.org/abs/2402.14034},
}

@inproceedings{karuppuchamy2026governed,
  title         = {Governed Agentic AI for Software Platforms: A Reference Architecture for Safe Autonomy at Scale},
  author        = {Karuppuchamy, Sureshkumar},
  booktitle     = {SoutheastCon 2026},
  pages         = {1--6},
  year          = {2026},
  publisher     = {IEEE},
  doi           = {10.1109/SoutheastCon63549.2026.11475963},
}

@article{calboreanu2026lattice,
  title         = {{LATTICE}: A governance-first architecture for authorized autonomous {AI} operations},
  author        = {Calboreanu, Elias},
  year          = {2026},
  journal       = {Frontiers in Artificial Intelligence},
  volume        = {9},
  articleno     = {1800407},
  month         = aug,
  numpages      = {32},
  publisher     = {Frontiers Media SA},
  doi           = {10.3389/frai.2026.1800407},
}

@misc{sharma2026agent,
  title         = {The Agent Operating System ({AOS}): A Reference Operating Architecture for Distributed Agentic Systems},
  author        = {Sharma, Ankur and Shah, Deep},
  year          = {2026},
  archiveprefix = {arXiv},
  eprint        = {2608.03214},
  url           = {https://arxiv.org/abs/2608.03214},
}

@misc{mozannar2025magentic,
  title         = {{Magentic-UI}: Towards Human-in-the-loop Agentic Systems},
  author        = {Mozannar, Hussein and Bansal, Gagan and Tan, Cheng and Fourney, Adam and Dibia, Victor and Chen, Jingya and Gerrits, Jack and Payne, Tyler and Maldaner, Matheus Kunzler and Grunde-McLaughlin, Madeleine and Zhu, Eric and Bassman, Griffin and Alber, Jacob and Chang, Peter and Loynd, Ricky and Niedtner, Friederike and Kamar, Ece and Murad, Maya and Hosn, Rafah and Amershi, Saleema},
  year          = {2025},
  archiveprefix = {arXiv},
  eprint        = {2507.22358},
  url           = {https://arxiv.org/abs/2507.22358},
}

@inproceedings{yue-etal-2026-static,
    title = "From Static Templates to Dynamic Runtime Graphs: A Survey of Workflow Optimization for {LLM} Agents",
    author = "Yue, Ling  and
      Bhandari, Kushal Raj  and
      Ko, Ching-Yun  and
      Patel, Dhaval C  and
      Lin, Shuxin  and
      Zhou, Nianjun  and
      Gao, Jianxi  and
      Chen, Pin-Yu  and
      Pan, Shaowu",
    editor = "Lee, Hung-Yi  and
      Dev, Sunipa  and
      Li, Jessy  and
      Elliott, Desmond",
    booktitle = "Findings of the {A}ssociation for {C}omputational {L}inguistics: {EMNLP} 2026",
    month = oct,
    year = "2026",
    address = "Budapest, Hungary",
    publisher = "Association for Computational Linguistics",
    doi = "10.18653/2026.findings-emnlp.1393",
    pages = "29630--29658",
    ISBN = "979-8-89176-462-0"
}
\clearpage
\end{document}